\documentclass[aps,prl,reprint,superscriptaddress,nofootinbib,floatfix]{revtex4-2}

\usepackage[normalem]{ulem}
\usepackage{amsmath,amssymb,bm}
\usepackage{graphicx}
\usepackage{mathtools}
\usepackage{xcolor}
\makeatletter
\@ifundefined{selectlanguage}
  {\newcommand{\selectlanguage}[1]{}}
  {\renewcommand{\selectlanguage}[1]{}}
\makeatother

\newcommand{\dd}{\mathrm d}
\newcommand{\br}{\bm r}
\newcommand{\bp}{\bm p}
\newcommand{\bn}{\hat{\bm n}}
\newcommand{\grad}{\bm\nabla}

\newcommand{\mtp}{\langle \tilde{\bm p} \rangle}
\newcommand{\btext}[1]{\textcolor{black}{#1}}
\newcommand{\rrevision}[1]{{\color{black}#1}}
\begin{document}
	
    \title{Topological Consequences of Symmetry-based Scalar Heterogeneity in Polar Active Matter}

	\author{Chung Wing Chan}
    \email{chan.wing.76t@st.kyoto-u.ac.jp}
	\affiliation{Division of Physics and Astronomy, Graduate School of Science,
	Kyoto University, Kyoto 606-8502, Japan}

	\author{Marie Tani}
	\affiliation{Division of Physics and Astronomy, Graduate School of Science,
	Kyoto University, Kyoto 606-8502, Japan}

	\author{Masatoshi Ichikawa}
	\affiliation{Graduate School of Integrated Sciences for Life,
	Hiroshima University, Higashi-Hiroshima, Hiroshima 739-8526, Japan}

	\author{Ibuki Kawamata}
	\affiliation{Division of Physics and Astronomy, Graduate School of Science,
	Kyoto University, Kyoto 606-8502, Japan}

	\author{Akira Kakugo}
    \email{kakugo.akira.8n@kyoto-u.ac.jp}
	\affiliation{Division of Physics and Astronomy, Graduate School of Science,
	Kyoto University, Kyoto 606-8502, Japan}

	\date{December 3, 2026}
	\begin{abstract}
    \rrevision{Can a scalar landscape organize a vectorial ordered state without prescribing a local direction? We study polar active particles whose alignment strength varies in space and derive the corresponding effective hydrodynamic theory, in which the landscape modulates only scalar ordering and advection coefficients. In both particle and continuum models, a square lattice of alignment-free vacancies shifts the onset of flocking and supports a charge-neutral quadrupole of $\pm1$ polarization defects without boundary anchoring. The critical vacancy radius for this topological transition grows linearly with the polarization healing length, revealing a competition between landscape geometry and the recovery of polar order. The landscape symmetry also selects the direction of collective motion: strip and lattice landscapes reduce the continuous rotational degeneracy to discrete, symmetry-related headings. Scalar heterogeneity thus provides a non-conjugate route to controlling the onset, topology, and direction of polar flocks.}
	\end{abstract}
	\maketitle

\noindent\emph{Introduction.---}
Active matter converts environmental energy into motion, with interactions giving rise to collective behaviors such as flocking, clustering, and vortical flows\cite{baconnier_self-aligning_2025,zottl_emergent_2016}.
These behaviors occur across a wide range of living and artificial systems\cite{seemann_self-propelled_2016,nishiguchi_deciphering_2023-2,sugi_collective_2021}.
Understanding, reproducing, and controlling them has broad implications for soft matter\cite{zhang_autonomous_2021,winkler_active_2017,frey_brownian_2005}, biophysics\cite{fu_mechanochemical_2023,aranson_bacterial_2022,saw_topological_2017,kawaguchi_topological_2017,armengol-collado_hydrodynamic_2026}, and robotic swarms\cite{wang_emergent_2021,boudet_collections_2021,chen_roadmap_2025,kawamata_autonomous_2024, keya_dna-assisted_2018, akter_cooperative_2022}.

Collective motion has mostly been studied in statistically homogeneous settings, where both the environment and the external driving are spatially homogeneous\cite{schaller_polar_2010,doostmohammadi_active_2018,sanchez_spontaneous_2012, bricard_emergence_2013, narayan_long-lived_2007,marchetti_hydrodynamics_2013,toner_hydrodynamics_2005, chate_dry_nodate}.
Natural and experimental environments, however, often vary in space. Patterned illumination\cite{kurjahn_collective_2024,akter_cooperative_2022,palacci_living_2013}, chemical fields\cite{van_der_kolk_anomalous_2023,golestanian_phoretic_2019,suda_straight--curvilinear_2021}, and substrate properties\cite{reichhardt_future_2022,stoop_collective_2020,inoue_sensing_2016} can locally modulate how active agents move, interact, or align.
Such heterogeneity can induce directional transport\cite{schakenraad_topotaxis_2020,morin_flowing_2018,zhang_separation_2012, morin_distortion_2017}, phase separation\cite{ridgway_motility-induced_2023,reichhardt_dynamics_2013, zheng_photochromism_2023, hyman_liquid-liquid_2014}, and topological defect organization\cite{rahmani_topological_2021, aditi_simha_hydrodynamic_2002, chardac_emergence_2021}.
The theoretical description of these responses draws on frameworks ranging from scalar theories of motility-induced phase separation (MIPS)\cite{zhao_chemotactic_2023,singh_phase_2020,saha_pairing_2019,stenhammar_continuum_2013,zhou_hydrodynamic_2026,dinelli_unifying_2026,cates_motility-induced_2015, tailleur_statistical_2008} to active nematohydrodynamics for orientationally ordered fluids\cite{hueschen_emergent_2024,marenduzzo_hydrodynamics_2007,sciortino_polarity_2023,brauns_active_2026, vicsek_novel_1995,toner_flocks_1998,toner_long-range_1995}.
These findings motivate the study of general principles by which spatial modulation of \emph{local} interactions can control collective motion\cite{chen_packed_2022,solon_susceptibility_2022}.

Polar flocks are commonly characterized by a scalar magnitude of the mean agent orientation, while local polar orientation is described by a vector field.
Local alignment produces collective motion whose direction is selected spontaneously\cite{chate_dry_nodate, toner_hydrodynamics_2005}.
\rrevision{On the one hand, an external vector field can steer a flock by favoring a particular direction\cite{karmakar_consequence_2024,beppu_magnetically_2024,solon_susceptibility_2022} in a conjugate manner.}
\rrevision{On the other hand, a scalar alignment landscape changes how strongly particles align at each location without imposing a local direction as a non-conjugate control.}
A scalar alignment landscape can nevertheless break rotational symmetry and define geometrical axes\cite{toner_swarming_2018-1, chen_squeezed_2018, duan_breakdown_2021}, leaving the flock to choose among symmetry-related directions.
By locally weakening polar order, the landscape may also allow the polarization field to reorganize into textures containing winding defects.

\rrevision{This heterogeneity also connects to the growing interest in topology in polar active matter\cite{shankar_topological_2022,bowick_symmetry_2022, angheluta_full-integer_nodate},} which enters in two complementary ways.
In real space, ordered polar flocks can host pairs of integer defects that emerge from large-scale flows\cite{chardac_topology-driven_2021,amiri_half-integer_2021,ronning_spontaneous_2023,okuma_non-hermitian_2023}.
In mode space, ideas from topological band theory and non-Hermitian physics describe protected waves, edge modes, and edge currents in active fluids and active mechanical media\cite{green_topological_2020,sone_exceptional_2020,loehr_topological_2016,uchida_designing_2026,kuroda_designing_2026}.
Together, these developments motivate exploring the interplay between heterogeneity, spontaneous symmetry breaking, and topology. Here, we focus on how a scalar alignment-strength landscape can reorganize real-space polarization defects while leaving the flocking direction spontaneously selected among symmetry-related possibilities.

In this Letter, \rrevision{we introduce a spatially dependent Vicsek model and derive its macroscopic hydrodynamic theory from the kinetic description for theoretical analysis and comparison with particle simulations.} We examine two manifestations of non-conjugate scalar control: landscape-dependent directional selection and the emergence of defect quadrupoles in a square vacancy lattice, while the hydrodynamic theory permits a quantitative analysis of defect onset and its relation to polarization recovery. Geometry-dependent ordering thresholds provide a complementary signature of the same organizing principle.

\btext{
\noindent\emph{Models.---}
We consider a Vicsek model in which a \rrevision{dimensionless} scalar alignment-strength landscape $\tilde j(\tilde{\br})$ modulates the local strength of polar alignment without prescribing a preferred direction of motion. In dimensionless units, the position $\tilde{\br}_i$ and orientation
$\theta_i$ of particle $i$, with polarity
$\bn_i=(\cos\theta_i,\sin\theta_i)$, evolve as
\begin{equation}
\begin{aligned}
\frac{\dd\tilde{\br}_i}{\dd\tilde t}
&=\mathcal V\bn_i,\\
\frac{\dd\theta_i}{\dd\tilde t}
&=
\mathcal K\tilde j(\tilde{\br}_i)
\sum_{j\ne i}H_{ij}\sin(\theta_j-\theta_i)
+\tilde\xi_i(\tilde t),
\end{aligned}
\label{eq:dimensionless-vicsek-main}
\end{equation}
where $H_{ij}=H(\tilde R_0-|\tilde{\br}_i-\tilde{\br}_j|)$ is the Heaviside step function
restricting alignment to particles within the interaction range $\tilde R_0$.
The angular noise satisfies
$\langle\tilde\xi_i(\tilde t)\tilde\xi_j(\tilde t')\rangle
=2\mathcal A\delta_{ij}\delta(\tilde t-\tilde t')$.
Here, $\mathcal V$ and $\mathcal A$ are the dimensionless self-propulsion speed and noise strength,
respectively. $\mathcal{B} = \mathcal{K}/\pi$ is the alignment coupling coefficient that bridges the particle and continuum models.}
Coarse-graining the kinetic model Eq.~\eqref{eq:dimensionless-vicsek-main} yields the following Toner--Tu-type
hydrodynamic equations for the dimensionless density $\tilde\rho$ and
polarization $\tilde{\bp}$:
\begin{equation}
\partial_{\tilde t}\tilde\rho
+\mathcal{V}\tilde\grad\cdot\tilde{\bp}=0,
\label{eq:dimensionless-continuity-main}
\end{equation}
\begin{align}
\partial_{\tilde t}\tilde{\bp}
&+\tilde\lambda_1(\tilde{\bp}\cdot\tilde\grad)\tilde{\bp}
+\tilde\lambda_2\tilde{\bp}(\tilde\grad\cdot\tilde{\bp})
-\tilde\lambda_3\tilde\grad|\tilde{\bp}|^2
\nonumber\\
&=
-\mathcal{A}
\left[
1-\sigma\tilde j\tilde\rho
+\frac{1}{2}\sigma^2\tilde j^2|\tilde{\bp}|^2
\right]\tilde{\bp}
-\frac{\mathcal{V}}{2}\tilde\grad\tilde\rho
+\frac{\mathcal{V}^2}{16\mathcal{A}}\tilde\grad^2\tilde{\bp}.
\label{eq:dimensionless-tt-main}
\end{align}
The control parameter $\sigma= \mathcal{B}/\mathcal{A}$ is the alignment-to-noise ratio. The
landscape enters the local ordering term through
$\sigma\tilde j\tilde\rho$, and also modulates the nonlinear advection
coefficients,
$\tilde\lambda_0=(\sigma\mathcal V/8)\tilde j(\tilde{\br})$,
$\tilde\lambda_1=3\tilde\lambda_0$,
$\tilde\lambda_2=5\tilde\lambda_0$, and
$\tilde\lambda_3=5\tilde\lambda_0/2$.
The landscape $\tilde j(\tilde{\br})$ multiplies scalar ordering and transport coefficients; it introduces no additive vector field conjugate to $\tilde{\bp}$. Its geometry can break spatial rotational symmetry and thereby bias the collective direction.

The dimensional formulation, nondimensionalization, kinetic derivation of the
hydrodynamic equations, and numerical scheme are provided in the Supplemental Material\cite{SM} (see also Refs.~\cite{dean_langevin_1996,kawasaki_stochastic_1994,lax_weak_1954,shu_efficient_1988,harten_uniformly_1987,liu_weighted_1994,jiang_efficient_1996,borges_improved_2008,shu_high_2009,patra_stencils_2006,pan_fourth-order_2024,kennedy_additive_2003,hartman_lemma_1960,theofilis_global_2011} therein). We employ $\mathcal A=\mathcal V=\langle\tilde\rho\rangle=1$, unless otherwise stated, and integrate Eqs.~\eqref{eq:dimensionless-continuity-main} and
\eqref{eq:dimensionless-tt-main} in periodic two-dimensional domains using a
hybrid shock-capturing finite-difference scheme (Figs.~S1 and S2)\cite{SM}.

\begin{figure}[t]
\includegraphics[width=\columnwidth]{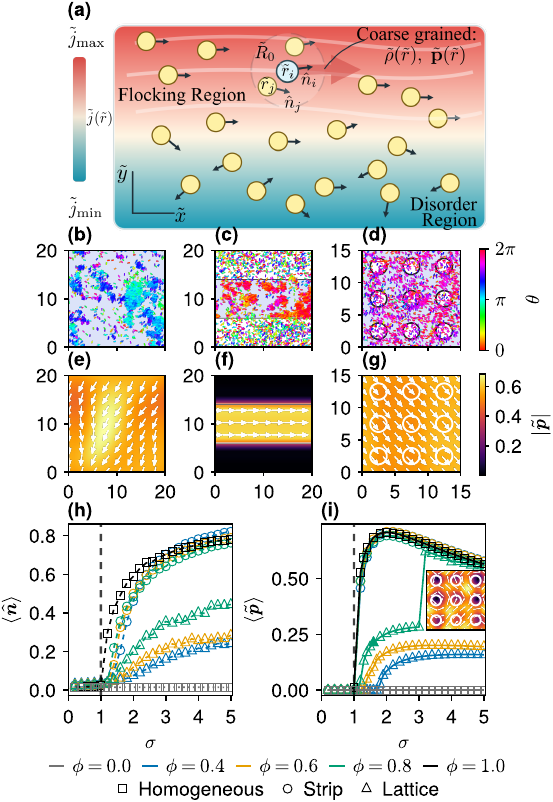}
\caption{
(a) Schematic illustration of polar active particles in a spatially patterned alignment-strength landscape $\tilde{j}(\tilde{\mathbf{r}})$.
(b--d) Particle simulation snapshots (Movie~S1\cite{SM}) and (e--g) hydrodynamic simulation snapshots (Movie~S2\cite{SM}) at $\sigma=5$ for three landscapes: homogeneous ($\phi=1$, left), strip ($\phi=0.4$, middle), and vacancy lattice ($\phi=0.8$, right).
(b--d) Particles are colored by their orientation angle $\theta$, while blue shading indicates regions with active alignment, $\tilde{j}(\tilde{\mathbf{r}})=1$.
(e--g) Hydrodynamic polarization fields, with magnitude $|\tilde{\mathbf{p}}|$ represented by a heatmap and direction indicated by white arrows.
(h--i) Mean polarization from particle simulations, $\langle \bn \rangle$, and hydrodynamic simulations, $\langle \tilde{\mathbf{p}} \rangle$, as functions of $\sigma$. The vertical dashed line at $\sigma=1$ marks the homogeneous disorder-order transition point. The inset illustrates a defect-rich state at $\phi=0.8$ and $\sigma=1.6$.
}
\label{fig:1}
\end{figure}

\noindent\emph{Alignment-strength landscapes.---}
We compare three landscapes with different spatial symmetries. A homogeneous alignment landscape (Fig.~\ref{fig:1}b,e) provides a reference with no landscape-induced orientational bias. A strip (Fig.~\ref{fig:1}c,f) varies along $\tilde y$ and is translationally invariant along $\tilde x$:
\begin{equation}
\tilde j_{\rm strip}(\tilde y)=
\begin{cases}
    1, & |\tilde y-\tilde L_y/2|<\phi \tilde L_y/2,\\
0, & \mathrm{otherwise},
\end{cases}
\label{eq:j-strip-main}
\end{equation}
where $\phi$ is the active area fraction, and $\tilde L_y$ is the size of the domain in $\tilde y$. A square lattice of circular alignment-free regions (Fig.~\ref{fig:1}d,g) has fourfold rotational symmetry:
\begin{equation}
\tilde j_{\rm lat}(\tilde{\br})=
\begin{cases}
1, & \displaystyle
\min_{m,n\in\mathbb Z}
|\tilde{\br}-\tilde{\br}^{\,c}_{mn}|\ge r_{\rm vac},
\\
0, & \displaystyle
\min_{m,n\in\mathbb Z}
|\tilde{\br}-\tilde{\br}^{\,c}_{mn}|<r_{\rm vac}.
\end{cases}
\label{eq:j-lattice-main}
\end{equation}
Here $\tilde{\br}^{\,c}_{mn}=\ell(m+1/2,n+1/2)$ are the
vacancy centers, $r_{\rm vac}$ is the vacancy radius, and
$\ell$ is the lattice constant. 
With one circular vacancy per cell,
$\phi=1-\pi r_{\rm vac}^2/\ell^2$. 
In both landscapes, $\tilde j=1$ marks the alignment-active region and $\tilde j=0$ the
passive region. 

\noindent\emph{Geometry-dependent ordering onset.---}
We first establish how the scalar landscapes affect the onset and degree of polar order by measuring the mean polarization within the alignment-active regions (Fig.~\ref{fig:1}h,i); full-domain averages are shown in Fig.~S3\cite{SM}. 
In the homogeneous landscape, the local coefficient $\tilde{\lambda}_0(\br)$ reduces to a constant in Eq.~\eqref{eq:dimensionless-tt-main} and defines the reference case. 
In this reference case, the system undergoes a spatially uniform disorder--order transition at $\sigma=1$, with ordering emerging simultaneously throughout the entire domain.
The mean polarization is $\mtp_{\rm homo}=0$ for $\sigma<1$ and $\mtp_{\rm homo}=\sqrt{2(\sigma-1)/\sigma^2}$ for $\sigma>1$, which recovers the prediction of standard polar flock theory\cite{toner_hydrodynamics_2005,chate_dry_nodate}.

In the strip landscape, the ordered-state curves for different active fractions $\phi$ remain close to this reference, indicating that the strip landscape only weakly affects the measured degree of polar order. The vacancy lattice produces a different response. Reducing the active fraction $\phi$ shifts the observed disorder-order transition point toward larger $\sigma$ in both particle and hydrodynamic simulations. Beyond onset, the hydrodynamic system passes through a defect-rich ordered regime before approaching a nearly uniform, defect-free flock at stronger alignment (Fig.~\ref{fig:1}i). Particle simulations show a smoother increase in polarization, and global order parameters exhibit related trends\cite{SM}. \rrevision{The intermediate defect-rich regime demonstrates that spatial variations in the scalar alignment-strength field not only shift the onset of flocking but also reorganize the spatial structure of polar order.} 

These results separate the strength of local order from its spatial and topological organization: \rrevision{the strip landscape confines where polar order emerges but does not change the magnitude of local order, whereas the lattice landscape stabilizes defects in the flocking state, thereby shifting its onset}. Thus a scalar alignment-strength landscape controls both the onset and topology of polar order. We next examine how this defect structure depends on the landscape scale.

\begin{figure}[t]
\includegraphics[width=\columnwidth]{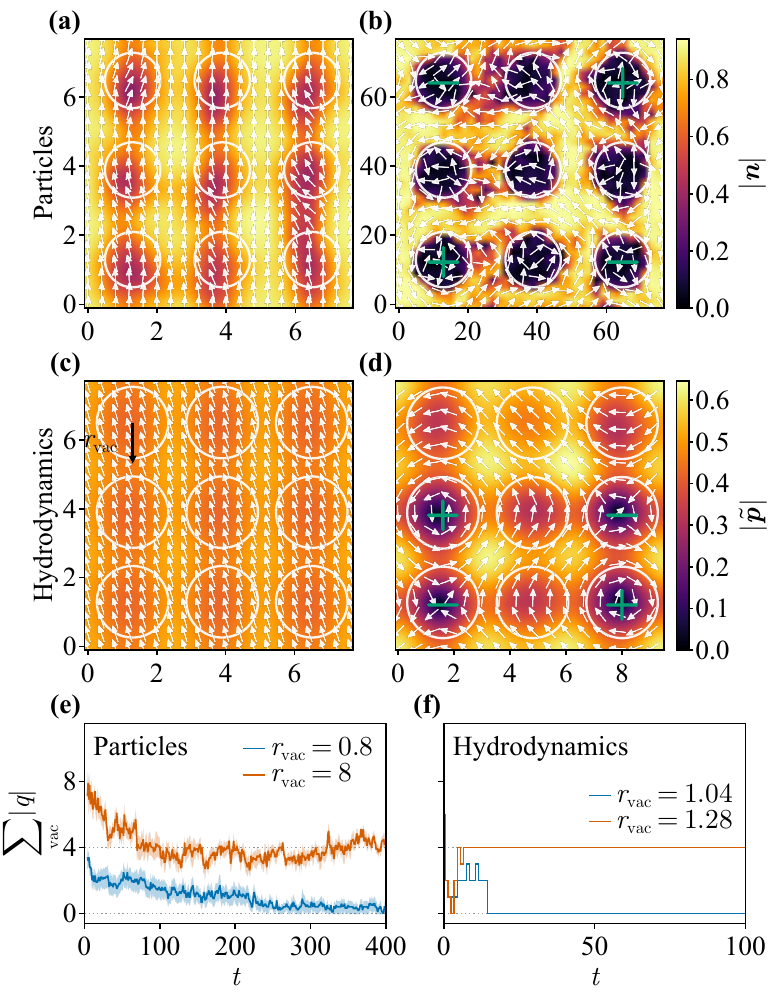}
\caption{
(a,b) Coarse-grained particle polarization $\mathbf{n}$ in a $3\times3$ vacancy lattice at $\sigma=20$ and $\phi=0.7$, with vacancy radii $r_{\mathrm{vac}}=0.8$ and $8$, respectively. (c,d) Hydrodynamic polarization fields $\tilde{\bp}$ in a $3\times3$ vacancy lattice at $\sigma=4$ and $\phi=0.5$, with $r_{\mathrm{vac}}=1.04$ and $1.28$, respectively. 
(a,c) show defect-free ordered states; (b,d) show quadrupolar configurations with two $+1$ and two $-1$ defects. (e,f) Total absolute vacancy charge versus time for the particle and hydrodynamic runs, respectively.
}
\label{fig:topological-transition}
\end{figure}

\begin{figure}[t]
\includegraphics[width=\columnwidth]{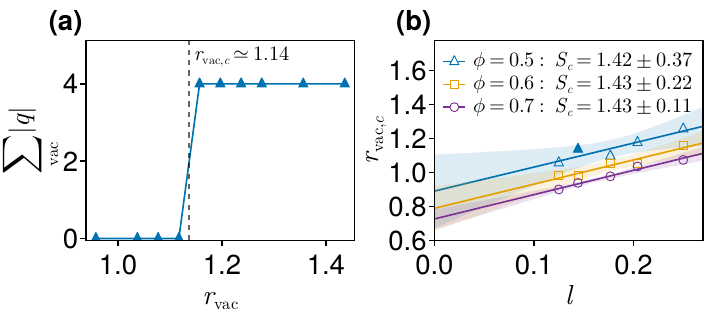}
\caption{
Hydrodynamic defect onset and healing-length scaling in the vacancy lattice.
(a) Total absolute topological charge summed over vacancies, $\sum_{\mathrm{vac}}|q|$, as a function of vacancy radius $r_{\mathrm{vac}}$ at $\sigma=4$ and $\phi=0.5$. The dashed line indicates the estimated transition at $r_{\mathrm{vac},c}\simeq1.14$.
(b) Critical vacancy radius $r_{\mathrm{vac},\mathrm{c}}$ as a function of the polarization healing length $l$. The filled marker corresponds to the data in (a). Solid lines show weighted-least-squares fits to $r_{\mathrm{vac},c}=r_0+S_\mathrm{c} l$, with shaded regions indicating the reported $95\%$ confidence intervals.
}
\label{fig:3}
\end{figure}

\noindent\emph{Scalar control of defect structure.---}
To isolate the role of landscape scale, we vary the vacancy radius $r_{\mathrm{vac}}$ at fixed active fraction $\phi$. Increasing the radius also increases the lattice spacing while preserving the relative geometry. 
Both particle and hydrodynamic simulations reveal the spontaneous emergence of a defect quadrupole as the vacancy size increases, without imposing \rrevision{physical} boundary anchoring (Fig.~\ref{fig:topological-transition}a--d and Movie~S3\cite{SM}). The quadrupole consists of two $+1$ vortices with opposite circulation directions (clockwise and counterclockwise) and two compensating $-1$ defects. To quantify the defect quadrupole, we calculate the absolute orientational topological charge $|q|$ around each vacancy and sum it over all vacancies (Fig.~S4)\cite{SM}. In both simulation models, the total absolute charge $\sum_{\mathrm{vac}}|q|$ remains close to zero in the defect-free state at small vacancy size, but approaches $\sum_{\mathrm{vac}}|q| = 4$ in the defect-rich state, consistent with the formation of a defect quadrupole at larger vacancies (Fig.~\ref{fig:topological-transition}e--f). In particle simulations, the microscopic defect pattern fluctuates more due to finite particle fluctuations\cite{SM}. In the hydrodynamic simulations, the data reveal a critical vacancy radius $r_{\mathrm{vac},\mathrm{c}}$ governing the topological transition (Fig.~\ref{fig:3}a).

This transition arises from the competition between geometric confinement imposed by the vacancies and polarization healing in the surrounding ordered regions. 
To characterize this competition, we reduce the full nonlinear hydrodynamic equation~\eqref{eq:dimensionless-tt-main} to a reaction-diffusion equation\cite{SM},
\begin{align}
\partial_{\tilde t}\tilde{\bp}
=
-\mathcal{A}
\left[
1-\sigma\tilde j\tilde\rho
+\frac{1}{2}\sigma^2\tilde j^2|\tilde{\bp}|^2
\right]\tilde{\bp}
+\frac{\mathcal{V}^2}{16\mathcal{A}}\tilde\grad^2\tilde{\bp}.
\label{eq:diffsuion_reaction}
\end{align}
Balancing polarization diffusion against local ordering yields the healing length $l=\mathcal{V}/[4\mathcal{A}\sqrt{\sigma\tilde\rho_0-1}]$\rrevision{, which characterizes the length scale over which polar order is restored by diffusion.} For sufficiently small vacancies, polarization healing maintains a uniform ordered state. As the vacancy radius increases, geometric confinement increasingly frustrates this uniform alignment, eventually favoring the formation of a defect quadrupole.

We use hydrodynamic simulation data, which provide smoother polarization fields that allow more precise identification of the topological transition (Fig.~\ref{fig:3}a). We determine the critical vacancy radius $r_{\mathrm{vac},\mathrm{c}}$ for different $(\sigma,\phi)$ and find an affine scaling relation, $r_{\mathrm{vac},c}=r_0+S_\mathrm{c} l$, with fitted slopes $S_\mathrm{c}\simeq1.4$ nearly independent of $\phi$ (Fig.~\ref{fig:3}b). This relation separates two contributions to the critical radius: a geometric length scale $r_0$, associated with the minimum vacancy size needed to accommodate localized defects, and a healing-length contribution $S_\mathrm{c} l$, reflecting the ability of the surrounding flock to sustain uniform polarization. Thus, the topological transition is controlled by the competition between vacancy geometry and the intrinsic healing length of polar order. 

\begin{figure}[t]
\includegraphics[width=\columnwidth]{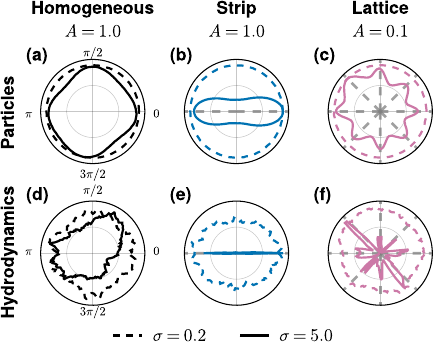}
\caption{
Angular distributions of particle orientations in (a--c) particle simulations and local polarization directions in (d--f) hydrodynamic simulations at $\sigma=0.2$ and $5.0$. The active area fractions are $\phi=0.4$ and $0.8$ for the strip and lattice landscapes, respectively.
}
\label{fig:2}
\end{figure}

\noindent\emph{Directional selection by landscape symmetry.---}
Having established how the scalar landscape changes the onset and defect structure of polar order, we now examine how it organizes the direction of collective motion. The local alignment rule prescribes no heading, whereas the spatial arrangement of alignment strength can favor particular directions. In the homogeneous reference, the ordered state spontaneously breaks continuous rotational symmetry, with no direction preferred by the landscape. Independently initialized simulations accordingly exhibit a broad angular distribution (Fig.~\ref{fig:2}a,d). In contrast, \rrevision{the strip landscape reduces the continuous rotational degeneracy to two symmetry-related directions parallel to the strip, $+\bm x$ and $-\bm x$ directions, in both particle and hydrodynamic simulations (Fig.~\ref{fig:2}b,e).}

Linear stability analysis supports this directional selection for landscapes varying along a single spatial direction, here $\tilde y$. For a locally ordered state along $\tilde x$, $\tilde{\bp}_0=(\tilde p_0(\tilde y),0)$, the long-wavelength density mode is neutral $\tilde{s}_0=0$, while the polarization growth rates are
\begin{equation}
\tilde{s}_\pm=-\mathcal{A}\tilde{\mu}\pm\sqrt{\mathcal{A}^2\tilde{\mu}^2-2\tilde{\lambda}_1\tilde{\lambda}_3(\partial_{\tilde y}\tilde p_0)^2},    
\end{equation}
where $\tilde{\mu}=\tilde{\rho}_0\sigma\tilde j(\tilde y)-1$ and $\tilde p_0^2=2\tilde{\mu}/(\sigma^2\tilde j^2)$ in the ordered region\cite{SM}. Since $\tilde{\lambda}_1,\tilde{\lambda}_3\ge0$, we have $\mathrm{Re}(\tilde{s}_\pm)\le0$ for $\tilde{\mu}>0$, demonstrating that the strip-parallel ordered state is linearly stable against long-wavelength transverse perturbations\cite{SM}.

The vacancy lattice landscape provides a second example of collective directional selection (Fig.~\ref{fig:2}c,f and Movie~S4\cite{SM}). The square lattice pattern likewise reduces the continuous rotational degeneracy to discrete symmetry-selected directions (Fig.~\ref{fig:1}d,g). In the low-noise regime ($\mathcal{A}=0.1$), weak fluctuations reveal the underlying lattice anisotropy (Fig.~S5)\cite{SM}, favoring long-lived flocking states along the Cartesian axes and diagonals. Particle and hydrodynamic simulations exhibit the same preferred direction classes (Fig.~\ref{fig:2}c,f). Together, the strip and lattice landscape results show how scalar modulation organizes the direction of polar order through spatial heterogeneity, while leaving the flock to choose among symmetry-related headings.

\noindent\emph{Discussion.---}
Our results identify scalar heterogeneity as a non-conjugate means of controlling polar active matter. To study how a scalar field shapes vectorial polar order, we developed a spatially modulated variant of Toner--Tu theory whose local ordering and nonlinear advection coefficients are determined by the microscopic alignment-strength landscape $\tilde j(\tilde{\br})$. This framework links changes in the onset of flocking to the spatial organization of the polarization field. Although the scalar coupling prescribes no local heading, the landscape geometry biases collective flocking directions and supports an orientational defect quadrupole without imposing boundary anchoring.

\rrevision{The occurrence of quadrupole configurations and directional selection in particle simulations supports the hydrodynamic picture even with sharp alignment boundaries and provides evidence for defect formation beyond the continuum approximation\cite{SM}. The results identify non-conjugate scalar control as a route to organize polar order, while delimiting the evidence for its defect realization.}

The periodic landscape also offers a setting for exploring the topology of linear excitations. Linearizing the theory about a lattice-periodic reference state yields an operator with periodic coefficients, allowing fluctuations to be described by Bloch-like modes. Advection and dissipation generally make this operator non-Hermitian, motivating a search for exceptional points, nontrivial mode-space topology, and boundary-localized modes\cite{green_topological_2020,sone_exceptional_2020,shankar_topological_2022,bowick_symmetry_2022}. Whether these features arise in the present model remains an open question. Establishing them could connect the nonlinear real-space defect structures studied here to mode-space topology and edge transport, extending the possibilities for controlling patterned active matter. \rrevision{Experimentally, our theory may be realized in active matter systems whose local alignment strength is sensitive to an externally controlled scalar field, such as light intensity or temperature. In particular, a light-sensitive microtubule motility assay\cite{keya_dna-assisted_2018, akter_cooperative_2022} could provide a promising platform for experimental realization of the proposed alignment landscapes.}

\btext{\noindent\emph{Acknowledgments.---}
The authors thank Tetsuya Hiraiwa, Xinyu Wang and Hisao Hayakawa for insightful discussions. This work was supported by Grant-in-Aid for JSPS Fellows grant No. 26KJ1494 (C.W.C.) and Grants-in-Aid for Scientific Research (KAKENHI) grant Nos. 24K00599 (M.I.), 25H00608 (A. K., I. K., and M. T.), 26H00387 (A. K. and M. T.), 26K23845 (A. K. and M. T.), 26H00483 (I. K.), 25K00151 (I. K.), and 26K07031 (M. T.) from Japan Society for the Promotion of Science (JSPS), and JST FOREST Program JPMJFR246B (M. T.) and JST  SPRING Program JPMJSP2110 (C.W.C.) from Japan Science and Technology Agency, and JKA and its promotion funds from KEIRIN RACE 2026M-258 (M.I.), and Grant for Basic Science Research Projects (I. K., A. K., and M. T.) from The Sumitomo Foundation, and Kinoshita Foundation for Science Research Grant (I. K., A. K., and M. T.) from Foundation of Kinoshita Memorial Enterprise. The authors also acknowledge support from MEXT Promotion of Distinctive Joint Usage/Research Center Support Program Grant Number JPMXP0724020292 and JSPS Core-to-Core Program JPJSCCA20230002.}

\bibliography{MyLibrary}

\begin{thebibliography}{95}%
\makeatletter
\providecommand \@ifxundefined [1]{%
 \@ifx{#1\undefined}
}%
\providecommand \@ifnum [1]{%
 \ifnum #1\expandafter \@firstoftwo
 \else \expandafter \@secondoftwo
 \fi
}%
\providecommand \@ifx [1]{%
 \ifx #1\expandafter \@firstoftwo
 \else \expandafter \@secondoftwo
 \fi
}%
\providecommand \natexlab [1]{#1}%
\providecommand \enquote  [1]{``#1''}%
\providecommand \bibnamefont  [1]{#1}%
\providecommand \bibfnamefont [1]{#1}%
\providecommand \citenamefont [1]{#1}%
\providecommand \href@noop [0]{\@secondoftwo}%
\providecommand \href [0]{\begingroup \@sanitize@url \@href}%
\providecommand \@href[1]{\@@startlink{#1}\@@href}%
\providecommand \@@href[1]{\endgroup#1\@@endlink}%
\providecommand \@sanitize@url [0]{\catcode `\\12\catcode `\$12\catcode
  `\&12\catcode `\#12\catcode `\^12\catcode `\_12\catcode `\%12\relax}%
\providecommand \@@startlink[1]{}%
\providecommand \@@endlink[0]{}%
\providecommand \url  [0]{\begingroup\@sanitize@url \@url }%
\providecommand \@url [1]{\endgroup\@href {#1}{\urlprefix }}%
\providecommand \urlprefix  [0]{URL }%
\providecommand \Eprint [0]{\href }%
\providecommand \doibase [0]{https://doi.org/}%
\providecommand \selectlanguage [0]{\@gobble}%
\providecommand \bibinfo  [0]{\@secondoftwo}%
\providecommand \bibfield  [0]{\@secondoftwo}%
\providecommand \translation [1]{[#1]}%
\providecommand \BibitemOpen [0]{}%
\providecommand \bibitemStop [0]{}%
\providecommand \bibitemNoStop [0]{.\EOS\space}%
\providecommand \EOS [0]{\spacefactor3000\relax}%
\providecommand \BibitemShut  [1]{\csname bibitem#1\endcsname}%
\let\auto@bib@innerbib\@empty
\bibitem [{\citenamefont {Baconnier}\ \emph {et~al.}(2025)\citenamefont
  {Baconnier}, \citenamefont {Dauchot}, \citenamefont {Démery}, \citenamefont
  {Düring}, \citenamefont {Henkes}, \citenamefont {Huepe},\ and\ \citenamefont
  {Shee}}]{baconnier_self-aligning_2025}%
  \BibitemOpen
  \bibfield  {author} {\bibinfo {author} {\bibfnamefont {P.}~\bibnamefont
  {Baconnier}}, \bibinfo {author} {\bibfnamefont {O.}~\bibnamefont {Dauchot}},
  \bibinfo {author} {\bibfnamefont {V.}~\bibnamefont {Démery}}, \bibinfo
  {author} {\bibfnamefont {G.}~\bibnamefont {Düring}}, \bibinfo {author}
  {\bibfnamefont {S.}~\bibnamefont {Henkes}}, \bibinfo {author} {\bibfnamefont
  {C.}~\bibnamefont {Huepe}},\ and\ \bibinfo {author} {\bibfnamefont
  {A.}~\bibnamefont {Shee}},\ }\bibfield  {title} {{\selectlanguage
  {en}\bibinfo {title} {Self-aligning polar active matter}},\ }\href
  {https://doi.org/10.1103/RevModPhys.97.015007} {\bibfield  {journal}
  {\bibinfo  {journal} {Reviews of Modern Physics}\ }\textbf {\bibinfo {volume}
  {97}},\ \bibinfo {pages} {015007} (\bibinfo {year} {2025})}\BibitemShut
  {NoStop}%
\bibitem [{\citenamefont {Zöttl}\ and\ \citenamefont
  {Stark}(2016)}]{zottl_emergent_2016}%
  \BibitemOpen
  \bibfield  {author} {\bibinfo {author} {\bibfnamefont {A.}~\bibnamefont
  {Zöttl}}\ and\ \bibinfo {author} {\bibfnamefont {H.}~\bibnamefont {Stark}},\
  }\bibfield  {title} {{\selectlanguage {en}\bibinfo {title} {Emergent behavior
  in active colloids}},\ }\href
  {https://doi.org/10.1088/0953-8984/28/25/253001} {\bibfield  {journal}
  {\bibinfo  {journal} {Journal of Physics: Condensed Matter}\ }\textbf
  {\bibinfo {volume} {28}},\ \bibinfo {pages} {253001} (\bibinfo {year}
  {2016})}\BibitemShut {NoStop}%
\bibitem [{\citenamefont {Seemann}\ \emph {et~al.}(2016)\citenamefont
  {Seemann}, \citenamefont {Fleury},\ and\ \citenamefont
  {Maass}}]{seemann_self-propelled_2016}%
  \BibitemOpen
  \bibfield  {author} {\bibinfo {author} {\bibfnamefont {R.}~\bibnamefont
  {Seemann}}, \bibinfo {author} {\bibfnamefont {J.-B.}\ \bibnamefont
  {Fleury}},\ and\ \bibinfo {author} {\bibfnamefont {C.~C.}\ \bibnamefont
  {Maass}},\ }\bibfield  {title} {{\selectlanguage {en}\bibinfo {title}
  {Self-propelled droplets}},\ }\href
  {https://doi.org/10.1140/epjst/e2016-60061-7} {\bibfield  {journal} {\bibinfo
   {journal} {The European Physical Journal Special Topics}\ }\textbf {\bibinfo
  {volume} {225}},\ \bibinfo {pages} {2227} (\bibinfo {year}
  {2016})}\BibitemShut {NoStop}%
\bibitem [{\citenamefont {Nishiguchi}(2023)}]{nishiguchi_deciphering_2023-2}%
  \BibitemOpen
  \bibfield  {author} {\bibinfo {author} {\bibfnamefont {D.}~\bibnamefont
  {Nishiguchi}},\ }\bibfield  {title} {{\selectlanguage {en}\bibinfo {title}
  {Deciphering {Long}-{Range} {Order} in {Active} {Matter}: {Insights} from
  {Swimming} {Bacteria} in {Quasi}-{2D} and {Electrokinetic} {Janus}
  {Particles}}},\ }\href {https://doi.org/10.7566/JPSJ.92.121007} {\bibfield
  {journal} {\bibinfo  {journal} {Journal of the Physical Society of Japan}\
  }\textbf {\bibinfo {volume} {92}},\ \bibinfo {pages} {121007} (\bibinfo
  {year} {2023})}\BibitemShut {NoStop}%
\bibitem [{\citenamefont {Sugi}\ \emph {et~al.}(2021)\citenamefont {Sugi},
  \citenamefont {Ito},\ and\ \citenamefont {H.~Nagai}}]{sugi_collective_2021}%
  \BibitemOpen
  \bibfield  {author} {\bibinfo {author} {\bibfnamefont {T.}~\bibnamefont
  {Sugi}}, \bibinfo {author} {\bibfnamefont {H.}~\bibnamefont {Ito}},\ and\
  \bibinfo {author} {\bibfnamefont {K.}~\bibnamefont {H.~Nagai}},\ }\bibfield
  {title} {{\selectlanguage {en}\bibinfo {title} {Collective pattern formations
  of animals in active matter physics}},\ }\href
  {https://doi.org/10.2142/biophysico.bppb-v18.028} {\bibfield  {journal}
  {\bibinfo  {journal} {Biophysics and Physicobiology}\ }\textbf {\bibinfo
  {volume} {18}},\ \bibinfo {pages} {254} (\bibinfo {year} {2021})}\BibitemShut
  {NoStop}%
\bibitem [{\citenamefont {Zhang}\ \emph {et~al.}(2021)\citenamefont {Zhang},
  \citenamefont {Mozaffari},\ and\ \citenamefont
  {de~Pablo}}]{zhang_autonomous_2021}%
  \BibitemOpen
  \bibfield  {author} {\bibinfo {author} {\bibfnamefont {R.}~\bibnamefont
  {Zhang}}, \bibinfo {author} {\bibfnamefont {A.}~\bibnamefont {Mozaffari}},\
  and\ \bibinfo {author} {\bibfnamefont {J.~J.}\ \bibnamefont {de~Pablo}},\
  }\bibfield  {title} {\bibinfo {title} {Autonomous materials systems from
  active liquid crystals},\ }\href@noop {} {\bibfield  {journal} {\bibinfo
  {journal} {Nature Reviews Materials}\ }\textbf {\bibinfo {volume} {6}},\
  \bibinfo {pages} {437} (\bibinfo {year} {2021})}\BibitemShut {NoStop}%
\bibitem [{\citenamefont {Winkler}\ \emph {et~al.}(2017)\citenamefont
  {Winkler}, \citenamefont {Elgeti},\ and\ \citenamefont
  {Gompper}}]{winkler_active_2017}%
  \BibitemOpen
  \bibfield  {author} {\bibinfo {author} {\bibfnamefont {R.~G.}\ \bibnamefont
  {Winkler}}, \bibinfo {author} {\bibfnamefont {J.}~\bibnamefont {Elgeti}},\
  and\ \bibinfo {author} {\bibfnamefont {G.}~\bibnamefont {Gompper}},\
  }\bibfield  {title} {{\selectlanguage {en}\bibinfo {title} {Active {Polymers}
  — {Emergent} {Conformational} and {Dynamical} {Properties}: {A} {Brief}
  {Review}}},\ }\href {https://doi.org/10.7566/JPSJ.86.101014} {\bibfield
  {journal} {\bibinfo  {journal} {Journal of the Physical Society of Japan}\
  }\textbf {\bibinfo {volume} {86}},\ \bibinfo {pages} {101014} (\bibinfo
  {year} {2017})}\BibitemShut {NoStop}%
\bibitem [{\citenamefont {Frey}\ and\ \citenamefont
  {Kroy}(2005)}]{frey_brownian_2005}%
  \BibitemOpen
  \bibfield  {author} {\bibinfo {author} {\bibfnamefont {E.}~\bibnamefont
  {Frey}}\ and\ \bibinfo {author} {\bibfnamefont {K.}~\bibnamefont {Kroy}},\
  }\bibfield  {title} {{\selectlanguage {en}\bibinfo {title} {Brownian motion:
  a paradigm of soft matter and biological physics}},\ }\href
  {https://doi.org/10.1002/andp.200551701-303} {\bibfield  {journal} {\bibinfo
  {journal} {Annalen der Physik}\ }\textbf {\bibinfo {volume} {517}},\ \bibinfo
  {pages} {20} (\bibinfo {year} {2005})}\BibitemShut {NoStop}%
\bibitem [{\citenamefont {Fu}\ \emph {et~al.}(2023)\citenamefont {Fu},
  \citenamefont {Burkart}, \citenamefont {Maryshev}, \citenamefont
  {Franquelim}, \citenamefont {Merino-Salomón}, \citenamefont
  {Reverte-López}, \citenamefont {Frey},\ and\ \citenamefont
  {Schwille}}]{fu_mechanochemical_2023}%
  \BibitemOpen
  \bibfield  {author} {\bibinfo {author} {\bibfnamefont {M.}~\bibnamefont
  {Fu}}, \bibinfo {author} {\bibfnamefont {T.}~\bibnamefont {Burkart}},
  \bibinfo {author} {\bibfnamefont {I.}~\bibnamefont {Maryshev}}, \bibinfo
  {author} {\bibfnamefont {H.~G.}\ \bibnamefont {Franquelim}}, \bibinfo
  {author} {\bibfnamefont {A.}~\bibnamefont {Merino-Salomón}}, \bibinfo
  {author} {\bibfnamefont {M.}~\bibnamefont {Reverte-López}}, \bibinfo
  {author} {\bibfnamefont {E.}~\bibnamefont {Frey}},\ and\ \bibinfo {author}
  {\bibfnamefont {P.}~\bibnamefont {Schwille}},\ }\bibfield  {title}
  {{\selectlanguage {en}\bibinfo {title} {Mechanochemical feedback loop drives
  persistent motion of liposomes}},\ }\href
  {https://doi.org/10.1038/s41567-023-02058-8} {\bibfield  {journal} {\bibinfo
  {journal} {Nature Physics}\ }\textbf {\bibinfo {volume} {19}},\ \bibinfo
  {pages} {1211} (\bibinfo {year} {2023})}\BibitemShut {NoStop}%
\bibitem [{\citenamefont {Aranson}(2022)}]{aranson_bacterial_2022}%
  \BibitemOpen
  \bibfield  {author} {\bibinfo {author} {\bibfnamefont {I.~S.}\ \bibnamefont
  {Aranson}},\ }\bibfield  {title} {{\selectlanguage {en}\bibinfo {title}
  {Bacterial active matter}},\ }\href
  {https://doi.org/10.1088/1361-6633/ac723d} {\bibfield  {journal} {\bibinfo
  {journal} {Reports on Progress in Physics}\ }\textbf {\bibinfo {volume}
  {85}},\ \bibinfo {pages} {076601} (\bibinfo {year} {2022})}\BibitemShut
  {NoStop}%
\bibitem [{\citenamefont {Saw}\ \emph {et~al.}(2017)\citenamefont {Saw},
  \citenamefont {Doostmohammadi}, \citenamefont {Nier}, \citenamefont
  {Kocgozlu}, \citenamefont {Thampi}, \citenamefont {Toyama}, \citenamefont
  {Marcq}, \citenamefont {Lim}, \citenamefont {Yeomans},\ and\ \citenamefont
  {Ladoux}}]{saw_topological_2017}%
  \BibitemOpen
  \bibfield  {author} {\bibinfo {author} {\bibfnamefont {T.~B.}\ \bibnamefont
  {Saw}}, \bibinfo {author} {\bibfnamefont {A.}~\bibnamefont {Doostmohammadi}},
  \bibinfo {author} {\bibfnamefont {V.}~\bibnamefont {Nier}}, \bibinfo {author}
  {\bibfnamefont {L.}~\bibnamefont {Kocgozlu}}, \bibinfo {author}
  {\bibfnamefont {S.}~\bibnamefont {Thampi}}, \bibinfo {author} {\bibfnamefont
  {Y.}~\bibnamefont {Toyama}}, \bibinfo {author} {\bibfnamefont
  {P.}~\bibnamefont {Marcq}}, \bibinfo {author} {\bibfnamefont {C.~T.}\
  \bibnamefont {Lim}}, \bibinfo {author} {\bibfnamefont {J.~M.}\ \bibnamefont
  {Yeomans}},\ and\ \bibinfo {author} {\bibfnamefont {B.}~\bibnamefont
  {Ladoux}},\ }\bibfield  {title} {{\selectlanguage {en}\bibinfo {title}
  {Topological defects in epithelia govern cell death and extrusion}},\ }\href
  {https://doi.org/10.1038/nature21718} {\bibfield  {journal} {\bibinfo
  {journal} {Nature}\ }\textbf {\bibinfo {volume} {544}},\ \bibinfo {pages}
  {212} (\bibinfo {year} {2017})}\BibitemShut {NoStop}%
\bibitem [{\citenamefont {Kawaguchi}\ \emph {et~al.}(2017)\citenamefont
  {Kawaguchi}, \citenamefont {Kageyama},\ and\ \citenamefont
  {Sano}}]{kawaguchi_topological_2017}%
  \BibitemOpen
  \bibfield  {author} {\bibinfo {author} {\bibfnamefont {K.}~\bibnamefont
  {Kawaguchi}}, \bibinfo {author} {\bibfnamefont {R.}~\bibnamefont
  {Kageyama}},\ and\ \bibinfo {author} {\bibfnamefont {M.}~\bibnamefont
  {Sano}},\ }\bibfield  {title} {{\selectlanguage {en}\bibinfo {title}
  {Topological defects control collective dynamics in neural progenitor cell
  cultures}},\ }\href {https://doi.org/10.1038/nature22321} {\bibfield
  {journal} {\bibinfo  {journal} {Nature}\ }\textbf {\bibinfo {volume} {545}},\
  \bibinfo {pages} {327} (\bibinfo {year} {2017})}\BibitemShut {NoStop}%
\bibitem [{\citenamefont {Armengol-Collado}\ \emph {et~al.}(2026)\citenamefont
  {Armengol-Collado}, \citenamefont {Puggioni}, \citenamefont {Carenza},\ and\
  \citenamefont {Giomi}}]{armengol-collado_hydrodynamic_2026}%
  \BibitemOpen
  \bibfield  {author} {\bibinfo {author} {\bibfnamefont {J.-M.}\ \bibnamefont
  {Armengol-Collado}}, \bibinfo {author} {\bibfnamefont {L.}~\bibnamefont
  {Puggioni}}, \bibinfo {author} {\bibfnamefont {L.~N.}\ \bibnamefont
  {Carenza}},\ and\ \bibinfo {author} {\bibfnamefont {L.}~\bibnamefont
  {Giomi}},\ }\bibfield  {title} {{\selectlanguage {en}\bibinfo {title}
  {Hydrodynamic {Stability} and {Pattern} {Formation} in {Hexatic} {Epithelial}
  {Layers}}},\ }\href {https://doi.org/10.1103/zqx9-t89j} {\bibfield  {journal}
  {\bibinfo  {journal} {PRX Life}\ }\textbf {\bibinfo {volume} {4}},\ \bibinfo
  {pages} {013032} (\bibinfo {year} {2026})}\BibitemShut {NoStop}%
\bibitem [{\citenamefont {Wang}\ \emph {et~al.}(2021)\citenamefont {Wang},
  \citenamefont {Phan}, \citenamefont {Li}, \citenamefont {Wombacher},
  \citenamefont {Qu}, \citenamefont {Peng}, \citenamefont {Chen}, \citenamefont
  {Goldman}, \citenamefont {Levin}, \citenamefont {Austin},\ and\ \citenamefont
  {Liu}}]{wang_emergent_2021}%
  \BibitemOpen
  \bibfield  {author} {\bibinfo {author} {\bibfnamefont {G.}~\bibnamefont
  {Wang}}, \bibinfo {author} {\bibfnamefont {T.~V.}\ \bibnamefont {Phan}},
  \bibinfo {author} {\bibfnamefont {S.}~\bibnamefont {Li}}, \bibinfo {author}
  {\bibfnamefont {M.}~\bibnamefont {Wombacher}}, \bibinfo {author}
  {\bibfnamefont {J.}~\bibnamefont {Qu}}, \bibinfo {author} {\bibfnamefont
  {Y.}~\bibnamefont {Peng}}, \bibinfo {author} {\bibfnamefont {G.}~\bibnamefont
  {Chen}}, \bibinfo {author} {\bibfnamefont {D.~I.}\ \bibnamefont {Goldman}},
  \bibinfo {author} {\bibfnamefont {S.~A.}\ \bibnamefont {Levin}}, \bibinfo
  {author} {\bibfnamefont {R.~H.}\ \bibnamefont {Austin}},\ and\ \bibinfo
  {author} {\bibfnamefont {L.}~\bibnamefont {Liu}},\ }\bibfield  {title}
  {{\selectlanguage {en}\bibinfo {title} {Emergent {Field}-{Driven} {Robot}
  {Swarm} {States}}},\ }\href {https://doi.org/10.1103/PhysRevLett.126.108002}
  {\bibfield  {journal} {\bibinfo  {journal} {Physical Review Letters}\
  }\textbf {\bibinfo {volume} {126}},\ \bibinfo {pages} {108002} (\bibinfo
  {year} {2021})}\BibitemShut {NoStop}%
\bibitem [{\citenamefont {Boudet}\ \emph {et~al.}(2021)\citenamefont {Boudet},
  \citenamefont {Lintuvuori}, \citenamefont {Lacouture}, \citenamefont
  {Barois}, \citenamefont {Deblais}, \citenamefont {Xie}, \citenamefont
  {Cassagnere}, \citenamefont {Tregon}, \citenamefont {Brückner},
  \citenamefont {Baret},\ and\ \citenamefont
  {Kellay}}]{boudet_collections_2021}%
  \BibitemOpen
  \bibfield  {author} {\bibinfo {author} {\bibfnamefont {J.~F.}\ \bibnamefont
  {Boudet}}, \bibinfo {author} {\bibfnamefont {J.}~\bibnamefont {Lintuvuori}},
  \bibinfo {author} {\bibfnamefont {C.}~\bibnamefont {Lacouture}}, \bibinfo
  {author} {\bibfnamefont {T.}~\bibnamefont {Barois}}, \bibinfo {author}
  {\bibfnamefont {A.}~\bibnamefont {Deblais}}, \bibinfo {author} {\bibfnamefont
  {K.}~\bibnamefont {Xie}}, \bibinfo {author} {\bibfnamefont {S.}~\bibnamefont
  {Cassagnere}}, \bibinfo {author} {\bibfnamefont {B.}~\bibnamefont {Tregon}},
  \bibinfo {author} {\bibfnamefont {D.~B.}\ \bibnamefont {Brückner}}, \bibinfo
  {author} {\bibfnamefont {J.~C.}\ \bibnamefont {Baret}},\ and\ \bibinfo
  {author} {\bibfnamefont {H.}~\bibnamefont {Kellay}},\ }\bibfield  {title}
  {\bibinfo {title} {From collections of independent, mindless robots to
  flexible, mobile, and directional superstructures},\ }\href
  {https://doi.org/10.1126/scirobotics.abd0272} {\bibfield  {journal} {\bibinfo
   {journal} {Science Robotics}\ }\textbf {\bibinfo {volume} {6}},\ \bibinfo
  {pages} {eabd0272} (\bibinfo {year} {2021})}\BibitemShut {NoStop}%
\bibitem [{\citenamefont {Chen}\ \emph {et~al.}(2025)\citenamefont {Chen},
  \citenamefont {Fan}, \citenamefont {Fischer}, \citenamefont {Ghosh},
  \citenamefont {Göpfrich}, \citenamefont {Golestanian}, \citenamefont {Hess},
  \citenamefont {Ma}, \citenamefont {Nelson}, \citenamefont {Patiño~Padial},
  \citenamefont {Tang}, \citenamefont {Villa}, \citenamefont {Wang},
  \citenamefont {Zhang}, \citenamefont {Sen},\ and\ \citenamefont
  {Sánchez}}]{chen_roadmap_2025}%
  \BibitemOpen
  \bibfield  {author} {\bibinfo {author} {\bibfnamefont {S.}~\bibnamefont
  {Chen}}, \bibinfo {author} {\bibfnamefont {D.~E.}\ \bibnamefont {Fan}},
  \bibinfo {author} {\bibfnamefont {P.}~\bibnamefont {Fischer}}, \bibinfo
  {author} {\bibfnamefont {A.}~\bibnamefont {Ghosh}}, \bibinfo {author}
  {\bibfnamefont {K.}~\bibnamefont {Göpfrich}}, \bibinfo {author}
  {\bibfnamefont {R.}~\bibnamefont {Golestanian}}, \bibinfo {author}
  {\bibfnamefont {H.}~\bibnamefont {Hess}}, \bibinfo {author} {\bibfnamefont
  {X.}~\bibnamefont {Ma}}, \bibinfo {author} {\bibfnamefont {B.~J.}\
  \bibnamefont {Nelson}}, \bibinfo {author} {\bibfnamefont {T.}~\bibnamefont
  {Patiño~Padial}}, \bibinfo {author} {\bibfnamefont {J.}~\bibnamefont
  {Tang}}, \bibinfo {author} {\bibfnamefont {K.}~\bibnamefont {Villa}},
  \bibinfo {author} {\bibfnamefont {W.}~\bibnamefont {Wang}}, \bibinfo {author}
  {\bibfnamefont {L.}~\bibnamefont {Zhang}}, \bibinfo {author} {\bibfnamefont
  {A.}~\bibnamefont {Sen}},\ and\ \bibinfo {author} {\bibfnamefont
  {S.}~\bibnamefont {Sánchez}},\ }\bibfield  {title} {{\selectlanguage
  {en}\bibinfo {title} {A roadmap for next-generation nanomotors}},\ }\href
  {https://doi.org/10.1038/s41565-025-01962-9} {\bibfield  {journal} {\bibinfo
  {journal} {Nature Nanotechnology}\ }\textbf {\bibinfo {volume} {20}},\
  \bibinfo {pages} {990} (\bibinfo {year} {2025})}\BibitemShut {NoStop}%
\bibitem [{\citenamefont {Kawamata}\ \emph {et~al.}(2024)\citenamefont
  {Kawamata}, \citenamefont {Nishiyama}, \citenamefont {Matsumoto},
  \citenamefont {Ichiseki}, \citenamefont {Keya}, \citenamefont {Okuyama},
  \citenamefont {Ichikawa}, \citenamefont {Kabir}, \citenamefont {Sato},
  \citenamefont {Inoue}, \citenamefont {Murata}, \citenamefont {Sada},
  \citenamefont {Kakugo},\ and\ \citenamefont
  {Nomura}}]{kawamata_autonomous_2024}%
  \BibitemOpen
  \bibfield  {author} {\bibinfo {author} {\bibfnamefont {I.}~\bibnamefont
  {Kawamata}}, \bibinfo {author} {\bibfnamefont {K.}~\bibnamefont {Nishiyama}},
  \bibinfo {author} {\bibfnamefont {D.}~\bibnamefont {Matsumoto}}, \bibinfo
  {author} {\bibfnamefont {S.}~\bibnamefont {Ichiseki}}, \bibinfo {author}
  {\bibfnamefont {J.~J.}\ \bibnamefont {Keya}}, \bibinfo {author}
  {\bibfnamefont {K.}~\bibnamefont {Okuyama}}, \bibinfo {author} {\bibfnamefont
  {M.}~\bibnamefont {Ichikawa}}, \bibinfo {author} {\bibfnamefont {A.~M.~R.}\
  \bibnamefont {Kabir}}, \bibinfo {author} {\bibfnamefont {Y.}~\bibnamefont
  {Sato}}, \bibinfo {author} {\bibfnamefont {D.}~\bibnamefont {Inoue}},
  \bibinfo {author} {\bibfnamefont {S.}~\bibnamefont {Murata}}, \bibinfo
  {author} {\bibfnamefont {K.}~\bibnamefont {Sada}}, \bibinfo {author}
  {\bibfnamefont {A.}~\bibnamefont {Kakugo}},\ and\ \bibinfo {author}
  {\bibfnamefont {S.-i.~M.}\ \bibnamefont {Nomura}},\ }\bibfield  {title}
  {{\selectlanguage {en}\bibinfo {title} {Autonomous assembly and disassembly
  of gliding molecular robots regulated by a {DNA}-based molecular
  controller}},\ }\href {https://doi.org/10.1126/sciadv.adn4490} {\bibfield
  {journal} {\bibinfo  {journal} {Science Advances}\ }\textbf {\bibinfo
  {volume} {10}},\ \bibinfo {pages} {eadn4490} (\bibinfo {year}
  {2024})}\BibitemShut {NoStop}%
\bibitem [{\citenamefont {Keya}\ \emph {et~al.}(2018)\citenamefont {Keya},
  \citenamefont {Suzuki}, \citenamefont {Kabir}, \citenamefont {Inoue},
  \citenamefont {Asanuma}, \citenamefont {Sada}, \citenamefont {Hess},
  \citenamefont {Kuzuya},\ and\ \citenamefont
  {Kakugo}}]{keya_dna-assisted_2018}%
  \BibitemOpen
  \bibfield  {author} {\bibinfo {author} {\bibfnamefont {J.~J.}\ \bibnamefont
  {Keya}}, \bibinfo {author} {\bibfnamefont {R.}~\bibnamefont {Suzuki}},
  \bibinfo {author} {\bibfnamefont {A.~M.~R.}\ \bibnamefont {Kabir}}, \bibinfo
  {author} {\bibfnamefont {D.}~\bibnamefont {Inoue}}, \bibinfo {author}
  {\bibfnamefont {H.}~\bibnamefont {Asanuma}}, \bibinfo {author} {\bibfnamefont
  {K.}~\bibnamefont {Sada}}, \bibinfo {author} {\bibfnamefont {H.}~\bibnamefont
  {Hess}}, \bibinfo {author} {\bibfnamefont {A.}~\bibnamefont {Kuzuya}},\ and\
  \bibinfo {author} {\bibfnamefont {A.}~\bibnamefont {Kakugo}},\ }\bibfield
  {title} {{\selectlanguage {en}\bibinfo {title} {{DNA}-assisted swarm control
  in a biomolecular motor system}},\ }\href
  {https://doi.org/10.1038/s41467-017-02778-5} {\bibfield  {journal} {\bibinfo
  {journal} {Nature Communications}\ }\textbf {\bibinfo {volume} {9}},\
  \bibinfo {pages} {453} (\bibinfo {year} {2018})}\BibitemShut {NoStop}%
\bibitem [{\citenamefont {Akter}\ \emph {et~al.}(2022)\citenamefont {Akter},
  \citenamefont {Keya}, \citenamefont {Kayano}, \citenamefont {Kabir},
  \citenamefont {Inoue}, \citenamefont {Hess}, \citenamefont {Sada},
  \citenamefont {Kuzuya}, \citenamefont {Asanuma},\ and\ \citenamefont
  {Kakugo}}]{akter_cooperative_2022}%
  \BibitemOpen
  \bibfield  {author} {\bibinfo {author} {\bibfnamefont {M.}~\bibnamefont
  {Akter}}, \bibinfo {author} {\bibfnamefont {J.~J.}\ \bibnamefont {Keya}},
  \bibinfo {author} {\bibfnamefont {K.}~\bibnamefont {Kayano}}, \bibinfo
  {author} {\bibfnamefont {A.~M.~R.}\ \bibnamefont {Kabir}}, \bibinfo {author}
  {\bibfnamefont {D.}~\bibnamefont {Inoue}}, \bibinfo {author} {\bibfnamefont
  {H.}~\bibnamefont {Hess}}, \bibinfo {author} {\bibfnamefont {K.}~\bibnamefont
  {Sada}}, \bibinfo {author} {\bibfnamefont {A.}~\bibnamefont {Kuzuya}},
  \bibinfo {author} {\bibfnamefont {H.}~\bibnamefont {Asanuma}},\ and\ \bibinfo
  {author} {\bibfnamefont {A.}~\bibnamefont {Kakugo}},\ }\bibfield  {title}
  {{\selectlanguage {en}\bibinfo {title} {Cooperative cargo transportation by a
  swarm of molecular machines}},\ }\href
  {https://doi.org/10.1126/scirobotics.abm0677} {\bibfield  {journal} {\bibinfo
   {journal} {Science Robotics}\ }\textbf {\bibinfo {volume} {7}},\ \bibinfo
  {pages} {eabm0677} (\bibinfo {year} {2022})}\BibitemShut {NoStop}%
\bibitem [{\citenamefont {Schaller}\ \emph {et~al.}(2010)\citenamefont
  {Schaller}, \citenamefont {Weber}, \citenamefont {Semmrich}, \citenamefont
  {Frey},\ and\ \citenamefont {Bausch}}]{schaller_polar_2010}%
  \BibitemOpen
  \bibfield  {author} {\bibinfo {author} {\bibfnamefont {V.}~\bibnamefont
  {Schaller}}, \bibinfo {author} {\bibfnamefont {C.}~\bibnamefont {Weber}},
  \bibinfo {author} {\bibfnamefont {C.}~\bibnamefont {Semmrich}}, \bibinfo
  {author} {\bibfnamefont {E.}~\bibnamefont {Frey}},\ and\ \bibinfo {author}
  {\bibfnamefont {A.~R.}\ \bibnamefont {Bausch}},\ }\bibfield  {title}
  {{\selectlanguage {en}\bibinfo {title} {Polar patterns of driven
  filaments}},\ }\href {https://doi.org/10.1038/nature09312} {\bibfield
  {journal} {\bibinfo  {journal} {Nature}\ }\textbf {\bibinfo {volume} {467}},\
  \bibinfo {pages} {73} (\bibinfo {year} {2010})}\BibitemShut {NoStop}%
\bibitem [{\citenamefont {Doostmohammadi}\ \emph {et~al.}(2018)\citenamefont
  {Doostmohammadi}, \citenamefont {Ignés-Mullol}, \citenamefont {Yeomans},\
  and\ \citenamefont {Sagués}}]{doostmohammadi_active_2018}%
  \BibitemOpen
  \bibfield  {author} {\bibinfo {author} {\bibfnamefont {A.}~\bibnamefont
  {Doostmohammadi}}, \bibinfo {author} {\bibfnamefont {J.}~\bibnamefont
  {Ignés-Mullol}}, \bibinfo {author} {\bibfnamefont {J.~M.}\ \bibnamefont
  {Yeomans}},\ and\ \bibinfo {author} {\bibfnamefont {F.}~\bibnamefont
  {Sagués}},\ }\bibfield  {title} {{\selectlanguage {en}\bibinfo {title}
  {Active nematics}},\ }\href {https://doi.org/10.1038/s41467-018-05666-8}
  {\bibfield  {journal} {\bibinfo  {journal} {Nature Communications}\ }\textbf
  {\bibinfo {volume} {9}},\ \bibinfo {pages} {3246} (\bibinfo {year}
  {2018})}\BibitemShut {NoStop}%
\bibitem [{\citenamefont {Sanchez}\ \emph {et~al.}(2012)\citenamefont
  {Sanchez}, \citenamefont {Chen}, \citenamefont {DeCamp}, \citenamefont
  {Heymann},\ and\ \citenamefont {Dogic}}]{sanchez_spontaneous_2012}%
  \BibitemOpen
  \bibfield  {author} {\bibinfo {author} {\bibfnamefont {T.}~\bibnamefont
  {Sanchez}}, \bibinfo {author} {\bibfnamefont {D.~T.~N.}\ \bibnamefont
  {Chen}}, \bibinfo {author} {\bibfnamefont {S.~J.}\ \bibnamefont {DeCamp}},
  \bibinfo {author} {\bibfnamefont {M.}~\bibnamefont {Heymann}},\ and\ \bibinfo
  {author} {\bibfnamefont {Z.}~\bibnamefont {Dogic}},\ }\bibfield  {title}
  {\bibinfo {title} {Spontaneous motion in hierarchically assembled active
  matter},\ }\href {https://doi.org/10.1038/nature11591} {\bibfield  {journal}
  {\bibinfo  {journal} {Nature}\ }\textbf {\bibinfo {volume} {491}},\ \bibinfo
  {pages} {431} (\bibinfo {year} {2012})}\BibitemShut {NoStop}%
\bibitem [{\citenamefont {Bricard}\ \emph {et~al.}(2013)\citenamefont
  {Bricard}, \citenamefont {Caussin}, \citenamefont {Desreumaux}, \citenamefont
  {Dauchot},\ and\ \citenamefont {Bartolo}}]{bricard_emergence_2013}%
  \BibitemOpen
  \bibfield  {author} {\bibinfo {author} {\bibfnamefont {A.}~\bibnamefont
  {Bricard}}, \bibinfo {author} {\bibfnamefont {J.-B.}\ \bibnamefont
  {Caussin}}, \bibinfo {author} {\bibfnamefont {N.}~\bibnamefont {Desreumaux}},
  \bibinfo {author} {\bibfnamefont {O.}~\bibnamefont {Dauchot}},\ and\ \bibinfo
  {author} {\bibfnamefont {D.}~\bibnamefont {Bartolo}},\ }\bibfield  {title}
  {{\selectlanguage {en}\bibinfo {title} {Emergence of macroscopic directed
  motion in populations of motile colloids}},\ }\href
  {https://doi.org/10.1038/nature12673} {\bibfield  {journal} {\bibinfo
  {journal} {Nature}\ }\textbf {\bibinfo {volume} {503}},\ \bibinfo {pages}
  {95} (\bibinfo {year} {2013})}\BibitemShut {NoStop}%
\bibitem [{\citenamefont {Narayan}\ \emph {et~al.}(2007)\citenamefont
  {Narayan}, \citenamefont {Ramaswamy},\ and\ \citenamefont
  {Menon}}]{narayan_long-lived_2007}%
  \BibitemOpen
  \bibfield  {author} {\bibinfo {author} {\bibfnamefont {V.}~\bibnamefont
  {Narayan}}, \bibinfo {author} {\bibfnamefont {S.}~\bibnamefont {Ramaswamy}},\
  and\ \bibinfo {author} {\bibfnamefont {N.}~\bibnamefont {Menon}},\ }\bibfield
   {title} {\bibinfo {title} {Long-lived giant number fluctuations in a
  swarming granular nematic},\ }\href@noop {} {\bibfield  {journal} {\bibinfo
  {journal} {Science}\ }\textbf {\bibinfo {volume} {317}},\ \bibinfo {pages}
  {105} (\bibinfo {year} {2007})}\BibitemShut {NoStop}%
\bibitem [{\citenamefont {Marchetti}\ \emph {et~al.}(2013)\citenamefont
  {Marchetti}, \citenamefont {Joanny}, \citenamefont {Ramaswamy}, \citenamefont
  {Liverpool}, \citenamefont {Prost}, \citenamefont {Rao},\ and\ \citenamefont
  {Simha}}]{marchetti_hydrodynamics_2013}%
  \BibitemOpen
  \bibfield  {author} {\bibinfo {author} {\bibfnamefont {M.~C.}\ \bibnamefont
  {Marchetti}}, \bibinfo {author} {\bibfnamefont {J.-F.}\ \bibnamefont
  {Joanny}}, \bibinfo {author} {\bibfnamefont {S.}~\bibnamefont {Ramaswamy}},
  \bibinfo {author} {\bibfnamefont {T.~B.}\ \bibnamefont {Liverpool}}, \bibinfo
  {author} {\bibfnamefont {J.}~\bibnamefont {Prost}}, \bibinfo {author}
  {\bibfnamefont {M.}~\bibnamefont {Rao}},\ and\ \bibinfo {author}
  {\bibfnamefont {R.~A.}\ \bibnamefont {Simha}},\ }\bibfield  {title} {\bibinfo
  {title} {Hydrodynamics of soft active matter},\ }\href@noop {} {\bibfield
  {journal} {\bibinfo  {journal} {Reviews of Modern Physics}\ }\textbf
  {\bibinfo {volume} {85}},\ \bibinfo {pages} {1143} (\bibinfo {year}
  {2013})}\BibitemShut {NoStop}%
\bibitem [{\citenamefont {Toner}\ \emph {et~al.}(2005)\citenamefont {Toner},
  \citenamefont {Tu},\ and\ \citenamefont
  {Ramaswamy}}]{toner_hydrodynamics_2005}%
  \BibitemOpen
  \bibfield  {author} {\bibinfo {author} {\bibfnamefont {J.}~\bibnamefont
  {Toner}}, \bibinfo {author} {\bibfnamefont {Y.}~\bibnamefont {Tu}},\ and\
  \bibinfo {author} {\bibfnamefont {S.}~\bibnamefont {Ramaswamy}},\ }\bibfield
  {title} {{\selectlanguage {en}\bibinfo {title} {Hydrodynamics and phases of
  flocks}},\ }\href {https://doi.org/10.1016/j.aop.2005.04.011} {\bibfield
  {journal} {\bibinfo  {journal} {Annals of Physics}\ }\textbf {\bibinfo
  {volume} {318}},\ \bibinfo {pages} {170} (\bibinfo {year}
  {2005})}\BibitemShut {NoStop}%
\bibitem [{\citenamefont {Chaté}(2020)}]{chate_dry_nodate}%
  \BibitemOpen
  \bibfield  {author} {\bibinfo {author} {\bibfnamefont {H.}~\bibnamefont
  {Chaté}},\ }\bibfield  {title} {{\selectlanguage {en}\bibinfo {title} {Dry
  {Aligning} {Dilute} {Active} {Matter}}},\ }\href
  {https://doi.org/10.1146/annurev-conmatphys-031119-050752} {\bibfield
  {journal} {\bibinfo  {journal} {Annual Review of Condensed Matter Physics}\
  }\textbf {\bibinfo {volume} {11}},\ \bibinfo {pages} {189} (\bibinfo {year}
  {2020})}\BibitemShut {NoStop}%
\bibitem [{\citenamefont {Kurjahn}\ \emph {et~al.}(2024)\citenamefont
  {Kurjahn}, \citenamefont {Abbaspour}, \citenamefont {Papenfuß},
  \citenamefont {Bittihn}, \citenamefont {Golestanian}, \citenamefont
  {Mahault},\ and\ \citenamefont {Karpitschka}}]{kurjahn_collective_2024}%
  \BibitemOpen
  \bibfield  {author} {\bibinfo {author} {\bibfnamefont {M.}~\bibnamefont
  {Kurjahn}}, \bibinfo {author} {\bibfnamefont {L.}~\bibnamefont {Abbaspour}},
  \bibinfo {author} {\bibfnamefont {F.}~\bibnamefont {Papenfuß}}, \bibinfo
  {author} {\bibfnamefont {P.}~\bibnamefont {Bittihn}}, \bibinfo {author}
  {\bibfnamefont {R.}~\bibnamefont {Golestanian}}, \bibinfo {author}
  {\bibfnamefont {B.}~\bibnamefont {Mahault}},\ and\ \bibinfo {author}
  {\bibfnamefont {S.}~\bibnamefont {Karpitschka}},\ }\bibfield  {title}
  {{\selectlanguage {en}\bibinfo {title} {Collective self-caging of active
  filaments in virtual confinement}},\ }\href
  {https://doi.org/10.1038/s41467-024-52936-9} {\bibfield  {journal} {\bibinfo
  {journal} {Nature Communications}\ }\textbf {\bibinfo {volume} {15}},\
  \bibinfo {pages} {9122} (\bibinfo {year} {2024})}\BibitemShut {NoStop}%
\bibitem [{\citenamefont {Palacci}\ \emph {et~al.}(2013)\citenamefont
  {Palacci}, \citenamefont {Sacanna}, \citenamefont {Steinberg}, \citenamefont
  {Pine},\ and\ \citenamefont {Chaikin}}]{palacci_living_2013}%
  \BibitemOpen
  \bibfield  {author} {\bibinfo {author} {\bibfnamefont {J.}~\bibnamefont
  {Palacci}}, \bibinfo {author} {\bibfnamefont {S.}~\bibnamefont {Sacanna}},
  \bibinfo {author} {\bibfnamefont {A.~P.}\ \bibnamefont {Steinberg}}, \bibinfo
  {author} {\bibfnamefont {D.~J.}\ \bibnamefont {Pine}},\ and\ \bibinfo
  {author} {\bibfnamefont {P.~M.}\ \bibnamefont {Chaikin}},\ }\bibfield
  {title} {{\selectlanguage {en}\bibinfo {title} {Living {Crystals} of
  {Light}-{Activated} {Colloidal} {Surfers}}},\ }\href
  {https://doi.org/10.1126/science.1230020} {\bibfield  {journal} {\bibinfo
  {journal} {Science}\ }\textbf {\bibinfo {volume} {339}},\ \bibinfo {pages}
  {936} (\bibinfo {year} {2013})}\BibitemShut {NoStop}%
\bibitem [{\citenamefont {Van Der~Kolk}\ \emph {et~al.}(2023)\citenamefont {Van
  Der~Kolk}, \citenamefont {Raßhofer}, \citenamefont {Swiderski},
  \citenamefont {Haldar}, \citenamefont {Basu},\ and\ \citenamefont
  {Frey}}]{van_der_kolk_anomalous_2023}%
  \BibitemOpen
  \bibfield  {author} {\bibinfo {author} {\bibfnamefont {J.}~\bibnamefont {Van
  Der~Kolk}}, \bibinfo {author} {\bibfnamefont {F.}~\bibnamefont {Raßhofer}},
  \bibinfo {author} {\bibfnamefont {R.}~\bibnamefont {Swiderski}}, \bibinfo
  {author} {\bibfnamefont {A.}~\bibnamefont {Haldar}}, \bibinfo {author}
  {\bibfnamefont {A.}~\bibnamefont {Basu}},\ and\ \bibinfo {author}
  {\bibfnamefont {E.}~\bibnamefont {Frey}},\ }\bibfield  {title}
  {{\selectlanguage {en}\bibinfo {title} {Anomalous {Collective} {Dynamics} of
  {Autochemotactic} {Populations}}},\ }\href
  {https://doi.org/10.1103/PhysRevLett.131.088201} {\bibfield  {journal}
  {\bibinfo  {journal} {Physical Review Letters}\ }\textbf {\bibinfo {volume}
  {131}},\ \bibinfo {pages} {088201} (\bibinfo {year} {2023})}\BibitemShut
  {NoStop}%
\bibitem [{\citenamefont {Golestanian}(2019)}]{golestanian_phoretic_2019}%
  \BibitemOpen
  \bibfield  {author} {\bibinfo {author} {\bibfnamefont {R.}~\bibnamefont
  {Golestanian}},\ }\href {http://arxiv.org/abs/1909.03747} {{\selectlanguage
  {en}\bibinfo {title} {Phoretic {Active} {Matter}}}} (\bibinfo {year}
  {2019}),\ \bibinfo {note} {arXiv:1909.03747 [cond-mat,
  physics:physics]}\BibitemShut {NoStop}%
\bibitem [{\citenamefont {Suda}\ \emph {et~al.}(2021)\citenamefont {Suda},
  \citenamefont {Suda}, \citenamefont {Ohmura},\ and\ \citenamefont
  {Ichikawa}}]{suda_straight--curvilinear_2021}%
  \BibitemOpen
  \bibfield  {author} {\bibinfo {author} {\bibfnamefont {S.}~\bibnamefont
  {Suda}}, \bibinfo {author} {\bibfnamefont {T.}~\bibnamefont {Suda}}, \bibinfo
  {author} {\bibfnamefont {T.}~\bibnamefont {Ohmura}},\ and\ \bibinfo {author}
  {\bibfnamefont {M.}~\bibnamefont {Ichikawa}},\ }\bibfield  {title}
  {{\selectlanguage {en}\bibinfo {title} {Straight-to-{Curvilinear} {Motion}
  {Transition} of a {Swimming} {Droplet} {Caused} by the {Susceptibility} to
  {Fluctuations}}},\ }\href {https://doi.org/10.1103/PhysRevLett.127.088005}
  {\bibfield  {journal} {\bibinfo  {journal} {Physical Review Letters}\
  }\textbf {\bibinfo {volume} {127}},\ \bibinfo {pages} {088005} (\bibinfo
  {year} {2021})}\BibitemShut {NoStop}%
\bibitem [{\citenamefont {Reichhardt}\ \emph {et~al.}(2022)\citenamefont
  {Reichhardt}, \citenamefont {Libál},\ and\ \citenamefont
  {Reichhardt}}]{reichhardt_future_2022}%
  \BibitemOpen
  \bibfield  {author} {\bibinfo {author} {\bibfnamefont {C.}~\bibnamefont
  {Reichhardt}}, \bibinfo {author} {\bibfnamefont {A.}~\bibnamefont {Libál}},\
  and\ \bibinfo {author} {\bibfnamefont {C.~J.~O.}\ \bibnamefont
  {Reichhardt}},\ }\bibfield  {title} {{\selectlanguage {en}\bibinfo {title}
  {Future directions for active matter on ordered substrates}},\ }\href
  {https://doi.org/10.1209/0295-5075/ac7c33} {\bibfield  {journal} {\bibinfo
  {journal} {Europhysics Letters}\ }\textbf {\bibinfo {volume} {139}},\
  \bibinfo {pages} {27001} (\bibinfo {year} {2022})}\BibitemShut {NoStop}%
\bibitem [{\citenamefont {Stoop}\ \emph {et~al.}(2020)\citenamefont {Stoop},
  \citenamefont {Straube}, \citenamefont {Johansen},\ and\ \citenamefont
  {Tierno}}]{stoop_collective_2020}%
  \BibitemOpen
  \bibfield  {author} {\bibinfo {author} {\bibfnamefont {R.~L.}\ \bibnamefont
  {Stoop}}, \bibinfo {author} {\bibfnamefont {A.~V.}\ \bibnamefont {Straube}},
  \bibinfo {author} {\bibfnamefont {T.~H.}\ \bibnamefont {Johansen}},\ and\
  \bibinfo {author} {\bibfnamefont {P.}~\bibnamefont {Tierno}},\ }\bibfield
  {title} {\bibinfo {title} {Collective directional locking of colloidal
  monolayers on a periodic substrate},\ }\href@noop {} {\bibfield  {journal}
  {\bibinfo  {journal} {Physical Review Letters}\ }\textbf {\bibinfo {volume}
  {124}},\ \bibinfo {pages} {058002} (\bibinfo {year} {2020})}\BibitemShut
  {NoStop}%
\bibitem [{\citenamefont {Inoue}\ \emph {et~al.}(2016)\citenamefont {Inoue},
  \citenamefont {Nitta}, \citenamefont {Kabir}, \citenamefont {Sada},
  \citenamefont {Gong}, \citenamefont {Konagaya},\ and\ \citenamefont
  {Kakugo}}]{inoue_sensing_2016}%
  \BibitemOpen
  \bibfield  {author} {\bibinfo {author} {\bibfnamefont {D.}~\bibnamefont
  {Inoue}}, \bibinfo {author} {\bibfnamefont {T.}~\bibnamefont {Nitta}},
  \bibinfo {author} {\bibfnamefont {A.~M.~R.}\ \bibnamefont {Kabir}}, \bibinfo
  {author} {\bibfnamefont {K.}~\bibnamefont {Sada}}, \bibinfo {author}
  {\bibfnamefont {J.~P.}\ \bibnamefont {Gong}}, \bibinfo {author}
  {\bibfnamefont {A.}~\bibnamefont {Konagaya}},\ and\ \bibinfo {author}
  {\bibfnamefont {A.}~\bibnamefont {Kakugo}},\ }\bibfield  {title}
  {{\selectlanguage {en}\bibinfo {title} {Sensing surface mechanical
  deformation using active probes driven by motor proteins}},\ }\href
  {https://doi.org/10.1038/ncomms12557} {\bibfield  {journal} {\bibinfo
  {journal} {Nature Communications}\ }\textbf {\bibinfo {volume} {7}},\
  \bibinfo {pages} {12557} (\bibinfo {year} {2016})}\BibitemShut {NoStop}%
\bibitem [{\citenamefont {Schakenraad}\ \emph {et~al.}(2020)\citenamefont
  {Schakenraad}, \citenamefont {Ravazzano}, \citenamefont {Sarkar},
  \citenamefont {Wondergem}, \citenamefont {Merks},\ and\ \citenamefont
  {Giomi}}]{schakenraad_topotaxis_2020}%
  \BibitemOpen
  \bibfield  {author} {\bibinfo {author} {\bibfnamefont {K.}~\bibnamefont
  {Schakenraad}}, \bibinfo {author} {\bibfnamefont {L.}~\bibnamefont
  {Ravazzano}}, \bibinfo {author} {\bibfnamefont {N.}~\bibnamefont {Sarkar}},
  \bibinfo {author} {\bibfnamefont {J.~A.~J.}\ \bibnamefont {Wondergem}},
  \bibinfo {author} {\bibfnamefont {R.~M.~H.}\ \bibnamefont {Merks}},\ and\
  \bibinfo {author} {\bibfnamefont {L.}~\bibnamefont {Giomi}},\ }\bibfield
  {title} {{\selectlanguage {en}\bibinfo {title} {Topotaxis of active
  {Brownian} particles}},\ }\href {https://doi.org/10.1103/PhysRevE.101.032602}
  {\bibfield  {journal} {\bibinfo  {journal} {Physical Review E}\ }\textbf
  {\bibinfo {volume} {101}},\ \bibinfo {pages} {032602} (\bibinfo {year}
  {2020})}\BibitemShut {NoStop}%
\bibitem [{\citenamefont {Morin}\ and\ \citenamefont
  {Bartolo}(2018)}]{morin_flowing_2018}%
  \BibitemOpen
  \bibfield  {author} {\bibinfo {author} {\bibfnamefont {A.}~\bibnamefont
  {Morin}}\ and\ \bibinfo {author} {\bibfnamefont {D.}~\bibnamefont
  {Bartolo}},\ }\bibfield  {title} {{\selectlanguage {en}\bibinfo {title}
  {Flowing {Active} {Liquids} in a {Pipe}: {Hysteretic} {Response} of {Polar}
  {Flocks} to {External} {Fields}}},\ }\href
  {https://doi.org/10.1103/PhysRevX.8.021037} {\bibfield  {journal} {\bibinfo
  {journal} {Physical Review X}\ }\textbf {\bibinfo {volume} {8}},\ \bibinfo
  {pages} {021037} (\bibinfo {year} {2018})}\BibitemShut {NoStop}%
\bibitem [{\citenamefont {Zhang}\ and\ \citenamefont
  {Koplik}(2012)}]{zhang_separation_2012}%
  \BibitemOpen
  \bibfield  {author} {\bibinfo {author} {\bibfnamefont {R.}~\bibnamefont
  {Zhang}}\ and\ \bibinfo {author} {\bibfnamefont {J.}~\bibnamefont {Koplik}},\
  }\bibfield  {title} {{\selectlanguage {en}\bibinfo {title} {Separation of
  nanoparticles by flow past a patterned substrate}},\ }\href
  {https://doi.org/10.1103/PhysRevE.85.026314} {\bibfield  {journal} {\bibinfo
  {journal} {Physical Review E}\ }\textbf {\bibinfo {volume} {85}},\ \bibinfo
  {pages} {026314} (\bibinfo {year} {2012})}\BibitemShut {NoStop}%
\bibitem [{\citenamefont {Morin}\ \emph {et~al.}(2017)\citenamefont {Morin},
  \citenamefont {Desreumaux}, \citenamefont {Caussin},\ and\ \citenamefont
  {Bartolo}}]{morin_distortion_2017}%
  \BibitemOpen
  \bibfield  {author} {\bibinfo {author} {\bibfnamefont {A.}~\bibnamefont
  {Morin}}, \bibinfo {author} {\bibfnamefont {N.}~\bibnamefont {Desreumaux}},
  \bibinfo {author} {\bibfnamefont {J.-B.}\ \bibnamefont {Caussin}},\ and\
  \bibinfo {author} {\bibfnamefont {D.}~\bibnamefont {Bartolo}},\ }\bibfield
  {title} {{\selectlanguage {en}\bibinfo {title} {Distortion and destruction of
  colloidal flocks in disordered environments}},\ }\href
  {https://doi.org/10.1038/nphys3903} {\bibfield  {journal} {\bibinfo
  {journal} {Nature Physics}\ }\textbf {\bibinfo {volume} {13}},\ \bibinfo
  {pages} {63} (\bibinfo {year} {2017})}\BibitemShut {NoStop}%
\bibitem [{\citenamefont {Ridgway}\ \emph {et~al.}(2023)\citenamefont
  {Ridgway}, \citenamefont {Dalwadi}, \citenamefont {Pearce},\ and\
  \citenamefont {Chapman}}]{ridgway_motility-induced_2023}%
  \BibitemOpen
  \bibfield  {author} {\bibinfo {author} {\bibfnamefont {W.~J.}\ \bibnamefont
  {Ridgway}}, \bibinfo {author} {\bibfnamefont {M.~P.}\ \bibnamefont
  {Dalwadi}}, \bibinfo {author} {\bibfnamefont {P.}~\bibnamefont {Pearce}},\
  and\ \bibinfo {author} {\bibfnamefont {S.~J.}\ \bibnamefont {Chapman}},\
  }\bibfield  {title} {{\selectlanguage {en}\bibinfo {title}
  {Motility-{Induced} {Phase} {Separation} {Mediated} by {Bacterial} {Quorum}
  {Sensing}}},\ }\href {https://doi.org/10.1103/PhysRevLett.131.228302}
  {\bibfield  {journal} {\bibinfo  {journal} {Physical Review Letters}\
  }\textbf {\bibinfo {volume} {131}},\ \bibinfo {pages} {228302} (\bibinfo
  {year} {2023})}\BibitemShut {NoStop}%
\bibitem [{\citenamefont {Reichhardt}\ and\ \citenamefont
  {Reichhardt}(2013)}]{reichhardt_dynamics_2013}%
  \BibitemOpen
  \bibfield  {author} {\bibinfo {author} {\bibfnamefont {C.}~\bibnamefont
  {Reichhardt}}\ and\ \bibinfo {author} {\bibfnamefont {C.~J.~O.}\ \bibnamefont
  {Reichhardt}},\ }\bibfield  {title} {\bibinfo {title} {Dynamics and
  separation of circularly moving particles in asymmetrically patterned
  arrays},\ }\href {https://doi.org/10.1103/PhysRevE.88.042306} {\bibfield
  {journal} {\bibinfo  {journal} {Physical Review E}\ }\textbf {\bibinfo
  {volume} {88}},\ \bibinfo {pages} {042306} (\bibinfo {year}
  {2013})}\BibitemShut {NoStop}%
\bibitem [{\citenamefont {Zheng}\ \emph {et~al.}(2023)\citenamefont {Zheng},
  \citenamefont {Chen}, \citenamefont {Jin}, \citenamefont {Wen}, \citenamefont
  {Mu}, \citenamefont {Wu}, \citenamefont {Wang}, \citenamefont {Tong},
  \citenamefont {Li}, \citenamefont {Hou},\ and\ \citenamefont
  {Tang}}]{zheng_photochromism_2023}%
  \BibitemOpen
  \bibfield  {author} {\bibinfo {author} {\bibfnamefont {J.}~\bibnamefont
  {Zheng}}, \bibinfo {author} {\bibfnamefont {J.}~\bibnamefont {Chen}},
  \bibinfo {author} {\bibfnamefont {Y.}~\bibnamefont {Jin}}, \bibinfo {author}
  {\bibfnamefont {Y.}~\bibnamefont {Wen}}, \bibinfo {author} {\bibfnamefont
  {Y.}~\bibnamefont {Mu}}, \bibinfo {author} {\bibfnamefont {C.}~\bibnamefont
  {Wu}}, \bibinfo {author} {\bibfnamefont {Y.}~\bibnamefont {Wang}}, \bibinfo
  {author} {\bibfnamefont {P.}~\bibnamefont {Tong}}, \bibinfo {author}
  {\bibfnamefont {Z.}~\bibnamefont {Li}}, \bibinfo {author} {\bibfnamefont
  {X.}~\bibnamefont {Hou}},\ and\ \bibinfo {author} {\bibfnamefont
  {J.}~\bibnamefont {Tang}},\ }\bibfield  {title} {{\selectlanguage
  {en}\bibinfo {title} {Photochromism from wavelength-selective colloidal phase
  segregation}},\ }\href {https://doi.org/10.1038/s41586-023-05873-4}
  {\bibfield  {journal} {\bibinfo  {journal} {Nature}\ }\textbf {\bibinfo
  {volume} {617}},\ \bibinfo {pages} {499} (\bibinfo {year}
  {2023})}\BibitemShut {NoStop}%
\bibitem [{\citenamefont {Hyman}\ \emph {et~al.}(2014)\citenamefont {Hyman},
  \citenamefont {Weber},\ and\ \citenamefont
  {Jülicher}}]{hyman_liquid-liquid_2014}%
  \BibitemOpen
  \bibfield  {author} {\bibinfo {author} {\bibfnamefont {A.~A.}\ \bibnamefont
  {Hyman}}, \bibinfo {author} {\bibfnamefont {C.~A.}\ \bibnamefont {Weber}},\
  and\ \bibinfo {author} {\bibfnamefont {F.}~\bibnamefont {Jülicher}},\
  }\bibfield  {title} {{\selectlanguage {en}\bibinfo {title} {Liquid-{Liquid}
  {Phase} {Separation} in {Biology}}},\ }\href
  {https://doi.org/10.1146/annurev-cellbio-100913-013325} {\bibfield  {journal}
  {\bibinfo  {journal} {Annual Review of Cell and Developmental Biology}\
  }\textbf {\bibinfo {volume} {30}},\ \bibinfo {pages} {39} (\bibinfo {year}
  {2014})}\BibitemShut {NoStop}%
\bibitem [{\citenamefont {Rahmani}\ \emph {et~al.}(2021)\citenamefont
  {Rahmani}, \citenamefont {Peruani},\ and\ \citenamefont
  {Romanczuk}}]{rahmani_topological_2021}%
  \BibitemOpen
  \bibfield  {author} {\bibinfo {author} {\bibfnamefont {P.}~\bibnamefont
  {Rahmani}}, \bibinfo {author} {\bibfnamefont {F.}~\bibnamefont {Peruani}},\
  and\ \bibinfo {author} {\bibfnamefont {P.}~\bibnamefont {Romanczuk}},\
  }\bibfield  {title} {\bibinfo {title} {Topological {Flocking} {Models} in
  {Spatially} {Heterogeneous} {Environments}},\ }\href
  {https://doi.org/10.1038/s42005-021-00708-y} {\bibfield  {journal} {\bibinfo
  {journal} {Commun. Phys.}\ }\textbf {\bibinfo {volume} {4}},\ \bibinfo
  {pages} {206} (\bibinfo {year} {2021})}\BibitemShut {NoStop}%
\bibitem [{\citenamefont {Aditi~Simha}\ and\ \citenamefont
  {Ramaswamy}(2002)}]{aditi_simha_hydrodynamic_2002}%
  \BibitemOpen
  \bibfield  {author} {\bibinfo {author} {\bibfnamefont {R.}~\bibnamefont
  {Aditi~Simha}}\ and\ \bibinfo {author} {\bibfnamefont {S.}~\bibnamefont
  {Ramaswamy}},\ }\bibfield  {title} {{\selectlanguage {en}\bibinfo {title}
  {Hydrodynamic {Fluctuations} and {Instabilities} in {Ordered} {Suspensions}
  of {Self}-{Propelled} {Particles}}},\ }\href
  {https://doi.org/10.1103/PhysRevLett.89.058101} {\bibfield  {journal}
  {\bibinfo  {journal} {Physical Review Letters}\ }\textbf {\bibinfo {volume}
  {89}},\ \bibinfo {pages} {058101} (\bibinfo {year} {2002})}\BibitemShut
  {NoStop}%
\bibitem [{\citenamefont {Chardac}\ \emph
  {et~al.}(2021{\natexlab{a}})\citenamefont {Chardac}, \citenamefont {Shankar},
  \citenamefont {Marchetti},\ and\ \citenamefont
  {Bartolo}}]{chardac_emergence_2021}%
  \BibitemOpen
  \bibfield  {author} {\bibinfo {author} {\bibfnamefont {A.}~\bibnamefont
  {Chardac}}, \bibinfo {author} {\bibfnamefont {S.}~\bibnamefont {Shankar}},
  \bibinfo {author} {\bibfnamefont {M.~C.}\ \bibnamefont {Marchetti}},\ and\
  \bibinfo {author} {\bibfnamefont {D.}~\bibnamefont {Bartolo}},\ }\bibfield
  {title} {{\selectlanguage {en}\bibinfo {title} {Emergence of dynamic vortex
  glasses in disordered polar active fluids}},\ }\href
  {https://doi.org/10.1073/pnas.2018218118} {\bibfield  {journal} {\bibinfo
  {journal} {Proceedings of the National Academy of Sciences}\ }\textbf
  {\bibinfo {volume} {118}},\ \bibinfo {pages} {e2018218118} (\bibinfo {year}
  {2021}{\natexlab{a}})}\BibitemShut {NoStop}%
\bibitem [{\citenamefont {Zhao}\ \emph {et~al.}(2023)\citenamefont {Zhao},
  \citenamefont {Košmrlj},\ and\ \citenamefont
  {Datta}}]{zhao_chemotactic_2023}%
  \BibitemOpen
  \bibfield  {author} {\bibinfo {author} {\bibfnamefont {H.}~\bibnamefont
  {Zhao}}, \bibinfo {author} {\bibfnamefont {A.}~\bibnamefont {Košmrlj}},\
  and\ \bibinfo {author} {\bibfnamefont {S.~S.}\ \bibnamefont {Datta}},\
  }\bibfield  {title} {{\selectlanguage {en}\bibinfo {title} {Chemotactic
  {Motility}-{Induced} {Phase} {Separation}}},\ }\href
  {https://doi.org/10.1103/PhysRevLett.131.118301} {\bibfield  {journal}
  {\bibinfo  {journal} {Physical Review Letters}\ }\textbf {\bibinfo {volume}
  {131}},\ \bibinfo {pages} {118301} (\bibinfo {year} {2023})}\BibitemShut
  {NoStop}%
\bibitem [{\citenamefont {Singh}\ and\ \citenamefont
  {Kumar}(2020)}]{singh_phase_2020}%
  \BibitemOpen
  \bibfield  {author} {\bibinfo {author} {\bibfnamefont {J.}~\bibnamefont
  {Singh}}\ and\ \bibinfo {author} {\bibfnamefont {A.~V.~A.}\ \bibnamefont
  {Kumar}},\ }\bibfield  {title} {{\selectlanguage {en}\bibinfo {title} {Phase
  separation in a two-dimensional binary colloidal mixture by quorum sensing
  activity}},\ }\href {https://doi.org/10.1103/PhysRevE.101.022606} {\bibfield
  {journal} {\bibinfo  {journal} {Physical Review E}\ }\textbf {\bibinfo
  {volume} {101}},\ \bibinfo {pages} {022606} (\bibinfo {year}
  {2020})}\BibitemShut {NoStop}%
\bibitem [{\citenamefont {Saha}\ \emph {et~al.}(2019)\citenamefont {Saha},
  \citenamefont {Ramaswamy},\ and\ \citenamefont
  {Golestanian}}]{saha_pairing_2019}%
  \BibitemOpen
  \bibfield  {author} {\bibinfo {author} {\bibfnamefont {S.}~\bibnamefont
  {Saha}}, \bibinfo {author} {\bibfnamefont {S.}~\bibnamefont {Ramaswamy}},\
  and\ \bibinfo {author} {\bibfnamefont {R.}~\bibnamefont {Golestanian}},\
  }\bibfield  {title} {{\selectlanguage {en}\bibinfo {title} {Pairing, waltzing
  and scattering of chemotactic active colloids}},\ }\href
  {https://doi.org/10.1088/1367-2630/ab20fd} {\bibfield  {journal} {\bibinfo
  {journal} {New Journal of Physics}\ }\textbf {\bibinfo {volume} {21}},\
  \bibinfo {pages} {063006} (\bibinfo {year} {2019})}\BibitemShut {NoStop}%
\bibitem [{\citenamefont {Stenhammar}\ \emph {et~al.}(2013)\citenamefont
  {Stenhammar}, \citenamefont {Tiribocchi}, \citenamefont {Allen},
  \citenamefont {Marenduzzo},\ and\ \citenamefont
  {Cates}}]{stenhammar_continuum_2013}%
  \BibitemOpen
  \bibfield  {author} {\bibinfo {author} {\bibfnamefont {J.}~\bibnamefont
  {Stenhammar}}, \bibinfo {author} {\bibfnamefont {A.}~\bibnamefont
  {Tiribocchi}}, \bibinfo {author} {\bibfnamefont {R.~J.}\ \bibnamefont
  {Allen}}, \bibinfo {author} {\bibfnamefont {D.}~\bibnamefont {Marenduzzo}},\
  and\ \bibinfo {author} {\bibfnamefont {M.~E.}\ \bibnamefont {Cates}},\
  }\bibfield  {title} {\bibinfo {title} {Continuum theory of phase separation
  kinetics for active {Brownian} particles},\ }\href@noop {} {\bibfield
  {journal} {\bibinfo  {journal} {Physical Review Letters}\ }\textbf {\bibinfo
  {volume} {111}},\ \bibinfo {pages} {145702} (\bibinfo {year}
  {2013})}\BibitemShut {NoStop}%
\bibitem [{\citenamefont {Zhou}\ and\ \citenamefont
  {Brady}(2026)}]{zhou_hydrodynamic_2026}%
  \BibitemOpen
  \bibfield  {author} {\bibinfo {author} {\bibfnamefont {T.}~\bibnamefont
  {Zhou}}\ and\ \bibinfo {author} {\bibfnamefont {J.~F.}\ \bibnamefont
  {Brady}},\ }\bibfield  {title} {{\selectlanguage {en}\bibinfo {title}
  {Hydrodynamic {Interactions} {Destroy} {Motility}-{Induced} {Phase}
  {Separation} in {Active} {Suspensions}}},\ }\href
  {https://doi.org/10.1103/jhhk-j5g9} {\bibfield  {journal} {\bibinfo
  {journal} {Physical Review Letters}\ }\textbf {\bibinfo {volume} {136}},\
  \bibinfo {pages} {088301} (\bibinfo {year} {2026})}\BibitemShut {NoStop}%
\bibitem [{\citenamefont {Dinelli}\ and\ \citenamefont
  {Muzzeddu}(2026)}]{dinelli_unifying_2026}%
  \BibitemOpen
  \bibfield  {author} {\bibinfo {author} {\bibfnamefont {A.}~\bibnamefont
  {Dinelli}}\ and\ \bibinfo {author} {\bibfnamefont {P.~L.}\ \bibnamefont
  {Muzzeddu}},\ }\href {https://doi.org/10.48550/arXiv.2604.09447}
  {{\selectlanguage {en}\bibinfo {title} {Unifying hydrodynamic theory for
  motility-regulated active matter: from single particles to interacting
  polymers}}} (\bibinfo {year} {2026}),\ \bibinfo {note} {arXiv:2604.09447
  [cond-mat.stat-mech]}\BibitemShut {NoStop}%
\bibitem [{\citenamefont {Cates}\ and\ \citenamefont
  {Tailleur}(2015)}]{cates_motility-induced_2015}%
  \BibitemOpen
  \bibfield  {author} {\bibinfo {author} {\bibfnamefont {M.~E.}\ \bibnamefont
  {Cates}}\ and\ \bibinfo {author} {\bibfnamefont {J.}~\bibnamefont
  {Tailleur}},\ }\bibfield  {title} {{\selectlanguage {en}\bibinfo {title}
  {Motility-{Induced} {Phase} {Separation}}},\ }\href
  {https://doi.org/10.1146/annurev-conmatphys-031214-014710} {\bibfield
  {journal} {\bibinfo  {journal} {Annual Review of Condensed Matter Physics}\
  }\textbf {\bibinfo {volume} {6}},\ \bibinfo {pages} {219} (\bibinfo {year}
  {2015})}\BibitemShut {NoStop}%
\bibitem [{\citenamefont {Tailleur}\ and\ \citenamefont
  {Cates}(2008)}]{tailleur_statistical_2008}%
  \BibitemOpen
  \bibfield  {author} {\bibinfo {author} {\bibfnamefont {J.}~\bibnamefont
  {Tailleur}}\ and\ \bibinfo {author} {\bibfnamefont {M.~E.}\ \bibnamefont
  {Cates}},\ }\bibfield  {title} {{\selectlanguage {en}\bibinfo {title}
  {Statistical {Mechanics} of {Interacting} {Run}-and-{Tumble} {Bacteria}}},\
  }\href {https://doi.org/10.1103/PhysRevLett.100.218103} {\bibfield  {journal}
  {\bibinfo  {journal} {Physical Review Letters}\ }\textbf {\bibinfo {volume}
  {100}},\ \bibinfo {pages} {218103} (\bibinfo {year} {2008})}\BibitemShut
  {NoStop}%
\bibitem [{\citenamefont {Hueschen}\ \emph {et~al.}(2024)\citenamefont
  {Hueschen}, \citenamefont {Segev-Zarko}, \citenamefont {Chen}, \citenamefont
  {LeGros}, \citenamefont {Larabell}, \citenamefont {Boothroyd}, \citenamefont
  {Phillips},\ and\ \citenamefont {Dunn}}]{hueschen_emergent_2024}%
  \BibitemOpen
  \bibfield  {author} {\bibinfo {author} {\bibfnamefont {C.~L.}\ \bibnamefont
  {Hueschen}}, \bibinfo {author} {\bibfnamefont {L.-a.}\ \bibnamefont
  {Segev-Zarko}}, \bibinfo {author} {\bibfnamefont {J.-H.}\ \bibnamefont
  {Chen}}, \bibinfo {author} {\bibfnamefont {M.~A.}\ \bibnamefont {LeGros}},
  \bibinfo {author} {\bibfnamefont {C.~A.}\ \bibnamefont {Larabell}}, \bibinfo
  {author} {\bibfnamefont {J.~C.}\ \bibnamefont {Boothroyd}}, \bibinfo {author}
  {\bibfnamefont {R.}~\bibnamefont {Phillips}},\ and\ \bibinfo {author}
  {\bibfnamefont {A.~R.}\ \bibnamefont {Dunn}},\ }\bibfield  {title}
  {{\selectlanguage {en}\bibinfo {title} {Emergent actin flows explain distinct
  modes of gliding motility}},\ }\href
  {https://doi.org/10.1038/s41567-024-02652-4} {\bibfield  {journal} {\bibinfo
  {journal} {Nature Physics}\ }\textbf {\bibinfo {volume} {20}},\ \bibinfo
  {pages} {1989} (\bibinfo {year} {2024})}\BibitemShut {NoStop}%
\bibitem [{\citenamefont {Marenduzzo}\ \emph {et~al.}(2007)\citenamefont
  {Marenduzzo}, \citenamefont {Orlandini},\ and\ \citenamefont
  {Yeomans}}]{marenduzzo_hydrodynamics_2007}%
  \BibitemOpen
  \bibfield  {author} {\bibinfo {author} {\bibfnamefont {D.}~\bibnamefont
  {Marenduzzo}}, \bibinfo {author} {\bibfnamefont {E.}~\bibnamefont
  {Orlandini}},\ and\ \bibinfo {author} {\bibfnamefont {J.~M.}\ \bibnamefont
  {Yeomans}},\ }\bibfield  {title} {{\selectlanguage {en}\bibinfo {title}
  {Hydrodynamics and {Rheology} of {Active} {Liquid} {Crystals}: {A}
  {Numerical} {Investigation}}},\ }\href
  {https://doi.org/10.1103/PhysRevLett.98.118102} {\bibfield  {journal}
  {\bibinfo  {journal} {Physical Review Letters}\ }\textbf {\bibinfo {volume}
  {98}},\ \bibinfo {pages} {118102} (\bibinfo {year} {2007})}\BibitemShut
  {NoStop}%
\bibitem [{\citenamefont {Sciortino}\ \emph {et~al.}(2023)\citenamefont
  {Sciortino}, \citenamefont {Neumann}, \citenamefont {Krüger}, \citenamefont
  {Maryshev}, \citenamefont {Teshima}, \citenamefont {Wolfrum}, \citenamefont
  {Frey},\ and\ \citenamefont {Bausch}}]{sciortino_polarity_2023}%
  \BibitemOpen
  \bibfield  {author} {\bibinfo {author} {\bibfnamefont {A.}~\bibnamefont
  {Sciortino}}, \bibinfo {author} {\bibfnamefont {L.~J.}\ \bibnamefont
  {Neumann}}, \bibinfo {author} {\bibfnamefont {T.}~\bibnamefont {Krüger}},
  \bibinfo {author} {\bibfnamefont {I.}~\bibnamefont {Maryshev}}, \bibinfo
  {author} {\bibfnamefont {T.~F.}\ \bibnamefont {Teshima}}, \bibinfo {author}
  {\bibfnamefont {B.}~\bibnamefont {Wolfrum}}, \bibinfo {author} {\bibfnamefont
  {E.}~\bibnamefont {Frey}},\ and\ \bibinfo {author} {\bibfnamefont {A.~R.}\
  \bibnamefont {Bausch}},\ }\bibfield  {title} {{\selectlanguage {en}\bibinfo
  {title} {Polarity and chirality control of an active fluid by passive nematic
  defects}},\ }\href {https://doi.org/10.1038/s41563-022-01432-w} {\bibfield
  {journal} {\bibinfo  {journal} {Nature Materials}\ }\textbf {\bibinfo
  {volume} {22}},\ \bibinfo {pages} {260} (\bibinfo {year} {2023})}\BibitemShut
  {NoStop}%
\bibitem [{\citenamefont {Brauns}\ \emph {et~al.}(2026)\citenamefont {Brauns},
  \citenamefont {O’Leary}, \citenamefont {Hernandez}, \citenamefont
  {Bowick},\ and\ \citenamefont {Marchetti}}]{brauns_active_2026}%
  \BibitemOpen
  \bibfield  {author} {\bibinfo {author} {\bibfnamefont {F.}~\bibnamefont
  {Brauns}}, \bibinfo {author} {\bibfnamefont {M.}~\bibnamefont {O’Leary}},
  \bibinfo {author} {\bibfnamefont {A.}~\bibnamefont {Hernandez}}, \bibinfo
  {author} {\bibfnamefont {M.~J.}\ \bibnamefont {Bowick}},\ and\ \bibinfo
  {author} {\bibfnamefont {M.~C.}\ \bibnamefont {Marchetti}},\ }\bibfield
  {title} {{\selectlanguage {en}\bibinfo {title} {Active {Solids}:
  {Topological} {Defect} {Self}-{Propulsion} {Without} {Flow}}},\ }\href
  {https://doi.org/10.1103/xv94-xpz2} {\bibfield  {journal} {\bibinfo
  {journal} {Physical Review Letters}\ }\textbf {\bibinfo {volume} {136}},\
  \bibinfo {pages} {058302} (\bibinfo {year} {2026})}\BibitemShut {NoStop}%
\bibitem [{\citenamefont {Vicsek}\ \emph {et~al.}(1995)\citenamefont {Vicsek},
  \citenamefont {Czirók}, \citenamefont {Ben-Jacob}, \citenamefont {Cohen},\
  and\ \citenamefont {Shochet}}]{vicsek_novel_1995}%
  \BibitemOpen
  \bibfield  {author} {\bibinfo {author} {\bibfnamefont {T.}~\bibnamefont
  {Vicsek}}, \bibinfo {author} {\bibfnamefont {A.}~\bibnamefont {Czirók}},
  \bibinfo {author} {\bibfnamefont {E.}~\bibnamefont {Ben-Jacob}}, \bibinfo
  {author} {\bibfnamefont {I.}~\bibnamefont {Cohen}},\ and\ \bibinfo {author}
  {\bibfnamefont {O.}~\bibnamefont {Shochet}},\ }\bibfield  {title}
  {{\selectlanguage {en}\bibinfo {title} {Novel {Type} of {Phase} {Transition}
  in a {System} of {Self}-{Driven} {Particles}}},\ }\href
  {https://doi.org/10.1103/PhysRevLett.75.1226} {\bibfield  {journal} {\bibinfo
   {journal} {Physical Review Letters}\ }\textbf {\bibinfo {volume} {75}},\
  \bibinfo {pages} {1226} (\bibinfo {year} {1995})}\BibitemShut {NoStop}%
\bibitem [{\citenamefont {Toner}\ and\ \citenamefont
  {Tu}(1998)}]{toner_flocks_1998}%
  \BibitemOpen
  \bibfield  {author} {\bibinfo {author} {\bibfnamefont {J.}~\bibnamefont
  {Toner}}\ and\ \bibinfo {author} {\bibfnamefont {Y.}~\bibnamefont {Tu}},\
  }\bibfield  {title} {{\selectlanguage {en}\bibinfo {title} {Flocks, herds,
  and schools: {A} quantitative theory of flocking}},\ }\href
  {https://doi.org/10.1103/PhysRevE.58.4828} {\bibfield  {journal} {\bibinfo
  {journal} {Physical Review E}\ }\textbf {\bibinfo {volume} {58}},\ \bibinfo
  {pages} {4828} (\bibinfo {year} {1998})}\BibitemShut {NoStop}%
\bibitem [{\citenamefont {Toner}\ and\ \citenamefont
  {Tu}(1995)}]{toner_long-range_1995}%
  \BibitemOpen
  \bibfield  {author} {\bibinfo {author} {\bibfnamefont {J.}~\bibnamefont
  {Toner}}\ and\ \bibinfo {author} {\bibfnamefont {Y.}~\bibnamefont {Tu}},\
  }\bibfield  {title} {{\selectlanguage {en}\bibinfo {title} {Long-{Range}
  {Order} in a {Two}-{Dimensional} {Dynamical} {XY} {Model}: {How} {Birds}
  {Fly} {Together}}},\ }\href {https://doi.org/10.1103/PhysRevLett.75.4326}
  {\bibfield  {journal} {\bibinfo  {journal} {Physical Review Letters}\
  }\textbf {\bibinfo {volume} {75}},\ \bibinfo {pages} {4326} (\bibinfo {year}
  {1995})}\BibitemShut {NoStop}%
\bibitem [{\citenamefont {Chen}\ \emph {et~al.}(2022)\citenamefont {Chen},
  \citenamefont {Lee}, \citenamefont {Maitra},\ and\ \citenamefont
  {Toner}}]{chen_packed_2022}%
  \BibitemOpen
  \bibfield  {author} {\bibinfo {author} {\bibfnamefont {L.}~\bibnamefont
  {Chen}}, \bibinfo {author} {\bibfnamefont {C.~F.}\ \bibnamefont {Lee}},
  \bibinfo {author} {\bibfnamefont {A.}~\bibnamefont {Maitra}},\ and\ \bibinfo
  {author} {\bibfnamefont {J.}~\bibnamefont {Toner}},\ }\bibfield  {title}
  {{\selectlanguage {en}\bibinfo {title} {Packed {Swarms} on {Dirt}:
  {Two}-{Dimensional} {Incompressible} {Flocks} with {Quenched} and {Annealed}
  {Disorder}}},\ }\href {https://doi.org/10.1103/PhysRevLett.129.188004}
  {\bibfield  {journal} {\bibinfo  {journal} {Physical Review Letters}\
  }\textbf {\bibinfo {volume} {129}},\ \bibinfo {pages} {188004} (\bibinfo
  {year} {2022})}\BibitemShut {NoStop}%
\bibitem [{\citenamefont {Solon}\ \emph {et~al.}(2022)\citenamefont {Solon},
  \citenamefont {Chaté}, \citenamefont {Toner},\ and\ \citenamefont
  {Tailleur}}]{solon_susceptibility_2022}%
  \BibitemOpen
  \bibfield  {author} {\bibinfo {author} {\bibfnamefont {A.}~\bibnamefont
  {Solon}}, \bibinfo {author} {\bibfnamefont {H.}~\bibnamefont {Chaté}},
  \bibinfo {author} {\bibfnamefont {J.}~\bibnamefont {Toner}},\ and\ \bibinfo
  {author} {\bibfnamefont {J.}~\bibnamefont {Tailleur}},\ }\bibfield  {title}
  {{\selectlanguage {en}\bibinfo {title} {Susceptibility of {Polar} {Flocks} to
  {Spatial} {Anisotropy}}},\ }\href
  {https://doi.org/10.1103/PhysRevLett.128.208004} {\bibfield  {journal}
  {\bibinfo  {journal} {Physical Review Letters}\ }\textbf {\bibinfo {volume}
  {128}},\ \bibinfo {pages} {208004} (\bibinfo {year} {2022})}\BibitemShut
  {NoStop}%
\bibitem [{\citenamefont {Karmakar}\ \emph {et~al.}(2024)\citenamefont
  {Karmakar}, \citenamefont {Chatterjee}, \citenamefont {Paul},\ and\
  \citenamefont {Rieger}}]{karmakar_consequence_2024}%
  \BibitemOpen
  \bibfield  {author} {\bibinfo {author} {\bibfnamefont {M.}~\bibnamefont
  {Karmakar}}, \bibinfo {author} {\bibfnamefont {S.}~\bibnamefont
  {Chatterjee}}, \bibinfo {author} {\bibfnamefont {R.}~\bibnamefont {Paul}},\
  and\ \bibinfo {author} {\bibfnamefont {H.}~\bibnamefont {Rieger}},\
  }\bibfield  {title} {{\selectlanguage {en}\bibinfo {title} {Consequence of
  anisotropy on flocking: the discretized {Vicsek} model}},\ }\href
  {https://doi.org/10.1088/1367-2630/ad3ea7} {\bibfield  {journal} {\bibinfo
  {journal} {New Journal of Physics}\ }\textbf {\bibinfo {volume} {26}},\
  \bibinfo {pages} {043023} (\bibinfo {year} {2024})}\BibitemShut {NoStop}%
\bibitem [{\citenamefont {Beppu}\ and\ \citenamefont
  {Timonen}(2024)}]{beppu_magnetically_2024}%
  \BibitemOpen
  \bibfield  {author} {\bibinfo {author} {\bibfnamefont {K.}~\bibnamefont
  {Beppu}}\ and\ \bibinfo {author} {\bibfnamefont {J.~V.~I.}\ \bibnamefont
  {Timonen}},\ }\bibfield  {title} {{\selectlanguage {en}\bibinfo {title}
  {Magnetically controlled bacterial turbulence}},\ }\href
  {https://doi.org/10.1038/s42005-024-01707-5} {\bibfield  {journal} {\bibinfo
  {journal} {Communications Physics}\ }\textbf {\bibinfo {volume} {7}},\
  \bibinfo {pages} {216} (\bibinfo {year} {2024})}\BibitemShut {NoStop}%
\bibitem [{\citenamefont {Toner}\ \emph {et~al.}(2018)\citenamefont {Toner},
  \citenamefont {Guttenberg},\ and\ \citenamefont
  {Tu}}]{toner_swarming_2018-1}%
  \BibitemOpen
  \bibfield  {author} {\bibinfo {author} {\bibfnamefont {J.}~\bibnamefont
  {Toner}}, \bibinfo {author} {\bibfnamefont {N.}~\bibnamefont {Guttenberg}},\
  and\ \bibinfo {author} {\bibfnamefont {Y.}~\bibnamefont {Tu}},\ }\bibfield
  {title} {{\selectlanguage {en}\bibinfo {title} {Swarming in the {Dirt}:
  {Ordered} {Flocks} with {Quenched} {Disorder}}},\ }\href
  {https://doi.org/10.1103/PhysRevLett.121.248002} {\bibfield  {journal}
  {\bibinfo  {journal} {Physical Review Letters}\ }\textbf {\bibinfo {volume}
  {121}},\ \bibinfo {pages} {248002} (\bibinfo {year} {2018})}\BibitemShut
  {NoStop}%
\bibitem [{\citenamefont {Chen}\ \emph {et~al.}(2018)\citenamefont {Chen},
  \citenamefont {Lee},\ and\ \citenamefont {Toner}}]{chen_squeezed_2018}%
  \BibitemOpen
  \bibfield  {author} {\bibinfo {author} {\bibfnamefont {L.}~\bibnamefont
  {Chen}}, \bibinfo {author} {\bibfnamefont {C.~F.}\ \bibnamefont {Lee}},\ and\
  \bibinfo {author} {\bibfnamefont {J.}~\bibnamefont {Toner}},\ }\bibfield
  {title} {{\selectlanguage {en}\bibinfo {title} {Squeezed in three dimensions,
  moving in two: {Hydrodynamic} theory of three-dimensional incompressible
  easy-plane polar active fluids}},\ }\href
  {https://doi.org/10.1103/PhysRevE.98.040602} {\bibfield  {journal} {\bibinfo
  {journal} {Physical Review E}\ }\textbf {\bibinfo {volume} {98}},\ \bibinfo
  {pages} {040602} (\bibinfo {year} {2018})}\BibitemShut {NoStop}%
\bibitem [{\citenamefont {Duan}\ \emph {et~al.}(2021)\citenamefont {Duan},
  \citenamefont {Mahault}, \citenamefont {Ma}, \citenamefont {Shi},\ and\
  \citenamefont {Chaté}}]{duan_breakdown_2021}%
  \BibitemOpen
  \bibfield  {author} {\bibinfo {author} {\bibfnamefont {Y.}~\bibnamefont
  {Duan}}, \bibinfo {author} {\bibfnamefont {B.}~\bibnamefont {Mahault}},
  \bibinfo {author} {\bibfnamefont {Y.-q.}\ \bibnamefont {Ma}}, \bibinfo
  {author} {\bibfnamefont {X.-q.}\ \bibnamefont {Shi}},\ and\ \bibinfo {author}
  {\bibfnamefont {H.}~\bibnamefont {Chaté}},\ }\bibfield  {title}
  {{\selectlanguage {en}\bibinfo {title} {Breakdown of {Ergodicity} and
  {Self}-{Averaging} in {Polar} {Flocks} with {Quenched} {Disorder}}},\ }\href
  {https://doi.org/10.1103/PhysRevLett.126.178001} {\bibfield  {journal}
  {\bibinfo  {journal} {Physical Review Letters}\ }\textbf {\bibinfo {volume}
  {126}},\ \bibinfo {pages} {178001} (\bibinfo {year} {2021})}\BibitemShut
  {NoStop}%
\bibitem [{\citenamefont {Shankar}\ \emph {et~al.}(2022)\citenamefont
  {Shankar}, \citenamefont {Souslov}, \citenamefont {Bowick}, \citenamefont
  {Marchetti},\ and\ \citenamefont {Vitelli}}]{shankar_topological_2022}%
  \BibitemOpen
  \bibfield  {author} {\bibinfo {author} {\bibfnamefont {S.}~\bibnamefont
  {Shankar}}, \bibinfo {author} {\bibfnamefont {A.}~\bibnamefont {Souslov}},
  \bibinfo {author} {\bibfnamefont {M.~J.}\ \bibnamefont {Bowick}}, \bibinfo
  {author} {\bibfnamefont {M.~C.}\ \bibnamefont {Marchetti}},\ and\ \bibinfo
  {author} {\bibfnamefont {V.}~\bibnamefont {Vitelli}},\ }\bibfield  {title}
  {\bibinfo {title} {Topological active matter},\ }\href
  {https://doi.org/10.1038/s42254-022-00445-3} {\bibfield  {journal} {\bibinfo
  {journal} {Nature Reviews Physics}\ }\textbf {\bibinfo {volume} {4}},\
  \bibinfo {pages} {380} (\bibinfo {year} {2022})}\BibitemShut {NoStop}%
\bibitem [{\citenamefont {Bowick}\ \emph {et~al.}(2022)\citenamefont {Bowick},
  \citenamefont {Fakhri}, \citenamefont {Marchetti},\ and\ \citenamefont
  {Ramaswamy}}]{bowick_symmetry_2022}%
  \BibitemOpen
  \bibfield  {author} {\bibinfo {author} {\bibfnamefont {M.~J.}\ \bibnamefont
  {Bowick}}, \bibinfo {author} {\bibfnamefont {N.}~\bibnamefont {Fakhri}},
  \bibinfo {author} {\bibfnamefont {M.~C.}\ \bibnamefont {Marchetti}},\ and\
  \bibinfo {author} {\bibfnamefont {S.}~\bibnamefont {Ramaswamy}},\ }\bibfield
  {title} {{\selectlanguage {en}\bibinfo {title} {Symmetry, {Thermodynamics},
  and {Topology} in {Active} {Matter}}},\ }\href
  {https://doi.org/10.1103/PhysRevX.12.010501} {\bibfield  {journal} {\bibinfo
  {journal} {Physical Review X}\ }\textbf {\bibinfo {volume} {12}},\ \bibinfo
  {pages} {010501} (\bibinfo {year} {2022})}\BibitemShut {NoStop}%
\bibitem [{\citenamefont {Angheluta}\ \emph {et~al.}(2026)\citenamefont
  {Angheluta}, \citenamefont {Lång}, \citenamefont {Lång},\ and\
  \citenamefont {Bøe}}]{angheluta_full-integer_nodate}%
  \BibitemOpen
  \bibfield  {author} {\bibinfo {author} {\bibfnamefont {L.}~\bibnamefont
  {Angheluta}}, \bibinfo {author} {\bibfnamefont {A.}~\bibnamefont {Lång}},
  \bibinfo {author} {\bibfnamefont {E.}~\bibnamefont {Lång}},\ and\ \bibinfo
  {author} {\bibfnamefont {S.~O.}\ \bibnamefont {Bøe}},\ }\bibfield  {title}
  {{\selectlanguage {en}\bibinfo {title} {Full-{Integer} {Topological}
  {Defects} in {Polar} {Active} {Matter}: {From} {Collective} {Migration} to
  {Tissue} {Patterning}}},\ }\href
  {https://doi.org/10.1146/annurev-conmatphys-031620-105420} {\bibfield
  {journal} {\bibinfo  {journal} {Annual Review of Condensed Matter Physics}\
  }\textbf {\bibinfo {volume} {17}},\ \bibinfo {pages} {305} (\bibinfo {year}
  {2026})}\BibitemShut {NoStop}%
\bibitem [{\citenamefont {Chardac}\ \emph
  {et~al.}(2021{\natexlab{b}})\citenamefont {Chardac}, \citenamefont
  {Hoffmann}, \citenamefont {Poupart}, \citenamefont {Giomi},\ and\
  \citenamefont {Bartolo}}]{chardac_topology-driven_2021}%
  \BibitemOpen
  \bibfield  {author} {\bibinfo {author} {\bibfnamefont {A.}~\bibnamefont
  {Chardac}}, \bibinfo {author} {\bibfnamefont {L.~A.}\ \bibnamefont
  {Hoffmann}}, \bibinfo {author} {\bibfnamefont {Y.}~\bibnamefont {Poupart}},
  \bibinfo {author} {\bibfnamefont {L.}~\bibnamefont {Giomi}},\ and\ \bibinfo
  {author} {\bibfnamefont {D.}~\bibnamefont {Bartolo}},\ }\bibfield  {title}
  {{\selectlanguage {en}\bibinfo {title} {Topology-{Driven} {Ordering} of
  {Flocking} {Matter}}},\ }\href {https://doi.org/10.1103/PhysRevX.11.031069}
  {\bibfield  {journal} {\bibinfo  {journal} {Physical Review X}\ }\textbf
  {\bibinfo {volume} {11}},\ \bibinfo {pages} {031069} (\bibinfo {year}
  {2021}{\natexlab{b}})}\BibitemShut {NoStop}%
\bibitem [{\citenamefont {Amiri}\ \emph {et~al.}(2022)\citenamefont {Amiri},
  \citenamefont {Mueller},\ and\ \citenamefont
  {Doostmohammadi}}]{amiri_half-integer_2021}%
  \BibitemOpen
  \bibfield  {author} {\bibinfo {author} {\bibfnamefont {A.}~\bibnamefont
  {Amiri}}, \bibinfo {author} {\bibfnamefont {R.}~\bibnamefont {Mueller}},\
  and\ \bibinfo {author} {\bibfnamefont {A.}~\bibnamefont {Doostmohammadi}},\
  }\bibfield  {title} {\bibinfo {title} {Unifying polar and nematic active
  matter: emergence and co-existence of half-integer and full-integer
  topological defects},\ }\href {https://doi.org/10.1088/1751-8121/ac4abe}
  {\bibfield  {journal} {\bibinfo  {journal} {Journal of Physics A:
  Mathematical and Theoretical}\ }\textbf {\bibinfo {volume} {55}},\ \bibinfo
  {pages} {094002} (\bibinfo {year} {2022})}\BibitemShut {NoStop}%
\bibitem [{\citenamefont {Rønning}\ \emph {et~al.}(2023)\citenamefont
  {Rønning}, \citenamefont {Renaud}, \citenamefont {Doostmohammadi},\ and\
  \citenamefont {Angheluta}}]{ronning_spontaneous_2023}%
  \BibitemOpen
  \bibfield  {author} {\bibinfo {author} {\bibfnamefont {J.}~\bibnamefont
  {Rønning}}, \bibinfo {author} {\bibfnamefont {J.}~\bibnamefont {Renaud}},
  \bibinfo {author} {\bibfnamefont {A.}~\bibnamefont {Doostmohammadi}},\ and\
  \bibinfo {author} {\bibfnamefont {L.}~\bibnamefont {Angheluta}},\ }\bibfield
  {title} {\bibinfo {title} {Spontaneous {Flows} and {Dynamics} of
  {Full}-{Integer} {Topological} {Defects} in {Polar} {Active} {Matter}},\
  }\href {https://doi.org/10.1039/D3SM00316G} {\bibfield  {journal} {\bibinfo
  {journal} {Soft Matter}\ }\textbf {\bibinfo {volume} {19}},\ \bibinfo {pages}
  {7513} (\bibinfo {year} {2023})}\BibitemShut {NoStop}%
\bibitem [{\citenamefont {Okuma}\ and\ \citenamefont
  {Sato}(2023)}]{okuma_non-hermitian_2023}%
  \BibitemOpen
  \bibfield  {author} {\bibinfo {author} {\bibfnamefont {N.}~\bibnamefont
  {Okuma}}\ and\ \bibinfo {author} {\bibfnamefont {M.}~\bibnamefont {Sato}},\
  }\bibfield  {title} {{\selectlanguage {en}\bibinfo {title} {Non-{Hermitian}
  {Topological} {Phenomena}: {A} {Review}}},\ }\href
  {https://doi.org/10.1146/annurev-conmatphys-040521-033133} {\bibfield
  {journal} {\bibinfo  {journal} {Annual Review of Condensed Matter Physics}\
  }\textbf {\bibinfo {volume} {14}},\ \bibinfo {pages} {83} (\bibinfo {year}
  {2023})}\BibitemShut {NoStop}%
\bibitem [{\citenamefont {Green}\ \emph {et~al.}(2020)\citenamefont {Green},
  \citenamefont {Armas}, \citenamefont {de~Boer},\ and\ \citenamefont
  {Giomi}}]{green_topological_2020}%
  \BibitemOpen
  \bibfield  {author} {\bibinfo {author} {\bibfnamefont {R.}~\bibnamefont
  {Green}}, \bibinfo {author} {\bibfnamefont {J.}~\bibnamefont {Armas}},
  \bibinfo {author} {\bibfnamefont {J.}~\bibnamefont {de~Boer}},\ and\ \bibinfo
  {author} {\bibfnamefont {L.}~\bibnamefont {Giomi}},\ }\href@noop {} {\bibinfo
  {title} {Topological {Waves} in {Passive} and {Active} {Fluids} on {Curved}
  {Surfaces}: {A} {Unified} {Picture}}} (\bibinfo {year} {2020}),\ \bibinfo
  {note} {\_eprint: 2011.12271}\BibitemShut {NoStop}%
\bibitem [{\citenamefont {Sone}\ \emph {et~al.}(2020)\citenamefont {Sone},
  \citenamefont {Ashida},\ and\ \citenamefont
  {Sagawa}}]{sone_exceptional_2020}%
  \BibitemOpen
  \bibfield  {author} {\bibinfo {author} {\bibfnamefont {K.}~\bibnamefont
  {Sone}}, \bibinfo {author} {\bibfnamefont {Y.}~\bibnamefont {Ashida}},\ and\
  \bibinfo {author} {\bibfnamefont {T.}~\bibnamefont {Sagawa}},\ }\bibfield
  {title} {{\selectlanguage {en}\bibinfo {title} {Exceptional non-{Hermitian}
  topological edge mode and its application to active matter}},\ }\href
  {https://doi.org/10.1038/s41467-020-19488-0} {\bibfield  {journal} {\bibinfo
  {journal} {Nature Communications}\ }\textbf {\bibinfo {volume} {11}},\
  \bibinfo {pages} {5745} (\bibinfo {year} {2020})}\BibitemShut {NoStop}%
\bibitem [{\citenamefont {Loehr}\ \emph {et~al.}(2016)\citenamefont {Loehr},
  \citenamefont {Loenne}, \citenamefont {Ernst}, \citenamefont {De~Las~Heras},\
  and\ \citenamefont {Fischer}}]{loehr_topological_2016}%
  \BibitemOpen
  \bibfield  {author} {\bibinfo {author} {\bibfnamefont {J.}~\bibnamefont
  {Loehr}}, \bibinfo {author} {\bibfnamefont {M.}~\bibnamefont {Loenne}},
  \bibinfo {author} {\bibfnamefont {A.}~\bibnamefont {Ernst}}, \bibinfo
  {author} {\bibfnamefont {D.}~\bibnamefont {De~Las~Heras}},\ and\ \bibinfo
  {author} {\bibfnamefont {T.~M.}\ \bibnamefont {Fischer}},\ }\bibfield
  {title} {{\selectlanguage {en}\bibinfo {title} {Topological protection of
  multiparticle dissipative transport}},\ }\href
  {https://doi.org/10.1038/ncomms11745} {\bibfield  {journal} {\bibinfo
  {journal} {Nature Communications}\ }\textbf {\bibinfo {volume} {7}},\
  \bibinfo {pages} {11745} (\bibinfo {year} {2016})}\BibitemShut {NoStop}%
\bibitem [{\citenamefont {Uchida}\ \emph {et~al.}(2026)\citenamefont {Uchida},
  \citenamefont {Nishiguchi},\ and\ \citenamefont
  {Takeuchi}}]{uchida_designing_2026}%
  \BibitemOpen
  \bibfield  {author} {\bibinfo {author} {\bibfnamefont {Y.}~\bibnamefont
  {Uchida}}, \bibinfo {author} {\bibfnamefont {D.}~\bibnamefont {Nishiguchi}},\
  and\ \bibinfo {author} {\bibfnamefont {K.~A.}\ \bibnamefont {Takeuchi}},\
  }\href {https://doi.org/10.48550/arXiv.2601.08243} {{\selectlanguage
  {en}\bibinfo {title} {Designing topological edge states in bacterial active
  matter}}} (\bibinfo {year} {2026}),\ \bibinfo {note} {arXiv:2601.08243
  [cond-mat.soft]}\BibitemShut {NoStop}%
\bibitem [{\citenamefont {Kuroda}\ \emph {et~al.}(2026)\citenamefont {Kuroda},
  \citenamefont {Meyberg}, \citenamefont {Gardi}, \citenamefont {Speck},\ and\
  \citenamefont {Osat}}]{kuroda_designing_2026}%
  \BibitemOpen
  \bibfield  {author} {\bibinfo {author} {\bibfnamefont {Y.}~\bibnamefont
  {Kuroda}}, \bibinfo {author} {\bibfnamefont {E.}~\bibnamefont {Meyberg}},
  \bibinfo {author} {\bibfnamefont {G.}~\bibnamefont {Gardi}}, \bibinfo
  {author} {\bibfnamefont {T.}~\bibnamefont {Speck}},\ and\ \bibinfo {author}
  {\bibfnamefont {S.}~\bibnamefont {Osat}},\ }\href
  {https://doi.org/10.48550/arXiv.2606.31840} {{\selectlanguage {en}\bibinfo
  {title} {Designing topological edge currents in chiral active matter}}}
  (\bibinfo {year} {2026}),\ \bibinfo {note} {arXiv:2606.31840
  [cond-mat.soft]}\BibitemShut {NoStop}%
\bibitem [{SM()}]{SM}%
  \BibitemOpen
  \href@noop {} {}\bibinfo {note} {See the Supplemental Material appended to this
  article for detailed derivations, computational methods, additional numerical
  results, and supplementary figures. Supplemental Movies S1--S4 are provided as
  ancillary files.}\BibitemShut {Stop}%
\bibitem [{\citenamefont {Dean}(1996)}]{dean_langevin_1996}%
  \BibitemOpen
  \bibfield  {author} {\bibinfo {author} {\bibfnamefont {D.~S.}\ \bibnamefont
  {Dean}},\ }\bibfield  {title} {\bibinfo {title} {Langevin {Equation} for the
  {Density} of a {System} of {Interacting} {Langevin} {Processes}},\ }\href
  {https://doi.org/10.1088/0305-4470/29/24/001} {\bibfield  {journal} {\bibinfo
   {journal} {J. Phys. A: Math. Gen.}\ }\textbf {\bibinfo {volume} {29}},\
  \bibinfo {pages} {L613} (\bibinfo {year} {1996})}\BibitemShut {NoStop}%
\bibitem [{\citenamefont {Kawasaki}(1994)}]{kawasaki_stochastic_1994}%
  \BibitemOpen
  \bibfield  {author} {\bibinfo {author} {\bibfnamefont {K.}~\bibnamefont
  {Kawasaki}},\ }\bibfield  {title} {\bibinfo {title} {Stochastic {Model} of
  {Slow} {Dynamics} in {Supercooled} {Liquids} and {Dense} {Colloidal}
  {Suspensions}},\ }\href {https://doi.org/10.1016/0378-4371(94)90533-9}
  {\bibfield  {journal} {\bibinfo  {journal} {Physica A}\ }\textbf {\bibinfo
  {volume} {208}},\ \bibinfo {pages} {35} (\bibinfo {year} {1994})}\BibitemShut
  {NoStop}%
\bibitem [{\citenamefont {Lax}(1954)}]{lax_weak_1954}%
  \BibitemOpen
  \bibfield  {author} {\bibinfo {author} {\bibfnamefont {P.~D.}\ \bibnamefont
  {Lax}},\ }\bibfield  {title} {\bibinfo {title} {Weak {Solutions} of
  {Nonlinear} {Hyperbolic} {Equations} and {Their} {Numerical} {Computation}},\
  }\href {https://doi.org/10.1002/cpa.3160070112} {\bibfield  {journal}
  {\bibinfo  {journal} {Commun. Pure Appl. Math.}\ }\textbf {\bibinfo {volume}
  {7}},\ \bibinfo {pages} {159} (\bibinfo {year} {1954})}\BibitemShut {NoStop}%
\bibitem [{\citenamefont {Shu}\ and\ \citenamefont
  {Osher}(1988)}]{shu_efficient_1988}%
  \BibitemOpen
  \bibfield  {author} {\bibinfo {author} {\bibfnamefont {C.-W.}\ \bibnamefont
  {Shu}}\ and\ \bibinfo {author} {\bibfnamefont {S.}~\bibnamefont {Osher}},\
  }\bibfield  {title} {\bibinfo {title} {Efficient {Implementation} of
  {Essentially} {Non}-{Oscillatory} {Shock}-{Capturing} {Schemes}},\ }\href
  {https://doi.org/10.1016/0021-9991(88)90177-5} {\bibfield  {journal}
  {\bibinfo  {journal} {J. Comput. Phys.}\ }\textbf {\bibinfo {volume} {77}},\
  \bibinfo {pages} {439} (\bibinfo {year} {1988})}\BibitemShut {NoStop}%
\bibitem [{\citenamefont {Harten}\ \emph {et~al.}(1987)\citenamefont {Harten},
  \citenamefont {Engquist}, \citenamefont {Osher},\ and\ \citenamefont
  {Chakravarthy}}]{harten_uniformly_1987}%
  \BibitemOpen
  \bibfield  {author} {\bibinfo {author} {\bibfnamefont {A.}~\bibnamefont
  {Harten}}, \bibinfo {author} {\bibfnamefont {B.}~\bibnamefont {Engquist}},
  \bibinfo {author} {\bibfnamefont {S.}~\bibnamefont {Osher}},\ and\ \bibinfo
  {author} {\bibfnamefont {S.~R.}\ \bibnamefont {Chakravarthy}},\ }\bibfield
  {title} {\bibinfo {title} {Uniformly {High} {Order} {Accurate} {Essentially}
  {Non}-{Oscillatory} {Schemes}, {III}},\ }\href
  {https://doi.org/10.1016/0021-9991(87)90031-3} {\bibfield  {journal}
  {\bibinfo  {journal} {J. Comput. Phys.}\ }\textbf {\bibinfo {volume} {71}},\
  \bibinfo {pages} {231} (\bibinfo {year} {1987})}\BibitemShut {NoStop}%
\bibitem [{\citenamefont {Liu}\ \emph {et~al.}(1994)\citenamefont {Liu},
  \citenamefont {Osher},\ and\ \citenamefont {Chan}}]{liu_weighted_1994}%
  \BibitemOpen
  \bibfield  {author} {\bibinfo {author} {\bibfnamefont {X.-D.}\ \bibnamefont
  {Liu}}, \bibinfo {author} {\bibfnamefont {S.}~\bibnamefont {Osher}},\ and\
  \bibinfo {author} {\bibfnamefont {T.}~\bibnamefont {Chan}},\ }\bibfield
  {title} {\bibinfo {title} {Weighted {Essentially} {Non}-{Oscillatory}
  {Schemes}},\ }\href {https://doi.org/10.1006/jcph.1994.1187} {\bibfield
  {journal} {\bibinfo  {journal} {J. Comput. Phys.}\ }\textbf {\bibinfo
  {volume} {115}},\ \bibinfo {pages} {200} (\bibinfo {year}
  {1994})}\BibitemShut {NoStop}%
\bibitem [{\citenamefont {Jiang}\ and\ \citenamefont
  {Shu}(1996)}]{jiang_efficient_1996}%
  \BibitemOpen
  \bibfield  {author} {\bibinfo {author} {\bibfnamefont {G.-S.}\ \bibnamefont
  {Jiang}}\ and\ \bibinfo {author} {\bibfnamefont {C.-W.}\ \bibnamefont
  {Shu}},\ }\bibfield  {title} {\bibinfo {title} {Efficient {Implementation} of
  {Weighted} {ENO} {Schemes}},\ }\href {https://doi.org/10.1006/jcph.1996.0130}
  {\bibfield  {journal} {\bibinfo  {journal} {J. Comput. Phys.}\ }\textbf
  {\bibinfo {volume} {126}},\ \bibinfo {pages} {202} (\bibinfo {year}
  {1996})}\BibitemShut {NoStop}%
\bibitem [{\citenamefont {Borges}\ \emph {et~al.}(2008)\citenamefont {Borges},
  \citenamefont {Carmona}, \citenamefont {Costa},\ and\ \citenamefont
  {Don}}]{borges_improved_2008}%
  \BibitemOpen
  \bibfield  {author} {\bibinfo {author} {\bibfnamefont {R.}~\bibnamefont
  {Borges}}, \bibinfo {author} {\bibfnamefont {M.}~\bibnamefont {Carmona}},
  \bibinfo {author} {\bibfnamefont {B.}~\bibnamefont {Costa}},\ and\ \bibinfo
  {author} {\bibfnamefont {W.~S.}\ \bibnamefont {Don}},\ }\bibfield  {title}
  {\bibinfo {title} {An {Improved} {Weighted} {Essentially} {Non}-{Oscillatory}
  {Scheme} for {Hyperbolic} {Conservation} {Laws}},\ }\href
  {https://doi.org/10.1016/j.jcp.2007.11.038} {\bibfield  {journal} {\bibinfo
  {journal} {J. Comput. Phys.}\ }\textbf {\bibinfo {volume} {227}},\ \bibinfo
  {pages} {3191} (\bibinfo {year} {2008})}\BibitemShut {NoStop}%
\bibitem [{\citenamefont {Shu}(2009)}]{shu_high_2009}%
  \BibitemOpen
  \bibfield  {author} {\bibinfo {author} {\bibfnamefont {C.-W.}\ \bibnamefont
  {Shu}},\ }\bibfield  {title} {\bibinfo {title} {High {Order} {Weighted}
  {Essentially} {Nonoscillatory} {Schemes} for {Convection} {Dominated}
  {Problems}},\ }\href {https://doi.org/10.1137/070679065} {\bibfield
  {journal} {\bibinfo  {journal} {SIAM Rev.}\ }\textbf {\bibinfo {volume}
  {51}},\ \bibinfo {pages} {82} (\bibinfo {year} {2009})}\BibitemShut {NoStop}%
\bibitem [{\citenamefont {Patra}\ and\ \citenamefont
  {Karttunen}(2006)}]{patra_stencils_2006}%
  \BibitemOpen
  \bibfield  {author} {\bibinfo {author} {\bibfnamefont {M.}~\bibnamefont
  {Patra}}\ and\ \bibinfo {author} {\bibfnamefont {M.}~\bibnamefont
  {Karttunen}},\ }\bibfield  {title} {\bibinfo {title} {Stencils with
  {Isotropic} {Discretization} {Error} for {Differential} {Operators}},\ }\href
  {https://doi.org/10.1002/num.20129} {\bibfield  {journal} {\bibinfo
  {journal} {Numerical Methods for Partial Differential Equations}\ }\textbf
  {\bibinfo {volume} {22}},\ \bibinfo {pages} {936} (\bibinfo {year}
  {2006})}\BibitemShut {NoStop}%
\bibitem [{\citenamefont {Pan}\ \emph {et~al.}(2024)\citenamefont {Pan},
  \citenamefont {Li}, \citenamefont {Li},\ and\ \citenamefont
  {Fu}}]{pan_fourth-order_2024}%
  \BibitemOpen
  \bibfield  {author} {\bibinfo {author} {\bibfnamefont {K.}~\bibnamefont
  {Pan}}, \bibinfo {author} {\bibfnamefont {J.}~\bibnamefont {Li}}, \bibinfo
  {author} {\bibfnamefont {Z.}~\bibnamefont {Li}},\ and\ \bibinfo {author}
  {\bibfnamefont {K.}~\bibnamefont {Fu}},\ }\href@noop {} {\bibinfo {title}
  {Fourth-{Order} {Compact} {Finite} {Difference} {Schemes} for {Solving}
  {Biharmonic} {Equations} with {Dirichlet} {Boundary} {Conditions}}} (\bibinfo
  {year} {2024}),\ \bibinfo {note} {\_eprint: 2409.01064}\BibitemShut {NoStop}%
\bibitem [{\citenamefont {Kennedy}\ and\ \citenamefont
  {Carpenter}(2003)}]{kennedy_additive_2003}%
  \BibitemOpen
  \bibfield  {author} {\bibinfo {author} {\bibfnamefont {C.~A.}\ \bibnamefont
  {Kennedy}}\ and\ \bibinfo {author} {\bibfnamefont {M.~H.}\ \bibnamefont
  {Carpenter}},\ }\bibfield  {title} {\bibinfo {title} {Additive
  {Runge}–{Kutta} {Schemes} for {Convection}–{Diffusion}–{Reaction}
  {Equations}},\ }\href {https://doi.org/10.1016/S0168-9274(02)00138-1}
  {\bibfield  {journal} {\bibinfo  {journal} {Appl. Numer. Math.}\ }\textbf
  {\bibinfo {volume} {44}},\ \bibinfo {pages} {139} (\bibinfo {year}
  {2003})}\BibitemShut {NoStop}%
\bibitem [{\citenamefont {Hartman}(1960)}]{hartman_lemma_1960}%
  \BibitemOpen
  \bibfield  {author} {\bibinfo {author} {\bibfnamefont {P.}~\bibnamefont
  {Hartman}},\ }\bibfield  {title} {\bibinfo {title} {A {Lemma} in the {Theory}
  of {Structural} {Stability} of {Differential} {Equations}},\ }\href
  {https://doi.org/10.1090/S0002-9939-1960-0121542-7} {\bibfield  {journal}
  {\bibinfo  {journal} {Proc. Am. Math. Soc.}\ }\textbf {\bibinfo {volume}
  {11}},\ \bibinfo {pages} {610} (\bibinfo {year} {1960})}\BibitemShut
  {NoStop}%
\bibitem [{\citenamefont {Theofilis}(2011)}]{theofilis_global_2011}%
  \BibitemOpen
  \bibfield  {author} {\bibinfo {author} {\bibfnamefont {V.}~\bibnamefont
  {Theofilis}},\ }\bibfield  {title} {\bibinfo {title} {Global {Linear}
  {Instability}},\ }\href {https://doi.org/10.1146/annurev-fluid-122109-160705}
  {\bibfield  {journal} {\bibinfo  {journal} {Annu. Rev. Fluid Mech.}\ }\textbf
  {\bibinfo {volume} {43}},\ \bibinfo {pages} {319} (\bibinfo {year}
  {2011})}\BibitemShut {NoStop}%
\end{thebibliography}%


\begin{thebibliography}{17}%
\makeatletter
\providecommand \@ifxundefined [1]{%
 \@ifx{#1\undefined}
}%
\providecommand \@ifnum [1]{%
 \ifnum #1\expandafter \@firstoftwo
 \else \expandafter \@secondoftwo
 \fi
}%
\providecommand \@ifx [1]{%
 \ifx #1\expandafter \@firstoftwo
 \else \expandafter \@secondoftwo
 \fi
}%
\providecommand \natexlab [1]{#1}%
\providecommand \enquote  [1]{``#1''}%
\providecommand \bibnamefont  [1]{#1}%
\providecommand \bibfnamefont [1]{#1}%
\providecommand \citenamefont [1]{#1}%
\providecommand \href@noop [0]{\@secondoftwo}%
\providecommand \href [0]{\begingroup \@sanitize@url \@href}%
\providecommand \@href[1]{\@@startlink{#1}\@@href}%
\providecommand \@@href[1]{\endgroup#1\@@endlink}%
\providecommand \@sanitize@url [0]{\catcode `\\12\catcode `\$12\catcode
  `\&12\catcode `\#12\catcode `\^12\catcode `\_12\catcode `\%12\relax}%
\providecommand \@@startlink[1]{}%
\providecommand \@@endlink[0]{}%
\providecommand \url  [0]{\begingroup\@sanitize@url \@url }%
\providecommand \@url [1]{\endgroup\@href {#1}{\urlprefix }}%
\providecommand \urlprefix  [0]{URL }%
\providecommand \Eprint [0]{\href }%
\providecommand \doibase [0]{https://doi.org/}%
\providecommand \selectlanguage [0]{\@gobble}%
\providecommand \bibinfo  [0]{\@secondoftwo}%
\providecommand \bibfield  [0]{\@secondoftwo}%
\providecommand \translation [1]{[#1]}%
\providecommand \BibitemOpen [0]{}%
\providecommand \bibitemStop [0]{}%
\providecommand \bibitemNoStop [0]{.\EOS\space}%
\providecommand \EOS [0]{\spacefactor3000\relax}%
\providecommand \BibitemShut  [1]{\csname bibitem#1\endcsname}%
\let\auto@bib@innerbib\@empty
\bibitem [{\citenamefont {Dean}(1996)}]{dean_langevin_1996}%
  \BibitemOpen
  \bibfield  {author} {\bibinfo {author} {\bibfnamefont {D.~S.}\ \bibnamefont
  {Dean}},\ }\href {https://doi.org/10.1088/0305-4470/29/24/001} {\bibfield
  {journal} {\bibinfo  {journal} {J. Phys. A: Math. Gen.}\ }\textbf {\bibinfo
  {volume} {29}},\ \bibinfo {pages} {L613} (\bibinfo {year}
  {1996})}\BibitemShut {NoStop}%
\bibitem [{\citenamefont {Kawasaki}(1994)}]{kawasaki_stochastic_1994}%
  \BibitemOpen
  \bibfield  {author} {\bibinfo {author} {\bibfnamefont {K.}~\bibnamefont
  {Kawasaki}},\ }\href {https://doi.org/10.1016/0378-4371(94)90533-9}
  {\bibfield  {journal} {\bibinfo  {journal} {Physica A}\ }\textbf {\bibinfo
  {volume} {208}},\ \bibinfo {pages} {35} (\bibinfo {year} {1994})}\BibitemShut
  {NoStop}%
\bibitem [{\citenamefont {Toner}\ \emph {et~al.}(2005)\citenamefont {Toner},
  \citenamefont {Tu},\ and\ \citenamefont
  {Ramaswamy}}]{toner_hydrodynamics_2005}%
  \BibitemOpen
  \bibfield  {author} {\bibinfo {author} {\bibfnamefont {J.}~\bibnamefont
  {Toner}}, \bibinfo {author} {\bibfnamefont {Y.}~\bibnamefont {Tu}},\ and\
  \bibinfo {author} {\bibfnamefont {S.}~\bibnamefont {Ramaswamy}},\ }\href
  {https://doi.org/10.1016/j.aop.2005.04.011} {\bibfield  {journal} {\bibinfo
  {journal} {Annals of Physics}\ }\textbf {\bibinfo {volume} {318}},\ \bibinfo
  {pages} {170} (\bibinfo {year} {2005})}\BibitemShut {NoStop}%
\bibitem [{\citenamefont {Marchetti}\ \emph {et~al.}(2013)\citenamefont
  {Marchetti}, \citenamefont {Joanny}, \citenamefont {Ramaswamy}, \citenamefont
  {Liverpool}, \citenamefont {Prost}, \citenamefont {Rao},\ and\ \citenamefont
  {Simha}}]{marchetti_hydrodynamics_2013}%
  \BibitemOpen
  \bibfield  {author} {\bibinfo {author} {\bibfnamefont {M.~C.}\ \bibnamefont
  {Marchetti}}, \bibinfo {author} {\bibfnamefont {J.-F.}\ \bibnamefont
  {Joanny}}, \bibinfo {author} {\bibfnamefont {S.}~\bibnamefont {Ramaswamy}},
  \bibinfo {author} {\bibfnamefont {T.~B.}\ \bibnamefont {Liverpool}}, \bibinfo
  {author} {\bibfnamefont {J.}~\bibnamefont {Prost}}, \bibinfo {author}
  {\bibfnamefont {M.}~\bibnamefont {Rao}},\ and\ \bibinfo {author}
  {\bibfnamefont {R.~A.}\ \bibnamefont {Simha}},\ }\href@noop {} {\bibfield
  {journal} {\bibinfo  {journal} {Reviews of Modern Physics}\ }\textbf
  {\bibinfo {volume} {85}},\ \bibinfo {pages} {1143} (\bibinfo {year}
  {2013})}\BibitemShut {NoStop}%
\bibitem [{\citenamefont {Toner}\ and\ \citenamefont
  {Tu}(1995)}]{toner_long-range_1995}%
  \BibitemOpen
  \bibfield  {author} {\bibinfo {author} {\bibfnamefont {J.}~\bibnamefont
  {Toner}}\ and\ \bibinfo {author} {\bibfnamefont {Y.}~\bibnamefont {Tu}},\
  }\href {https://doi.org/10.1103/PhysRevLett.75.4326} {\bibfield  {journal}
  {\bibinfo  {journal} {Physical Review Letters}\ }\textbf {\bibinfo {volume}
  {75}},\ \bibinfo {pages} {4326} (\bibinfo {year} {1995})}\BibitemShut
  {NoStop}%
\bibitem [{\citenamefont {Lax}(1954)}]{lax_weak_1954}%
  \BibitemOpen
  \bibfield  {author} {\bibinfo {author} {\bibfnamefont {P.~D.}\ \bibnamefont
  {Lax}},\ }\href {https://doi.org/10.1002/cpa.3160070112} {\bibfield
  {journal} {\bibinfo  {journal} {Commun. Pure Appl. Math.}\ }\textbf {\bibinfo
  {volume} {7}},\ \bibinfo {pages} {159} (\bibinfo {year} {1954})}\BibitemShut
  {NoStop}%
\bibitem [{\citenamefont {Shu}\ and\ \citenamefont
  {Osher}(1988)}]{shu_efficient_1988}%
  \BibitemOpen
  \bibfield  {author} {\bibinfo {author} {\bibfnamefont {C.-W.}\ \bibnamefont
  {Shu}}\ and\ \bibinfo {author} {\bibfnamefont {S.}~\bibnamefont {Osher}},\
  }\href {https://doi.org/10.1016/0021-9991(88)90177-5} {\bibfield  {journal}
  {\bibinfo  {journal} {J. Comput. Phys.}\ }\textbf {\bibinfo {volume} {77}},\
  \bibinfo {pages} {439} (\bibinfo {year} {1988})}\BibitemShut {NoStop}%
\bibitem [{\citenamefont {Jiang}\ and\ \citenamefont
  {Shu}(1996)}]{jiang_efficient_1996}%
  \BibitemOpen
  \bibfield  {author} {\bibinfo {author} {\bibfnamefont {G.-S.}\ \bibnamefont
  {Jiang}}\ and\ \bibinfo {author} {\bibfnamefont {C.-W.}\ \bibnamefont
  {Shu}},\ }\href {https://doi.org/10.1006/jcph.1996.0130} {\bibfield
  {journal} {\bibinfo  {journal} {J. Comput. Phys.}\ }\textbf {\bibinfo
  {volume} {126}},\ \bibinfo {pages} {202} (\bibinfo {year}
  {1996})}\BibitemShut {NoStop}%
\bibitem [{\citenamefont {Shu}(2009)}]{shu_high_2009}%
  \BibitemOpen
  \bibfield  {author} {\bibinfo {author} {\bibfnamefont {C.-W.}\ \bibnamefont
  {Shu}},\ }\href {https://doi.org/10.1137/070679065} {\bibfield  {journal}
  {\bibinfo  {journal} {SIAM Rev.}\ }\textbf {\bibinfo {volume} {51}},\
  \bibinfo {pages} {82} (\bibinfo {year} {2009})}\BibitemShut {NoStop}%
\bibitem [{\citenamefont {Harten}\ \emph {et~al.}(1987)\citenamefont {Harten},
  \citenamefont {Engquist}, \citenamefont {Osher},\ and\ \citenamefont
  {Chakravarthy}}]{harten_uniformly_1987}%
  \BibitemOpen
  \bibfield  {author} {\bibinfo {author} {\bibfnamefont {A.}~\bibnamefont
  {Harten}}, \bibinfo {author} {\bibfnamefont {B.}~\bibnamefont {Engquist}},
  \bibinfo {author} {\bibfnamefont {S.}~\bibnamefont {Osher}},\ and\ \bibinfo
  {author} {\bibfnamefont {S.~R.}\ \bibnamefont {Chakravarthy}},\ }\href
  {https://doi.org/10.1016/0021-9991(87)90031-3} {\bibfield  {journal}
  {\bibinfo  {journal} {J. Comput. Phys.}\ }\textbf {\bibinfo {volume} {71}},\
  \bibinfo {pages} {231} (\bibinfo {year} {1987})}\BibitemShut {NoStop}%
\bibitem [{\citenamefont {Liu}\ \emph {et~al.}(1994)\citenamefont {Liu},
  \citenamefont {Osher},\ and\ \citenamefont {Chan}}]{liu_weighted_1994}%
  \BibitemOpen
  \bibfield  {author} {\bibinfo {author} {\bibfnamefont {X.-D.}\ \bibnamefont
  {Liu}}, \bibinfo {author} {\bibfnamefont {S.}~\bibnamefont {Osher}},\ and\
  \bibinfo {author} {\bibfnamefont {T.}~\bibnamefont {Chan}},\ }\href
  {https://doi.org/10.1006/jcph.1994.1187} {\bibfield  {journal} {\bibinfo
  {journal} {J. Comput. Phys.}\ }\textbf {\bibinfo {volume} {115}},\ \bibinfo
  {pages} {200} (\bibinfo {year} {1994})}\BibitemShut {NoStop}%
\bibitem [{\citenamefont {Borges}\ \emph {et~al.}(2008)\citenamefont {Borges},
  \citenamefont {Carmona}, \citenamefont {Costa},\ and\ \citenamefont
  {Don}}]{borges_improved_2008}%
  \BibitemOpen
  \bibfield  {author} {\bibinfo {author} {\bibfnamefont {R.}~\bibnamefont
  {Borges}}, \bibinfo {author} {\bibfnamefont {M.}~\bibnamefont {Carmona}},
  \bibinfo {author} {\bibfnamefont {B.}~\bibnamefont {Costa}},\ and\ \bibinfo
  {author} {\bibfnamefont {W.~S.}\ \bibnamefont {Don}},\ }\href
  {https://doi.org/10.1016/j.jcp.2007.11.038} {\bibfield  {journal} {\bibinfo
  {journal} {J. Comput. Phys.}\ }\textbf {\bibinfo {volume} {227}},\ \bibinfo
  {pages} {3191} (\bibinfo {year} {2008})}\BibitemShut {NoStop}%
\bibitem [{\citenamefont {Patra}\ and\ \citenamefont
  {Karttunen}(2006)}]{patra_stencils_2006}%
  \BibitemOpen
  \bibfield  {author} {\bibinfo {author} {\bibfnamefont {M.}~\bibnamefont
  {Patra}}\ and\ \bibinfo {author} {\bibfnamefont {M.}~\bibnamefont
  {Karttunen}},\ }\href {https://doi.org/10.1002/num.20129} {\bibfield
  {journal} {\bibinfo  {journal} {Numerical Methods for Partial Differential
  Equations}\ }\textbf {\bibinfo {volume} {22}},\ \bibinfo {pages} {936}
  (\bibinfo {year} {2006})}\BibitemShut {NoStop}%
\bibitem [{\citenamefont {Pan}\ \emph {et~al.}(2024)\citenamefont {Pan},
  \citenamefont {Li}, \citenamefont {Li},\ and\ \citenamefont
  {Fu}}]{pan_fourth-order_2024}%
  \BibitemOpen
  \bibfield  {author} {\bibinfo {author} {\bibfnamefont {K.}~\bibnamefont
  {Pan}}, \bibinfo {author} {\bibfnamefont {J.}~\bibnamefont {Li}}, \bibinfo
  {author} {\bibfnamefont {Z.}~\bibnamefont {Li}},\ and\ \bibinfo {author}
  {\bibfnamefont {K.}~\bibnamefont {Fu}},\ }\href@noop {} {\bibinfo {title}
  {Fourth-{Order} {Compact} {Finite} {Difference} {Schemes} for {Solving}
  {Biharmonic} {Equations} with {Dirichlet} {Boundary} {Conditions}}} (\bibinfo
  {year} {2024}),\ \bibinfo {note} {\_eprint: 2409.01064}\BibitemShut {NoStop}%
\bibitem [{\citenamefont {Kennedy}\ and\ \citenamefont
  {Carpenter}(2003)}]{kennedy_additive_2003}%
  \BibitemOpen
  \bibfield  {author} {\bibinfo {author} {\bibfnamefont {C.~A.}\ \bibnamefont
  {Kennedy}}\ and\ \bibinfo {author} {\bibfnamefont {M.~H.}\ \bibnamefont
  {Carpenter}},\ }\href {https://doi.org/10.1016/S0168-9274(02)00138-1}
  {\bibfield  {journal} {\bibinfo  {journal} {Appl. Numer. Math.}\ }\textbf
  {\bibinfo {volume} {44}},\ \bibinfo {pages} {139} (\bibinfo {year}
  {2003})}\BibitemShut {NoStop}%
\bibitem [{\citenamefont {Hartman}(1960)}]{hartman_lemma_1960}%
  \BibitemOpen
  \bibfield  {author} {\bibinfo {author} {\bibfnamefont {P.}~\bibnamefont
  {Hartman}},\ }\href {https://doi.org/10.1090/S0002-9939-1960-0121542-7}
  {\bibfield  {journal} {\bibinfo  {journal} {Proc. Am. Math. Soc.}\ }\textbf
  {\bibinfo {volume} {11}},\ \bibinfo {pages} {610} (\bibinfo {year}
  {1960})}\BibitemShut {NoStop}%
\bibitem [{\citenamefont {Theofilis}(2011)}]{theofilis_global_2011}%
  \BibitemOpen
  \bibfield  {author} {\bibinfo {author} {\bibfnamefont {V.}~\bibnamefont
  {Theofilis}},\ }\href {https://doi.org/10.1146/annurev-fluid-122109-160705}
  {\bibfield  {journal} {\bibinfo  {journal} {Annu. Rev. Fluid Mech.}\ }\textbf
  {\bibinfo {volume} {43}},\ \bibinfo {pages} {319} (\bibinfo {year}
  {2011})}\BibitemShut {NoStop}%
\end{thebibliography}%

\end{document}


\maketitle

\section{Hydrodynamic derivation from the kinetic equation}
\label{sec:hydrodynamic-reduction}
\subsection{One-particle distribution function}

We consider $N$ point particles. Particle $i$ has position $\br_i$,
orientation $\theta_i$, and unit polarity $\bn_i$, where
$\bn_i=(\cos\theta_i,\sin\theta_i)$. The Langevin dynamics is
\begin{align}
\frac{\dd\br_i}{\dd t}
&=
v_0\bn_i,
\nonumber\\
\frac{\dd\theta_i}{\dd t}
&=
J(\br_i)
\sum_{j\ne i}
H(R_0-|\br_i-\br_j|)
\sin(\theta_j-\theta_i)
 +\xi_i(t),
\label{eq:S-vicsek-dimensional}
\end{align}
where the independent angular noises satisfy
$
\langle\xi_i(t)\xi_j(t')\rangle
=2\eta\delta_{ij}\delta(t-t')
$.
The one-particle distribution $c(\br,\theta,t)$ obeys the corresponding Dean--Kawasaki kinetic equation
\cite{dean_langevin_1996,kawasaki_stochastic_1994},
\begin{align}
\pt c(\br,\theta,t)
&=
-\grad\cdot\left[v_0\bn(\theta)c(\br,\theta,t)\right]
\nonumber\\
&\quad
-\partial_\theta
\left[
\int \dd^2\br'\,\dd\theta'\,
J(\br,\br')H(R_0-|\br-\br'|)
\sin(\theta'-\theta)
c(\br,\theta,t)c(\br',\theta',t)
\right]
\nonumber\\
&\quad
+\eta\,\partial_\theta^2c(\br,\theta,t)  -\partial_\theta\left[\sum_i \xi_i(t) c_i(\br, \theta, t)\right] .
\label{eq:S-kinetic}
\end{align}
To match the particle-level ordering threshold\textcolor{black}{,} we use the fixed effective two-body coarse-grained alignment area $2\pi R_0^2$:
\begin{equation}
H(R_0-|\br-\br'|)
\longrightarrow
2\pi R_0^2\delta^{(2)}(\br-\br').
\label{eq:S-local}
\end{equation}
After this local replacement, the interaction kernel is evaluated at coincident positions. We then \textcolor{black}{apply a mean-field approximation} to remove the noise term. \textcolor{black}{The resulting equation is}
\begin{align}
\pt c(\br,\theta,t)
&=
-\grad\cdot\left[v_0\bn(\theta)c(\br,\theta,t)\right]
\nonumber\\
&\quad
-\partial_\theta
\left[
j(\br)c(\br,\theta,t)
\int_{-\pi}^{\pi}\dd\theta'\,
\sin(\theta'-\theta)c(\br,\theta',t)
\right]
\nonumber\\
&\quad
+\eta\,\partial_\theta^2c(\br,\theta,t),
\label{eq:S-kinetic_mean_field}
\end{align}
where $j(\br)=2\pi R_0^2J(\br)$. The homogeneous limit is recovered by taking $J(\br)=J$, or equivalently $j(\br)=j=2\pi J R_0^2$.

\subsection{Hydrodynamic closure}

We expand the angular dependence as
\begin{equation}
c(\br,\theta,t)
=
\frac{1}{2\pi}
\sum_{n=-\infty}^{\infty}
\e^{-\ii n\theta}f_n(\br,t),
\qquad
f_n(\br,t)
=
\int_{-\pi}^{\pi}\dd\theta\,
\e^{\ii n\theta}c(\br,\theta,t).
\label{eq:S-Fourier}
\end{equation}
For a real distribution $c$, $f_{-n}=f_n^*$. We identify the density and polarization fields as
$\rho=f_0$, $f_1=p_x+\ii p_y$, and $\bp=(p_x,p_y)$.
Introducing the complex derivatives
$\pz=\partial_x-\ii\partial_y$ and
$\pzb=\partial_x+\ii\partial_y$ gives
\begin{equation}
\bn\cdot\grad
=
\frac{1}{2}
\left(
\e^{\ii\theta}\pz
+\e^{-\ii\theta}\pzb
\right).
\label{eq:S-streaming-identity}
\end{equation}
Projecting Eq.~\eqref{eq:S-kinetic_mean_field} onto the $n$-th Fourier mode gives
\begin{equation}
\pt f_n
=
-\frac{v_0}{2}
\left(
\pz f_{n+1}
+\pzb f_{n-1}
\right)
+
\frac{j(\br)n}{2}
\left(
f_1f_{n-1}-f_{-1}f_{n+1}
\right)
-\eta n^2 f_n .
\label{eq:S-mode-equation}
\end{equation}
The $n=0$ equation immediately gives the continuity equation
\begin{equation}
\pt\rho+v_0\grad\cdot\bp=0.
\label{eq:S-continuity}
\end{equation}

To close the hierarchy, we use the quasi-steady approximation for the second harmonic, $\pt f_2=0$, and neglect $f_3$ at the order retained, as in standard hydrodynamic reductions of polar active matter
\cite{toner_hydrodynamics_2005,marchetti_hydrodynamics_2013}. 
Because $j(\br)$ is independent of $\theta$, it enters the angular hierarchy as a local coefficient. The $n=2$ equation then yields
\begin{equation}
f_2
=
\frac{1}{4\eta}
\left[
-\frac{v_0}{2}\pzb f_1
+j(\br) f_1^2
\right].
\label{eq:S-f2-closure}
\end{equation}
The $n=1$ equation is
\begin{equation}
\pt f_1
=
-\frac{v_0}{2}
\left(
\pz f_2+\pzb\rho
\right)
+
\frac{j(\br)}{2}
\left(
\rho f_1-f_{-1}f_2
\right)
-\eta f_1 .
\label{eq:S-f1-before}
\end{equation}
Substituting Eq.~\eqref{eq:S-f2-closure} into Eq.~\eqref{eq:S-f1-before} gives
\begin{align}
\pt f_1
&=
\left(\frac{j(\br)\rho}{2}-\eta\right)f_1
-\frac{j(\br)^2}{8\eta}f_{-1}f_1^2
-\frac{v_0}{2}\pzb\rho
+\frac{v_0^2}{16\eta}\pz\pzb f_1
\nonumber\\
&\quad
-\frac{j(\br)v_0}{4\eta}f_1\pz f_1
+\frac{j(\br)v_0}{16\eta}f_{-1}\pzb f_1
-\frac{v_0}{8\eta}(\pz j)f_1^2 .
\label{eq:S-f1-closed}
\end{align}
\rrevision{The last term is the explicit alignment-gradient correction, or equivalently a
$\grad J$ correction. 
It is omitted only at the final local-gradient step used below, under the assumption that the alignment landscape varies on a length scale much larger than the scales resolved by the retained hydrodynamic gradients in Eq.~\eqref{eq:S-toner-tu}.} 

\rrevision{This assumption is supported by the ability of our hydrodynamic model to qualitatively reproduce the particle simulation results. Indeed, in our binary alignment-strength landscape (where $j$ takes either the value $0$ or $1$), the gradient of $j$ vanishes everywhere except at the interfaces separating ordered and disordered regions. Even for a smoothly varying alignment-strength landscape, distinct ordered and disordered regions can emerge as the local alignment strength crosses the order–disorder transition threshold. Since our primary interest lies in the \emph{geometry} of the interfaces separating ordered and disordered regions rather than in the spatial gradients of the alignment strength itself, we adopt a binary alignment-strength landscape and neglect the $\nabla J$ correction term for simplicity.
}

\subsection{Dimensional hydrodynamic equations}

Finally, using $f_1=p_x+\ii p_y$ and $f_{-1}=p_x-\ii p_y$, the real and
imaginary parts of the remaining terms in Eq.~\eqref{eq:S-f1-closed} can be
regrouped in vector form. The result is
\begin{align}
\pt\bp
+\lambda_1(\bp\cdot\grad)\bp
+\lambda_2\bp(\grad\cdot\bp)
-\lambda_3\grad|\bp|^2
&=
\alpha(\rho,\br)\bp
-\beta|\bp|^2\bp
-\frac{v_0}{2}\grad\rho
+D\grad^2\bp .
\label{eq:S-toner-tu}
\end{align}
The local coefficients are
\begin{equation}
\alpha(\rho,\br)=\frac{j(\br)\rho}{2}-\eta,
\qquad
\beta(\br)=\frac{j(\br)^2}{8\eta},
\qquad
D=\frac{v_0^2}{16\eta},
\label{eq:S-alpha-beta-D}
\end{equation}
and
\begin{equation}
\lambda_0(\br)=\frac{v_0j(\br)}{16\eta},
\qquad
\lambda_1=3\lambda_0,
\qquad
\lambda_2=5\lambda_0,
\qquad
\lambda_3=\frac{5}{2}\lambda_0 .
\label{eq:S-lambdas}
\end{equation}
Here $\lambda_i=\lambda_i(\br)$ through $\lambda_0(\br)$.
Equations~\eqref{eq:S-continuity} and \eqref{eq:S-toner-tu} are the
local-coefficient Toner--Tu hydrodynamic equations obtained from the local
Vicsek kinetic description under the two-mode closure above, after dropping the
explicit alignment-gradient correction in Eq.~\eqref{eq:S-f1-closed}
\cite{toner_long-range_1995,toner_hydrodynamics_2005}.

\section{Dimensionless hydrodynamic equations}
\label{sec:dimensionless-hydrodynamics}

\subsection{Nondimensionalization and control parameters}
We next nondimensionalize the microscopic and hydrodynamic equations derived
above. We introduce characteristic length, time, density, and alignment scales
$L^*,T^*,\rho^*$, and $j_0$, respectively, such that
\begin{equation}
\br=L^*\tilde{\br},\qquad
t=T^*\tilde t,\qquad
\rho=2\rho^*\tilde\rho,\qquad
\bp=2\rho^*\tilde{\bp},\qquad
j(\br)=j_0\tilde j(\tilde{\br}) .
\label{eq:S-scales}
\end{equation}
The normalized alignment landscape is therefore

\begin{equation}
\tilde j(\tilde{\br})
=\frac{j(L^*\tilde{\br})}{j_0}. 
\label{eq:S-jtilde-definition}
\end{equation}

Here $j_0=2\pi R_0^2J_0$. Because the interaction range $R_0$ is
spatially uniform, the normalized microscopic and hydrodynamic landscapes are
identical.
The factor of two in the density and polarization scales is a convention that
puts the Landau part of the dimensionless polarization equation in a compact
form.
Thus
\begin{equation}
\pt=\frac{1}{T^*}\partial_{\tilde t},\qquad
\grad=\frac{1}{L^*}\tilde\grad,\qquad
\grad^2=\frac{1}{L^{*2}}\tilde\grad^2 .
\label{eq:S-derivative-scales}
\end{equation}
The three independent dimensionless groups\textcolor{black}{,} together with the
dependent ratio $\sigma=\mathcal{B}/\mathcal{A}$, \textcolor{black}{are}
\begin{equation}
\mathcal{A}=\eta T^*,\qquad
\mathcal{B}=j_0\rho^*T^*,\qquad
\mathcal{V}=\frac{v_0T^*}{L^*},\qquad
\sigma=\frac{\mathcal{B}}{\mathcal{A}}
=\frac{j_0\rho^*}{\eta}.
\label{eq:S-dimensionless-groups}
\end{equation}
Here $\mathcal{A}$ measures angular noise over the time scale $T^*$,
$\mathcal{B}$ measures alignment over the same time scale at density
$\rho^*$, $\mathcal{V}$ is the advective distance $v_0T^*$ measured in
units of $L^*$, and $\sigma$ is the alignment-to-noise ratio.
For the microscopic description, the reference number density per unit dimensionless area and \textcolor{black}{the} dimensionless interaction range are
\begin{equation}
n^*\equiv 2\rho^*L^{*2}, \qquad \tilde R_0=\frac{R_0}{L^*},
\label{eq:S-particle-density-scale}
\end{equation}
respectively.

For the particle model, substituting Eq.~\eqref{eq:S-scales} and Eq.~\eqref{eq:S-derivative-scales} into Eq.~\eqref{eq:S-vicsek-dimensional}
gives the dimensionless kinetic equations
\begin{align}
\frac{\dd\tilde{\br}_i}{\dd\tilde t}
&=\mathcal V\bn_i,
\nonumber\\
\frac{\dd\theta_i}{\dd\tilde t}
&=\frac{\mathcal B}{\pi n^*\tilde R_0^2}\,
\tilde j(\tilde{\br}_i)
\sum_{j\ne i}
H(\tilde R_0-|\tilde{\br}_i-\tilde{\br}_j|)
\sin(\theta_j-\theta_i)
+\tilde\xi_i(\tilde t),
\label{eq:S-dimensionless-vicsek}
\end{align}
where $\langle\tilde\xi_i(\tilde t)\tilde\xi_j(\tilde t')\rangle
=2\mathcal A\delta_{ij}\delta(\tilde t-\tilde t')$. 

For \textcolor{black}{the} hydrodynamic model, substituting Eq.~\eqref{eq:S-scales} into Eq.~\eqref{eq:S-continuity} and
dividing by $2\rho^*/T^*$ gives
\begin{equation}
\partial_{\tilde t}\tilde\rho
+\mathcal{V}\,\tilde\grad\cdot\tilde{\bp}=0 .
\label{eq:S-dimensionless-continuity}
\end{equation}
Similarly, substituting Eq.~\eqref{eq:S-scales} and Eq.~\eqref{eq:S-derivative-scales} into Eq.~\eqref{eq:S-toner-tu} and dividing by
$2\rho^*/T^*$ gives
\begin{align}
\partial_{\tilde t}\tilde{\bp}
&+\tilde\lambda_1(\tilde{\bp}\cdot\tilde\grad)\tilde{\bp}
+\tilde\lambda_2\tilde{\bp}(\tilde\grad\cdot\tilde{\bp})
-\tilde\lambda_3\tilde\grad|\tilde{\bp}|^2
\nonumber\\
&=
\tilde\alpha(\tilde\rho,\tilde{\br})\tilde{\bp}
-\tilde\beta(\tilde{\br})|\tilde{\bp}|^2\tilde{\bp}
-\frac{\mathcal{V}}{2}\tilde\grad\tilde\rho
+\tilde D\,\tilde\grad^2\tilde{\bp}.
\label{eq:S-dimensionless-p}
\end{align}
The dimensionless coefficients are
\begin{equation}
\tilde\alpha(\tilde\rho,\tilde{\br})
=\mathcal{A}
\left[
\sigma\tilde j(\tilde{\br})\tilde\rho-1
\right],
\qquad
\tilde\beta(\tilde{\br})
=\frac{\mathcal{A}\sigma^2}{2}\tilde j(\tilde{\br})^2,
\qquad
\tilde D=\frac{\mathcal{V}^2}{16\mathcal{A}},
\label{eq:S-dimensionless-alpha-beta-D}
\end{equation}
and
\begin{equation}
\tilde\lambda_0(\tilde{\br})
=\frac{\sigma\mathcal{V}}{8}\tilde j(\tilde{\br}),
\qquad
\tilde\lambda_1=3\tilde\lambda_0,\qquad
\tilde\lambda_2=5\tilde\lambda_0,\qquad
\tilde\lambda_3=\frac{5}{2}\tilde\lambda_0 .
\label{eq:S-dimensionless-lambdas}
\end{equation}
The homogeneous Vicsek limit is recovered by setting
$\tilde j(\tilde{\br})=1$. In this homogeneous case,
the compact dimensionless polarization equation, with
$\tilde\lambda_0=\sigma\mathcal{V}/8$,
$\tilde\lambda_1=3\tilde\lambda_0$,
$\tilde\lambda_2=5\tilde\lambda_0$, and
$\tilde\lambda_3=5\tilde\lambda_0/2$, is
\begin{align}
\partial_{\tilde t}\tilde{\bp}
&+\tilde\lambda_1(\tilde{\bp}\cdot\tilde\grad)\tilde{\bp}
+\tilde\lambda_2\tilde{\bp}(\tilde\grad\cdot\tilde{\bp})
-\tilde\lambda_3\tilde\grad|\tilde{\bp}|^2
\nonumber\\
&=
-\mathcal{A}
\left[
1-\sigma\tilde{j}\tilde\rho+\frac{1}{2}\sigma^2\tilde{j}^2|\tilde{\bp}|^2
\right]\tilde{\bp}
-\frac{\mathcal{V}}{2}\tilde\grad\tilde\rho
+\frac{\mathcal{V}^2}{16\mathcal{A}}\tilde\grad^2\tilde{\bp}.
\label{eq:S-compact-dimensionless-p}
\end{align}
The pressure and diffusion
coefficients are not directly modulated by $\tilde j$.

\subsection{Microscopic--continuum mapping}
The continuum alignment parameter is
\begin{equation}
\mathcal B=j_0\rho^*T^*.
\label{eq:S-B-dimensional-mapping}
\end{equation}
Using the definitions above, the microscopic--continuum correspondence is
\begin{align}
\mathcal B
&=2\pi J_0R_0^2\rho^*T^*
\nonumber\\
&=\pi\,(J_0T^*)
\left(\frac{R_0}{L^*}\right)^2
\left(2\rho^*L^{*2}\right)
\nonumber\\
&=\pi(J_0T^*)\tilde R_0^2n^*,
\label{eq:S-B-microscopic-mapping}
\end{align}
where $\tilde{R}_0 = R_0/L^*$ and $n^*=2\rho^*L^{*2}$ \textcolor{black}{are the dimensionless interaction range and reference number density}, respectively. Unless otherwise stated, we normalize $n^*\tilde R_0^2=1$, \textcolor{black}{so that} the alignment coupling coefficient reduces to $\mathcal{K} =\mathcal{B} / \pi$\textcolor{black}{. We choose} $T^*=1/\eta$, $L^*=v_0/\eta$, and
		$\rho^*=\langle\rho\rangle/2$, \textcolor{black}{which gives}
		$\mathcal A=\mathcal V=\langle\tilde\rho\rangle=1$.

Throughout the following sections, all variables are dimensionless and tildes are omitted.

\begin{figure}[t]
    \centering
    \includegraphics[width=0.95\linewidth]{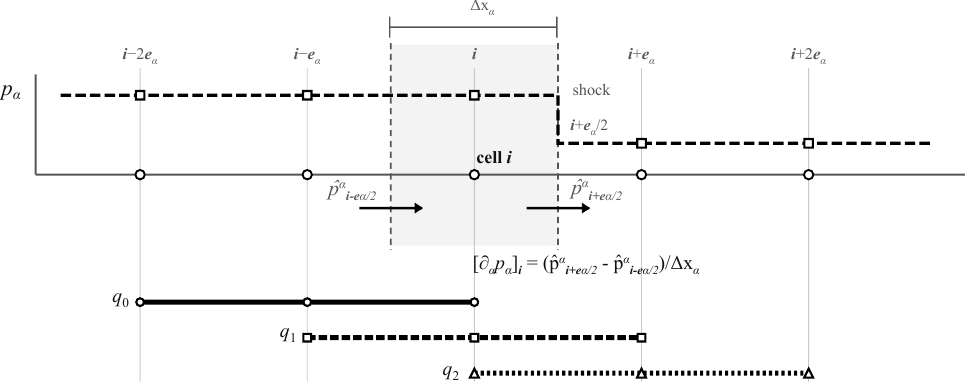}
    \caption{Schematic of the conservative LF--WENO5-JS reconstruction used
    for \textcolor{black}{the} density flux $p_{\alpha}$ at cell $\bm i$.}
    \label{fig:S-lf-weno5-js-overview}
\end{figure}

\section{Numerical integration of the hydrodynamic equations}
\label{sec:numerical-integration}

\subsection{Numerical regularization}

The numerical solver evolves a weakly regularized form of
Eqs.~\eqref{eq:S-dimensionless-continuity} and
\eqref{eq:S-dimensionless-p},
\begin{equation}
\partial_t\rho
=
-\mathcal{V}\grad\cdot\bp
+D_\rho\grad^2\rho ,
\label{eq:S-numerical-continuity}
\end{equation}
and
\begin{align}
\partial_t\bp
&=
-\lambda_1(\bp\cdot\grad)\bp
-\lambda_2\bp(\grad\cdot\bp)
+\lambda_3\grad|\bp|^2
\nonumber\\
&\quad
-\mathcal{A}
\left[
1-\sigma j(\br)\rho+\frac{1}{2}\sigma^2j(\br)^2|\bp|^2
\right]\bp
\nonumber\\
&\quad
-\frac{\mathcal{V}}{2}(1+2\kappa\rho)\grad\rho
+\frac{\mathcal{V}^2}{16\mathcal{A}}\grad^2\bp
-\varepsilon_w\grad^4\bp .
\label{eq:S-numerical-p}
\end{align}
Here
\begin{equation}
\lambda_0(\br)=\frac{\sigma\mathcal{V}}{8}j(\br),
\qquad
\lambda_1=3\lambda_0,\qquad
\lambda_2=5\lambda_0,\qquad
\lambda_3=\frac{5}{2}\lambda_0 .
\label{eq:S-numerical-lambdas}
\end{equation}
Equation~\eqref{eq:S-numerical-p} reduces to the dimensionless hydrodynamic
equation in Sec.~\ref{sec:dimensionless-hydrodynamics} when
$D_\rho=\varepsilon_w=\kappa=0$. In the
simulations, $D_\rho$ regularizes density gradients, $\varepsilon_w$ damps
grid-scale polarization modes, and $\kappa$ weakly stiffens the density
pressure at large density.

\begin{figure}[t]
    \centering
    \includegraphics[width=0.95\linewidth]{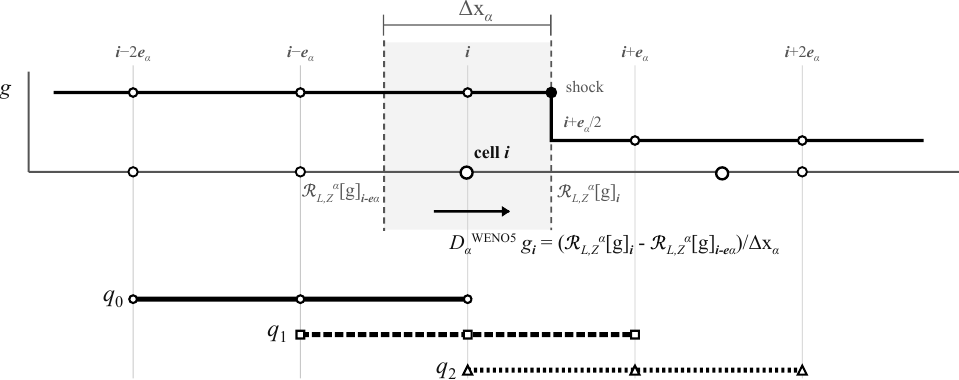}
    \caption{Schematic of the WENO5-Z reconstruction used for nonlinear
    polarization self-advection.}
    \label{fig:S-weno5-z-reconstruction}
\end{figure}

\subsection{Conservative LF--WENO5-JS density flux}
Spatial derivatives are evaluated on a uniform grid with spacings
$\Delta x$ and $\Delta y$. The density equation is advanced in
conservative form; the reconstruction is sketched in Fig.~\ref{fig:S-lf-weno5-js-overview}.
Let $\bm i=(i,j)$, $\bm e_x=(1,0)$, $\bm e_y=(0,1)$,
$\Delta x_x=\Delta x$, and $\Delta x_y=\Delta y$. For the density flux $p_\alpha$, with
$\alpha\in\{x,y\}$, we use the scalar Lax--Friedrichs (LF) splitting \textcolor{black}{to separate it into right- and left-traveling parts} along direction $\alpha$:
\begin{equation}
p_\alpha^\pm
=
\frac{1}{2}
\left(
p_\alpha\pm a\rho
\right),
\qquad
a=\max_{\br}\left|\frac{\bp}{\rho}\right|,
\label{eq:S-lf-splitting}
\end{equation}
where $a$ is the global speed \textcolor{black}{bound}~\cite{lax_weak_1954,shu_efficient_1988,jiang_efficient_1996,shu_high_2009}. The split fluxes $p_\alpha^+$ and $p_\alpha^-$ are reconstructed
separately at cell interfaces, using the fifth-order Jiang--Shu WENO
(WENO5-JS) scheme \textcolor{black}{before being} recombined:
\begin{align}
\left[
\partial_\alpha p_\alpha
\right]_{\bm i}
&=
\frac{
\hat p^\alpha_{\bm i+\bm e_\alpha/2}
-
\hat p^\alpha_{\bm i-\bm e_\alpha/2}
}{\Delta x_\alpha},
\nonumber\\
\hat p^\alpha_{\bm i+\bm e_\alpha/2}
&=
\mathcal{R}_{L}^{\alpha}[p_\alpha^+]_{\bm i}
+
\mathcal{R}_{R}^{\alpha}[p_\alpha^-]_{\bm i+\bm e_\alpha},
\nonumber\\
\hat p^\alpha_{\bm i-\bm e_\alpha/2}
&=
\mathcal{R}_{L}^{\alpha}[p_\alpha^+]_{\bm i-\bm e_\alpha}
+
\mathcal{R}_{R}^{\alpha}[p_\alpha^-]_{\bm i}.
\label{eq:S-lf-weno-alpha-code}
\end{align}
Here $\mathcal{R}_{L}^{\alpha}$ and $\mathcal{R}_{R}^{\alpha}$ denote the
left- and right-biased WENO5-JS interface reconstructions along direction
$\alpha$~\cite{harten_uniformly_1987,liu_weighted_1994,jiang_efficient_1996,shu_high_2009}. For a grid-line field $g_{\bm i}$, the left-biased
reconstruction used in $\mathcal{R}_{L}^{\alpha}[g]_{\bm i}$ is
\begin{equation}
\mathcal{R}_{L}^{\alpha}[g]_{\bm i}
=
\omega_0^{\rm JS} q_0+\omega_1^{\rm JS} q_1+\omega_2^{\rm JS} q_2 ,
\label{eq:S-weno-js-reconstruction}
\end{equation}
with the three third-order candidate reconstructions
\begin{align}
q_0
&=
\frac{1}{3}g_{\bm i-2\bm e_\alpha}
-\frac{7}{6}g_{\bm i-\bm e_\alpha}
+\frac{11}{6}g_{\bm i},
\nonumber\\
q_1
&=
-\frac{1}{6}g_{\bm i-\bm e_\alpha}
+\frac{5}{6}g_{\bm i}
+\frac{1}{3}g_{\bm i+\bm e_\alpha},
\nonumber\\
q_2
&=
\frac{1}{3}g_{\bm i}
+\frac{5}{6}g_{\bm i+\bm e_\alpha}
-\frac{1}{6}g_{\bm i+2\bm e_\alpha}.
\label{eq:S-weno-js-candidates}
\end{align}
The nonlinear Jiang--Shu weights are 
\begin{equation}
\omega_r^{\rm JS}
=
\frac{\tilde\omega_r}{\sum_{s=0}^{2}\tilde\omega_s},
\qquad
\tilde\omega_r
=
\frac{d_r}{(\epsilon_{\rm WENO}+\beta_r)^2},
\qquad
(d_0,d_1,d_2)=
\left(
\frac{1}{10},\frac{6}{10},\frac{3}{10}
\right),
\label{eq:S-weno-js-weights}
\end{equation}
with $\epsilon_{\rm WENO}=10^{-6}$ in the implementation. The smoothness
indicators are
\begin{align}
\beta_0
&=
\frac{13}{12}
\left(
g_{\bm i-2\bm e_\alpha}
-2g_{\bm i-\bm e_\alpha}
+g_{\bm i}
\right)^2
+
\frac{1}{4}
\left(
g_{\bm i-2\bm e_\alpha}
-4g_{\bm i-\bm e_\alpha}
+3g_{\bm i}
\right)^2,
\nonumber\\
\beta_1
&=
\frac{13}{12}
\left(
g_{\bm i-\bm e_\alpha}
-2g_{\bm i}
+g_{\bm i+\bm e_\alpha}
\right)^2
+
\frac{1}{4}
\left(
g_{\bm i-\bm e_\alpha}
-g_{\bm i+\bm e_\alpha}
\right)^2,
\nonumber\\
\beta_2
&=
\frac{13}{12}
\left(
g_{\bm i}
-2g_{\bm i+\bm e_\alpha}
+g_{\bm i+2\bm e_\alpha}
\right)^2
+
\frac{1}{4}
\left(
3g_{\bm i}
-4g_{\bm i+\bm e_\alpha}
+g_{\bm i+2\bm e_\alpha}
\right)^2.
\label{eq:S-weno-js-beta}
\end{align}
The right-biased reconstruction $\mathcal{R}_{R}^{\alpha}$ is the mirror of
$\mathcal{R}_{L}^{\alpha}$. Thus, the density update uses
$\sum_{\alpha=x,y}\partial_\alpha p_\alpha$ in conservative LF--WENO5-JS form~\cite{jiang_efficient_1996,shu_high_2009}.

\subsection{WENO5-Z discretization of polarization self-advection}

The self-advection term in Eq.~\eqref{eq:S-numerical-p} is discretized
separately in nonconservative upwind form using the fifth-order WENO-Z
(WENO5-Z) stencil \cite{borges_improved_2008,shu_high_2009}, sketched in Fig.~\ref{fig:S-weno5-z-reconstruction}. For each
polarization component
$\gamma\in\{x,y\}$,
\begin{equation}
\left[
(\bp\cdot\grad)p_\gamma
\right]_{\bm i}
=
\sum_{\alpha=x,y}
p_{\alpha,\bm i}\,
D_\alpha^{\rm WENO5}p_{\gamma,\bm i},
\label{eq:S-weno-z-advection}
\end{equation}
where $D_\alpha^{\rm WENO5}$ denotes the WENO5-Z upwind derivative
in direction $\alpha$. The upwind direction is selected from the local
velocity $w_{\alpha,\bm i}=p_{\alpha,\bm i}/\rho_{\bm i}$. The derivative is
\begin{equation}
D_\alpha^{\rm WENO5}g_{\bm i}
=
\begin{cases}
\displaystyle
\frac{
\mathcal{R}_{L,Z}^{\alpha}[g]_{\bm i}
-
\mathcal{R}_{L,Z}^{\alpha}[g]_{\bm i-\bm e_\alpha}
}{\Delta x_\alpha},
&
w_{\alpha,\bm i}\ge0,\\[2ex]
\displaystyle
\frac{
\mathcal{R}_{R,Z}^{\alpha}[g]_{\bm i+\bm e_\alpha}
-
\mathcal{R}_{R,Z}^{\alpha}[g]_{\bm i}
}{\Delta x_\alpha},
&
w_{\alpha,\bm i}<0 .
\end{cases}
\label{eq:S-weno-z-derivative}
\end{equation}
The WENO5-Z reconstructions use the same candidate polynomials and smoothness
indicators in Eqs.~\eqref{eq:S-weno-js-candidates} and
\eqref{eq:S-weno-js-beta}, but replace the Jiang--Shu weights by
\begin{equation}
\omega_r^{Z}
=
\frac{\tilde\omega_r^{Z}}{\sum_{s=0}^{2}\tilde\omega_s^{Z}},
\qquad
\tilde\omega_r^{Z}
=
d_r
\left[
1+
\left(
\frac{\tau_5}{\epsilon_Z+\beta_r}
\right)^2
\right],
\qquad
\tau_5=|\beta_0-\beta_2|.
\label{eq:S-weno-z-weights}
\end{equation}

\subsection{Pressure, divergence, and diffusion stencils}

The scalar pressure gradients
$\grad|\bp|^2$ and $\grad\rho$, together with the central
$\grad\cdot\bp$ used in the compressibility and IMEX cancellation terms, \textcolor{black}{are evaluated} using fourth-order central differences.

The second-order diffusive terms are evaluated with centered isotropic
stencils. For a field $u$, \textcolor{black}{we use the} Patra--Karttunen nine-point Laplacian\cite{patra_stencils_2006}:
\begin{align}
\grad_9^2 u_{i,j}
&=
\frac{2}{3}
\left[
\frac{u_{i+1,j}-2u_{i,j}+u_{i-1,j}}{\Delta x^2}
+
\frac{u_{i,j+1}-2u_{i,j}+u_{i,j-1}}{\Delta y^2}
\right]
\nonumber\\
&\quad
+
\frac{
u_{i+1,j+1}+u_{i-1,j+1}+u_{i+1,j-1}+u_{i-1,j-1}-4u_{i,j}
}{
3(\Delta x^2+\Delta y^2)
}.
\label{eq:S-nine-point-laplacian}
\end{align}
The hyperviscous term \textcolor{black}{is evaluated with} the standard centered direct finite-difference
biharmonic stencil, i.e., the thirteen-point $\Delta_h^2$ stencil in two
dimensions \cite{pan_fourth-order_2024},
\begin{align}
\grad_{13}^4 u_{i,j}
&=
\frac{
u_{i+2,j}-4u_{i+1,j}+6u_{i,j}-4u_{i-1,j}+u_{i-2,j}
}{\Delta x^4}
\nonumber\\
&\quad
+
\frac{
u_{i,j+2}-4u_{i,j+1}+6u_{i,j}-4u_{i,j-1}+u_{i,j-2}
}{\Delta y^4}
\nonumber\\
&\quad
+
\frac{2}{\Delta x^2\Delta y^2}
\left[
u_{i+1,j+1}-2u_{i+1,j}+u_{i+1,j-1}
\right.
\nonumber\\
&\qquad\qquad\left.
-2u_{i,j+1}+4u_{i,j}-2u_{i,j-1}
+u_{i-1,j+1}-2u_{i-1,j}+u_{i-1,j-1}
\right].
\label{eq:S-thirteen-point-biharmonic}
\end{align}

\subsection{Implicit--explicit time integration}

We use an implicit--explicit additive Runge--Kutta splitting for time
integration \cite{kennedy_additive_2003}. The explicit part contains
self-advection, the polarization-gradient and density-pressure terms, and the
conservative density flux. The implicit part contains the local Landau
reaction, the compressibility term, polarization
diffusion, hyperviscosity, and density diffusion. For the density equation, the
full semidiscrete update is
\begin{equation}
\partial_t\rho_{\bm i}
=
-\mathcal{V}
\left[
\grad\cdot\bp
\right]_{{\rm LF-WENO},\bm i}
+
D_\rho
\left[
\grad^2\rho
\right]_{\bm i}.
\label{eq:S-density-full-semidiscrete}
\end{equation}
To place density diffusion in the implicit solve while retaining conservative
density advection, we add and subtract the same fourth-order
central divergence. Thus the explicit and implicit density pieces are
\begin{align}
F^{\rm E}_{\rho,\bm i}
&=
-\mathcal{V}
\left[
\grad\cdot\bp
\right]_{{\rm LF-WENO},\bm i}
+
\mathcal{V}
\left[
\grad\cdot\bp
\right]_{{\rm c},\bm i},
\nonumber\\
F^{\rm I}_{\rho,\bm i}
&=
-\mathcal{V}
\left[
\grad\cdot\bp
\right]_{{\rm c},\bm i}
+
D_\rho
\left[
\grad^2\rho
\right]_{\bm i}.
\label{eq:S-density-imex-pieces}
\end{align}
The central terms cancel exactly in
$F^{\rm E}_{\rho,\bm i}+F^{\rm I}_{\rho,\bm i}$, recovering Eq.~\eqref{eq:S-density-full-semidiscrete}. 
This split is used only to improve the IMEX treatment; it does not change the full density right-hand side. 
The split system is solved with the KenCarp3 IMEX method \textcolor{black}{implemented in} the Julia
\emph{DifferentialEquations.jl} package, using relative and absolute tolerances of $10^{-6}$ and $10^{-8}$, respectively.

\section{Polar order in the active region and full domain}
\label{sec:active-global-order}

\begin{figure}[t]
\centering
\includegraphics[width=0.9\linewidth]{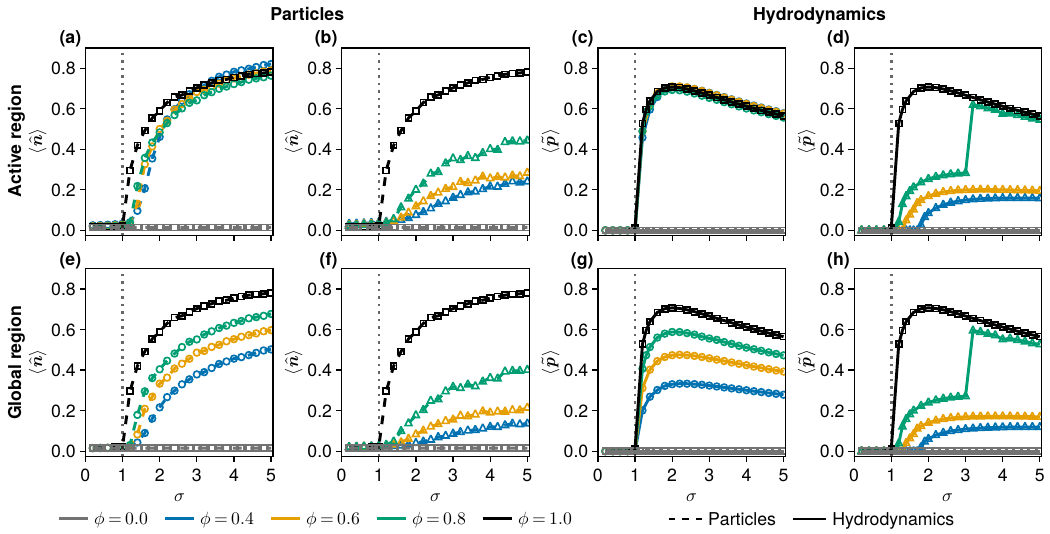}
\caption{
Mean polarization as a function of alignment-to-noise ratio $\sigma$, averaged over the active regions (a--d, top row) and the entire region (e--h, bottom row). Dashed and solid lines represent the mean particle polarization $\langle\hat{\mathbf{n}}\rangle$ and hydrodynamic polarization $\langle\tilde{\mathbf{p}}\rangle$, respectively. Colors indicate the active area fraction $\phi$, while circles and triangles denote strip and lattice geometries, respectively. Squares indicate the homogeneous limits $\phi=0$ and $\phi=1$, common to both geometries.
The active-region average is undefined at $\phi=0$. The top row
shows the $\phi=0$ global control as a reference. At $\phi=1$, the active
and global averages coincide. The vertical dotted line marks $\sigma=1$.
}
\label{fig:S-active-global-order}
\end{figure}
\subsection{Order-parameter definitions}
\label{sec:measurement-definitions}

We denote the 2D periodic domain by
$\Omega=[0,L_x)\times[0,L_y)$ and the \textcolor{black}{alignment-active subdomain} by
\begin{equation}
\Omega_{\rm a}
=
\left\{\br\in\Omega:j(\br)=1\right\},
\qquad
A=|\Omega|,
\qquad
A_{\rm a}=|\Omega_{\rm a}|,
\qquad
\phi=\frac{A_{\rm a}}{A}.
\label{eq:S-active-domain}
\end{equation}
For the strip landscape,
\begin{equation}
\Omega_{\rm a}^{\rm strip}(\phi)
=
\left\{(x,y)\in\Omega:
\left|y-\frac{L_y}{2}\right|<\frac{\phi L_y}{2}
\right\}.
\label{eq:S-active-strip-domain}
\end{equation}
For any discretized field sampled in a subdomain
$\Omega'\subseteq\Omega$, let
\begin{equation}
\mathcal G_{\Omega'}
=
\left\{\bm i:\br_{\bm i}\in\Omega'\right\},
\qquad
M_{\Omega'}=|\mathcal G_{\Omega'}|,
\label{eq:S-spatial-sample-set}
\end{equation}
where $\br_{\bm i}$ is the location of sample $\bm i$. Depending on the
measurement, these samples are hydrodynamic grid points or centers of
particle-density bins.

For \textcolor{black}{particle simulations, the time-averaged order parameter measured in a}
subdomain $\Omega'\subseteq\Omega$ is
\begin{equation}
\langle \hat{\mathbf{n}}\rangle_{\Omega'}
=
\left\langle
\left|
\frac{1}{N_{\Omega'}(t)}
\sum_{i:\,\br_i(t)\in\Omega'}
\bn_i(t)
\right|
\right\rangle_t,
\label{eq:S-particle-active-global-order}
\end{equation}
where $N_{\Omega'}(t)$ is the number of particles in $\Omega'$ and
$\bn_i=(\cos\theta_i,\sin\theta_i)$. \textcolor{black}{The notation} $\langle \dots\rangle_t$ \textcolor{black}{denotes a temporal average}. The global and alignment-active region values use
$\Omega'=\Omega$ and $\Omega'=\Omega_{\rm a}$, respectively. The final 100 saved frames of each run were used.

For the hydrodynamic curves, using the sampling set in
Eq.~\eqref{eq:S-spatial-sample-set}, we define
\begin{equation}
\langle \bp\rangle_{\Omega'}
=
\left|
\frac{1}{M_{\Omega'}}
\sum_{\bm i\in\mathcal G_{\Omega'}}
\bp_{\bm i}
\right|.
\label{eq:S-active-global-order}
\end{equation}
The global and alignment-active region measurements again correspond to
$\Omega'=\Omega$ and $\Omega'=\Omega_{\rm a}$. 

\subsection{Strip and lattice order across active fractions}

The global order parameters (Fig.~\ref{fig:S-active-global-order}e--h) follow the same qualitative ordering trends as
their alignment-active region counterparts (Fig.~\ref{fig:S-active-global-order}a--d), including the delayed onset in the lattice
landscape. Their magnitudes are lower because the passive subdomain
$\Omega\setminus\Omega_{\rm a}$ contributes little polarization; the
separation between global and alignment-active region order therefore grows as $\phi$
decreases. 

\section{Lattice defect transition and healing-length scaling}
\label{sec:healing length}
\subsection{Topological charge measurement in hydrodynamic simulations}

From the polarization field, we calculate
$\Theta(\br)=\operatorname{atan2}[p_y(\br),p_x(\br)]$. For each vacancy
$\nu$, we sample $\Theta$ at the nearest periodic grid points along a
counterclockwise square contour $C_\nu$ just outside the circular vacancy
and evaluate
\begin{equation}
\begin{aligned}
q_\nu&=\frac{1}{2\pi}\sum_{k\in C_\nu}
\mathcal W(\Theta_{k+1}-\Theta_k),
&
Q_{\rm abs}&=\sum_{\nu=1}^{N_{\rm vac}}|q_\nu|,
\end{aligned}
\label{eq:S-vacancy-charge}
\end{equation}
where $\mathcal W(\Delta)=\operatorname{mod}(\Delta+\pi,2\pi)-\pi$ wraps
each angular increment to $[-\pi,\pi)$, and $N_{\rm vac}$ is the number of vacancies.

\subsection{\rrevision{Topological charge measurement in particle simulations}}
\label{sec:particle-charge-measurement}

\begin{figure}[!t]
\centering
\includegraphics[width=0.8\linewidth]{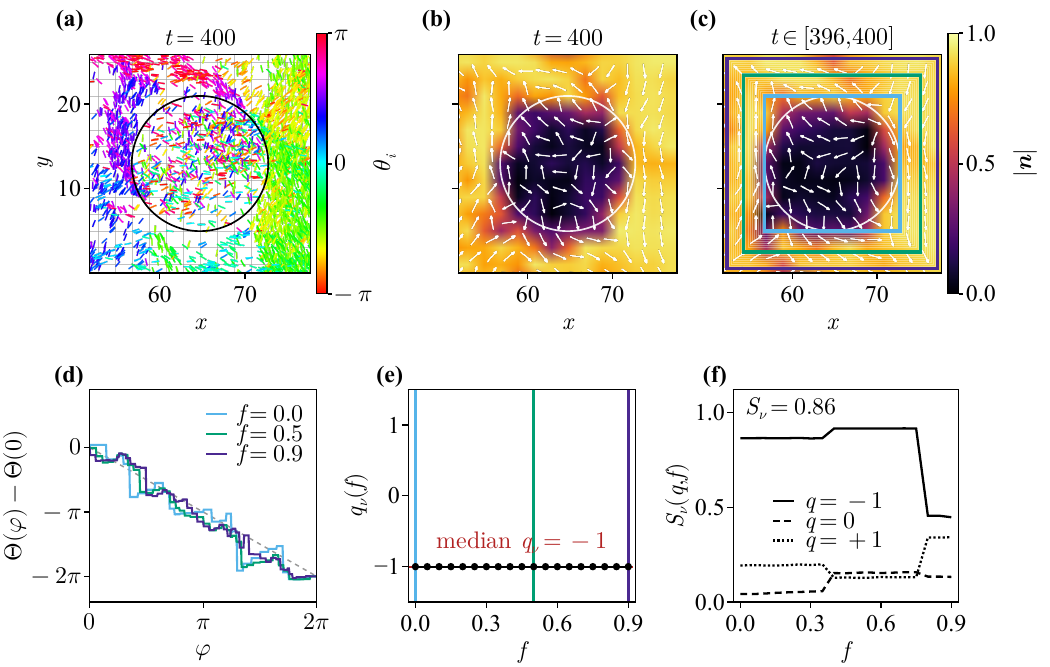}
\caption{\rrevision{Measurement of a topological charge in particle simulations,
following one vacancy of the snapshot in main text Fig.~2(b) ($r_{\rm vac}=8$, bottom-right vacancy).
(a)~Particle headings $\bn_i$ at $t=400$,
colored by heading angle $\theta_i$; gray lines show the cells of the binning grid.
(b)~Coarse-grained local polarization $\mathbf{n}$ of the single frame $t=400$.
(c)~Five-frame mean $\bar{\mathbf{n}}$,
$t \in [396, 400]$, used for the charge, with all square contours $C_\nu(f)$; contours at $f=0$, $0.5$, and $0.9$ are highlighted in light blue, green, and purple, respectively; the same colors mark these contours in (d) and (e).
(d)~Unwrapped orientation $\Theta(\varphi)-\Theta(0)$ along the highlighted
contours; all end at $-2\pi$. The dashed line is the ideal $q=-1$ profile.
(e)~Winding $q_\nu(f)$ on every contour and its median, $q_\nu=-1$; vertical lines mark the highlighted contours.
(f)~Shape scores $S_\nu(q,f)$ [Eq.~\eqref{eq:S-particle-shape-score}] for the templates $q=-1$ (solid), $0$ (dashed), and $+1$ (dotted); the median for $q=-1$ is $S_\nu=0.86$.}}
\label{fig:S-particle-charge-method}
\end{figure}

\rrevision{Figure~\ref{fig:S-particle-charge-method} follows one vacancy
through each step of the procedure below.}

\rrevision{In the particle simulations, the winding number is measured from a coarse-grained local polarization field $\mathbf{n}(\br,t)$ built from the particle headings $\bn_i=(\cos\theta_i,\sin\theta_i)$. Each frame is binned on a periodic square grid of $n_g\times n_g$ nodes $\br_{\bm i}$ with spacing $h=L/n_g$, where $n_g$ is the integer closest to $L/(0.25\,r_{\rm vac})$, 
so that the grid resolves every vacancy with the same relative resolution ($h\simeq0.25\,r_{\rm vac}$). Each particle is assigned to its nearest node,
and the headings and particle counts are smoothed with a separable Gaussian kernel $G_w$ of width $w=0.35$. The local polarization is the ratio
\begin{equation}
\mathbf{n}(\br_{\bm i},t)
=
\frac{\sum_{\bm j}G_w(\br_{\bm i}-\br_{\bm j})\sum_{k\in\bm j}\bn_k(t)}
{\sum_{\bm j}G_w(\br_{\bm i}-\br_{\bm j})\,N_{\bm j}(t)},
\label{eq:S-particle-local-polarization}
\end{equation}
where $N_{\bm j}(t)$ is the number of particles assigned to node $\bm j$. By
construction $|\mathbf{n}|\le1$: it equals one in a fully aligned region and
approaches zero where headings are disordered, such as inside the vacancies. To suppress frame-to-frame noise, the Cartesian components are averaged over the five most recent saved frames (spacing $\Delta t=1$),
\begin{equation}
\bar{\mathbf{n}}(\br,t)
=
\frac15\sum_{s=0}^{4}\mathbf{n}(\br,t-s\,\Delta t),
\label{eq:S-particle-frame-average}
\end{equation}
and the orientation used for the winding is
$\Theta(\br)=\operatorname{atan2}[\bar n_y(\br),\bar n_x(\br)]$.}

\rrevision{Unlike $\tilde{\bp}$ in the hydrodynamic model, $\bar{\mathbf{n}}$ is close to zero inside and at the rim of each vacancy, where alignment is absent, so $\Theta$ is dominated by noise there. 
We instead evaluate the winding on a family of concentric square contours $C_\nu(f)$ around each vacancy center, with half side
\begin{equation}
a_f=r_{\rm vac}+f\left(\frac{\ell}{2}-r_{\rm vac}\right),
\qquad
f=0,0.05,\dots,0.9,
\label{eq:S-particle-contours}
\end{equation}
which interpolate between the vacancy edge ($f=0$) and the edge of the unit
cell ($f=1$). Each contour is sampled at 360 equally spaced polar angles,
using the nearest grid node. The charge of vacancy $\nu$ is the median over
the 19 contours,
\begin{equation}
q_\nu=\operatorname{round}\Bigl[\operatorname*{median}_{f}\,q_\nu(f)\Bigr],
\label{eq:S-particle-median-charge}
\end{equation}
which is robust to the few contours that cross a noisy region. This is the
particle analog of the hydrodynamic snapshot markers, which use the median
winding over three circles at $0.55$, $0.70$, and $0.85\,r_{\rm vac}$; the
hydrodynamic contours can lie inside the vacancy because $\tilde{\bp}$ remains
finite there.}

\rrevision{To judge whether a measured charge corresponds to a well-formed
defect, we also compute a shape score that compares the orientation along the
contour with the ideal profile of a charge-$q$ defect,
\begin{equation}
S_\nu(q,f)
=
\left|\frac{1}{360}\sum_{k\in C_\nu(f)}
e^{\ii\,[\Theta_k-q\varphi_k]}\right|,
\qquad
S_\nu=\operatorname*{median}_{f}\,S_\nu(q_\nu,f),
\label{eq:S-particle-shape-score}
\end{equation}
where $\varphi_k$ is the polar angle of sample $k$ about the vacancy center.
$S_\nu=1$ when $\Theta_k=q\varphi_k+\text{const}$ exactly, i.e., for an ideal
$\pm1$ defect of any fixed rotation, and $S_\nu\to0$ for an orientation
profile unrelated to that template. The $\pm$ symbols in the particle panels
of main text Fig.~2 mark vacancies with $|q_\nu|=1$ and $S_\nu>0.5$. The time series of $\sum_{\rm vac}|q|=Q_{\rm abs}$ count every detected charge, without a shape-score cut.}

\rrevision{The particle time series in main text Fig.~2(e) are averaged over ten independent trajectories at each $r_{\rm vac}$ (different random initial conditions and noise), and show the ensemble mean with its standard error. Counting only charges with $|q_\nu|=1$ and $S_\nu>0.5$ gives $0.36$ and $3.54$ for $r_{\rm vac}=0.8$ and $8$, respectively.}
\revision{The nonzero $\sum_{\rm vac}|q|$ at early times in main text
Fig.~2(e,f) is a transient of the disordered initial state, not a property of
the final configurations.} 
\rrevision{Individual trajectories, however, fluctuate strongly, as discussed below.}

\subsection{\rrevision{Fluctuations of the defect-rich state in particle simulations}}
\label{sec:particle-defect-fluctuations}

\rrevision{Two effects make defect patterns in the particle model less well defined and less stationary than those in the hydrodynamic model. The first arises from finite particle fluctuations, as the local polarization $\mathbf{n}$ is obtained by coarse-graining the headings of a finite number of particles. Inside and near the vacancies, where alignment is absent or suppressed, the polarization magnitude $|\mathbf{n}|$ approaches zero, rendering the local orientation particularly sensitive to fluctuations. Consequently, the measured winding number can vary between successive frames even when the large-scale flow around a vacancy remains essentially unchanged.}

\rrevision{The second effect arises from defect mobility. Defects with topological charges $\pm1$ are not necessarily pinned to the vacancy centers but can migrate into the aligned regions between vacancies. Although the total topological charge across the periodic domain remains zero, the presence of defects outside the vacancy contours allows the net charge enclosed by the vacancies, $\sum_{\mathrm{vac}}q$, to remain nonzero over extended periods.}

\subsection{Polarization healing length}

\textcolor{black}{We neglect density gradients, nonlinear advection, and numerical
regularization. The polarization equation reduces to}
\begin{equation}
\partial_t\bp
=
\mathcal{A}
\left[
\mu-\frac{1}{2}\sigma^2|\bp|^2
\right]\bp
+
D\grad^2\bp,
\label{eq:S-healing-reduced-p}
\end{equation}
where $
\mu=\sigma\rho_{0}-1$ and $
D=\frac{\mathcal{V}^2}{16\mathcal{A}}$.

The active region is locally ordered when $\mu>0$. For a uniform stationary
state, Eq.~\eqref{eq:S-healing-reduced-p} gives
\begin{equation}
p_0^2=\frac{2\mu}{\sigma^2}.
\label{eq:S-healing-p0}
\end{equation}
To determine the healing length, write $\bp=p_0\bm u$ and consider a
stationary texture. Using Eq.~\eqref{eq:S-healing-p0}, the full nonlinear
reaction term gives
\begin{equation}
D\grad^2\bm u
+
\mathcal{A}\mu
\left(1-|\bm u|^2\right)\bm u
=0.
\label{eq:S-healing-scaled-texture}
\end{equation}
If $\bm u$ changes over a distance $l$, then $\grad^2\bm u\sim\bm u/l^2$. 
Balancing the gradient and local-ordering
terms in Eq.~\eqref{eq:S-healing-scaled-texture} gives
\begin{equation}
\frac{D}{l^2}\sim\mathcal{A}\mu.
\label{eq:S-healing-balance}
\end{equation}
We therefore define the polarization healing length as
\begin{equation}
l
=
\sqrt{\frac{D}{\mathcal{A}\mu}}
=
\frac{\mathcal{V}}
{4\mathcal{A}\sqrt{\sigma\rho_{0}-1}}.
\label{eq:S-healing length}
\end{equation}
\textcolor{black}{Inside a vacancy $j=0$, so the local dynamics suppresses polar order. The vacancy defines a region in which
$|\bp|$ is reduced, while Eq.~\eqref{eq:S-healing length} characterizes the
ability of the surrounding ordered flock to recover.}

\subsection{Fit of the critical vacancy radius}

The simulation data indicate that the critical vacancy radius need not
extrapolate to zero as $l\to0$. We therefore use the affine relation
\begin{equation}
r_{{\rm vac},c}
=
r_0+S_\mathrm{c} l.
\label{eq:S-healing-affine-model}
\end{equation}
Here $r_0$ is a baseline critical length and $S_\mathrm{c}$ is a dimensionless
slope that measures the healing-length contribution. 
For each simulated parameter set
$(\sigma_i,\phi_i)$, we determine the critical vacancy radius
$r_{{\rm vac},c,i}$ and measure the alignment-active region mean density
$\rho_{{\rm a},i}$ near the transition. We then calculate
\begin{equation}
l_i
=
\frac{\mathcal{V}}
{4\mathcal{A}\sqrt{\sigma_i\rho_{{\rm a},i}-1}}.
\label{eq:S-healing-affine-data-xi}
\end{equation}
At each fixed alignment-active area fraction $\phi$, \textcolor{black}{we independently fit the critical points by weighted least squares} using Eq.~\eqref{eq:S-healing-affine-model}. The intercept gives
$r_0$, while the slope gives $S_\mathrm{c}$.

\section{Local linear stability of strip-parallel flocking}
\label{sec:linear-stability}

We summarize the linear stability analysis used to identify the flocking
direction selected by a $y$-dependent alignment landscape.

\subsection{Reference state and real-space linearization}

Consider a landscape $j=j(y)$. We take the ordered reference state to have a
constant density $\rho_0$ and polarization parallel to $\hat{\bm x}$,
\begin{equation}
\bp_0(y)
=
\bigl(p_0(y),0\bigr).
\label{eq:S-strip-base-state}
\end{equation}
For compactness, define the local distance from the flocking transition and the
advective coefficient combination
\begin{equation}
\mu(y)=\rho_0\sigma j(y)-1,
\qquad
\Lambda(y)=\lambda_1(y)+\lambda_2(y)-2\lambda_3(y).
\label{eq:S-strip-mu-Lambda}
\end{equation}
We first insert the real-space perturbations
\begin{equation}
\rho
=
\rho_0+\delta\rho(t,x,y),
\qquad
p_x
=
p_0(y)+\delta p_x(t,x,y),
\qquad
p_y
=
\delta p_y(t,x,y),
\label{eq:S-strip-real-space-perturbation}
\end{equation}
into Eqs.~\eqref{eq:S-dimensionless-continuity} and
\eqref{eq:S-dimensionless-p}. Dropping all terms that are second order or
higher in $\delta\rho,\delta p_x,\delta p_y$ gives the real-space linearized
equations
\begin{align}
\partial_t\delta\rho
&=
-\mathcal{V}
\left(
\partial_x\delta p_x+\partial_y\delta p_y
\right),
\nonumber\\
\partial_t\delta p_x
&=
\mathcal{L}_{0x}
+\mathcal{A}\sigma j p_0\,\delta\rho
+\mathcal{A}
\left(
\mu-\frac{3}{2}\sigma^2j^2p_0^2
\right)\delta p_x
\nonumber\\
&\quad
-\lambda_1p_0'\delta p_y
-\frac{\mathcal{V}}{2}\partial_x\delta\rho
-p_0\Lambda\,\partial_x\delta p_x
\nonumber\\
&\quad
-\lambda_2p_0\partial_y\delta p_y
+\frac{\mathcal{V}^2}{16\mathcal{A}}\grad^2\delta p_x,
\nonumber\\
\partial_t\delta p_y
&=
\mathcal{L}_{0y}
+2\lambda_3p_0'\delta p_x
+\mathcal{A}
\left(
\mu-\frac{1}{2}\sigma^2j^2p_0^2
\right)\delta p_y
\nonumber\\
&\quad
-\frac{\mathcal{V}}{2}\partial_y\delta\rho
+2\lambda_3p_0\partial_y\delta p_x
-\lambda_1p_0\partial_x\delta p_y
+\frac{\mathcal{V}^2}{16\mathcal{A}}\grad^2\delta p_y .
\label{eq:S-strip-real-space-linearized}
\end{align}
The terms not multiplying the perturbations form the residual of the chosen
ordered state,
\begin{equation}
\mathcal{L}_0(y)
=
\begin{pmatrix}
0\\
\displaystyle
\mathcal{A}
\left(
\mu-\frac{1}{2}\sigma^2j^2p_0^2
\right)p_0
+\frac{\mathcal{V}^2}{16\mathcal{A}}p_0''\\
\displaystyle
2\lambda_3p_0p_0'
\end{pmatrix}.
\label{eq:S-strip-residual}
\end{equation}
However, $\mathcal{L}_0$ is independent of
$\delta\rho,\delta p_x,\delta p_y$, so it is not part of the linear operator
that amplifies or damps perturbations. The growth rates are determined by the
Jacobian. Equivalently,
the affine system $\partial_t\delta U=\mathcal{L}_0+W\delta U$ has the
same stability eigenvalues as its tangent problem
$\partial_t\delta U=W\delta U$
\cite{hartman_lemma_1960,theofilis_global_2011}. We therefore set
$\mathcal{L}_0=0$ when computing the linear stability spectrum, which amounts
to analyzing the homogeneous tangent dynamics about the locally selected strip
state.

\subsection{Fourier-space stability matrix}

After performing the real-space linearization, we evaluate the local spectrum
by freezing the coefficients at a given $y$, while retaining $p_0'(y)$ as a
local parameter, and Fourier transforming only the perturbations:
\begin{equation}
\begin{pmatrix}
\delta\rho & \delta p_x & \delta p_y
\end{pmatrix}^{T}
=
U_k(t)
\exp\!\left[
-\ii(k_x x+k_y y)
\right],
\qquad
U_k=
\begin{pmatrix}
\delta\rho_k & \delta p_{x,k} & \delta p_{y,k}
\end{pmatrix}^{T}.
\label{eq:S-strip-perturbation}
\end{equation}
Applying Eq.~\eqref{eq:S-strip-perturbation} to the tangent part of
Eq.~\eqref{eq:S-strip-real-space-linearized} gives

\begingroup
\setlength{\arraycolsep}{3pt}
\begin{equation}
W=
\begin{pmatrix}
0
&
\ii\mathcal{V}k_x
&
\ii\mathcal{V}k_y
\\
\mathcal{A}\sigma j p_0+\frac{\ii\mathcal{V}k_x}{2}
&
\mathcal{A}\left(\mu-\frac{3}{2}\sigma^2j^2p_0^2\right)
+\ii k_xp_0\Lambda
-\frac{\mathcal{V}^2k^2}{16\mathcal{A}}
&
\ii k_y\lambda_2p_0-\lambda_1p_0'
\\
\frac{\ii\mathcal{V}k_y}{2}
&
2\lambda_3\left(p_0'-\ii k_y p_0\right)
&
\mathcal{A}\left(\mu-\frac{1}{2}\sigma^2j^2p_0^2\right)
+\ii k_x\lambda_1p_0
-\frac{\mathcal{V}^2k^2}{16\mathcal{A}}
\end{pmatrix}.
\label{eq:S-strip-full-matrix}
\end{equation}
\endgroup
Here $p_0'=\partial_y p_0$, $p_0''=\partial_y^2p_0$, and all coefficients
are evaluated locally at $y$.

\subsection{Stability in the long-wavelength limit}

We now take the strict long-wavelength limit $k_x=k_y=0$. In \textcolor{black}{units where} $\mathcal{A}=\mathcal{V}=1$, the local tangent matrix in
Eq.~\eqref{eq:S-strip-full-matrix} reduces to
\begin{equation}
W_0
=
\begin{pmatrix}
0 & 0 & 0\\
\sigma j p_0
&
\mu-\frac{3}{2}\sigma^2j^2p_0^2
&
-\lambda_1 p_0'
\\
0
&
2\lambda_3 p_0'
&
\mu-\frac{1}{2}\sigma^2j^2p_0^2
\end{pmatrix}.
\label{eq:S-strip-matrix}
\end{equation}
All quantities in Eq.~\eqref{eq:S-strip-matrix} are evaluated locally at $y$.
The zero density row gives a neutral eigenvalue at $k=0$, consistent with density conservation.

\begin{figure}[t]
    \centering
    \includegraphics[width=0.9\linewidth]{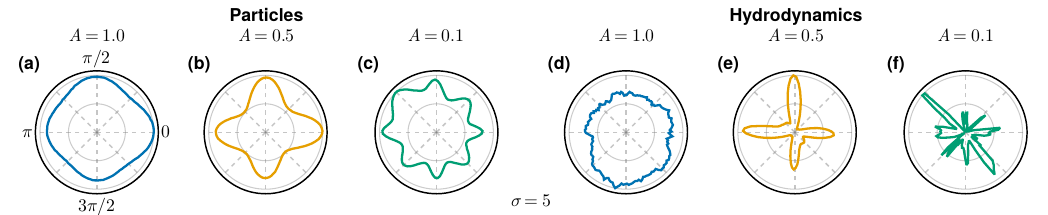}
    \caption{Angular distributions of particle simulations (a)--(c) and hydrodynamic simulations (d)--(f) in a square lattice at $\sigma=5$ for $\mathcal{A} \in \{1.0, 0.5, 0.1\}$.
Each distribution is obtained over the full periodic $15\times15$ domain,
comprising $3\times3$ square cells at $\phi=0.8$.
Gray dashed rays mark the lattice axes and diagonals.}
    \label{fig:S-lattice-A-comparison}
\end{figure}

The two polarization growth rates are
\begin{equation}
s_\pm
=
\mu-\sigma^2j^2p_0^2
\pm
\sqrt{
\frac{1}{4}\sigma^4j^4p_0^4
-2\lambda_1\lambda_3(p_0')^2
}.
\label{eq:S-strip-general-eigenvalues}
\end{equation}
In the disordered region, $\mu<0$ gives $p_0=0$, so
\begin{equation}
s=\{0,\mu,\mu\}.
\label{eq:S-strip-disordered-eigenvalues}
\end{equation}
Thus the disordered region has no growing polarization mode. Inside the ordered
region, $\mu>0$, and the local saturated amplitude obeys
\begin{equation}
p_0^2=\frac{2\mu}{\sigma^2j^2}.
\label{eq:S-strip-saturated-amplitude}
\end{equation}
Substitution into Eq.~\eqref{eq:S-strip-general-eigenvalues} gives
\begin{equation}
s_\pm
=
-\mu
\pm
\sqrt{
\mu^2-2\lambda_1\lambda_3(p_0')^2
}.
\label{eq:S-strip-ordered-eigenvalues}
\end{equation}
For the hydrodynamic coefficients used in the main text,
$\lambda_1,\lambda_3\ge0$. If the square root in
Eq.~\eqref{eq:S-strip-ordered-eigenvalues} is real, then
$\sqrt{\mu^2-2\lambda_1\lambda_3(p_0')^2}\le \mu$, and hence
$s_+\le0$ and $s_-<0$. If the square root is imaginary, then
$\mathrm{Re}\,s_\pm=-\mu<0$. Therefore\textcolor{black}{,} the $x$-polarized flocking state has no
strict long-wavelength instability toward transverse polarization.

\rrevision{This calculation tests the local $k=0$ response of an
$x$-polarized reference profile. The residual in
Eq.~\eqref{eq:S-strip-residual} can be nonzero, and a local tangent matrix
does not establish stability of the full spatially varying strip or
compare competing orientations. The result is consistent with the
observed flocking along the strip, for which the two directions
$\pm\hat{\bm x}$ are symmetry equivalent.}

\section{\rrevision{Directional pinning in a square lattice}}

\rrevision{In lattice landscapes, directional bias emerges collectively from the spatial arrangement of vacancies and is less pronounced than the preference for motion along the $x$ direction in the strip geometry (Fig.~\ref{fig:S-lattice-A-comparison}). At fixed $\sigma=5$, decreasing $\mathcal{A}$ reduces the noise strength while keeping the propulsion speed constant, allowing particles to retain their headings over longer distances when traversing passive regions. At $\mathcal{A}=1.0$, the relatively strong noise can obscure the weak geometric bias of the lattice, consistent with the broad directional distribution. As the noise strength decreases to $\mathcal{A}=0.5$, the preferential motion along the principal axes becomes more pronounced. At $\mathcal{A}=0.1$, the enhanced directional persistence can also sustain coherent collective motion along the narrower diagonal corridors. Together, these considerations provide a physical interpretation of the observed directional distributions in terms of the interplay between geometric constraints and noise-controlled directional persistence.}

\section{Supplemental movie captions}

\begin{itemize}
\item \rrevision{Movie S1 — Flocking in the homogeneous landscape ($\phi=1$, $\sigma=5$, $\mathcal{A}=1$), with particle (left) and hydrodynamic (right) simulations. Particles are colored by heading angle $\theta$. The hydrodynamic panel shows $|\tilde{\mathbf p}|$ with white arrows for the local polarization direction (omitted where $|\tilde{\mathbf p}|<0.05$). Panel titles give the mean polarization direction $\bar\theta$. Both panels are synchronized over \(0\leq t\leq150\).}

\item \rrevision{Movie S2 — Directional pinning in the strip landscape ($\phi=0.4$, $\sigma=5$, $\mathcal{A}=1$). Top: particle simulations, with particles colored by heading angle $\theta$ and blue shading marking the alignment-active region. Bottom: hydrodynamic simulations, showing $|\tilde{\mathbf p}|$ with white arrows for the local polarization direction (omitted where $|\tilde{\mathbf p}|<0.05$) and dashed lines at the region edges. Panel titles give the mean polarization direction $\bar\theta_{\rm a}$ in the active band. All panels are synchronized over \(0\leq t\leq150\).}

\item \rrevision{Movie S3 — Formation of the defect quadrupole in the vacancy lattice, for the defect-rich particle (left; $r_{\rm vac}=8$, $\sigma=20$, $\phi=0.7$) and hydrodynamic (right; $r_{\rm vac}=1.28$, $\sigma=4$, $\phi=0.5$) simulations of main text Fig.~2(b,d). Colors show the five-frame mean local polarization $|\bar{\mathbf n}|$ (particles) and $|\tilde{\mathbf p}|$ (hydrodynamics), with white arrows for the local polarization direction and white circles at the vacancy edges. Green $\pm$ symbols mark vacancies carrying charge $q_\nu=\pm1$. Panel titles give $\sum_{\rm vac}|q|$, counting every detected charge. Particle and hydrodynamic panels advance together, covering \(0\leq t\leq400\) and \(0\leq t\leq100\), respectively.}

\item \rrevision{Movie S4 — Directional pinning in the square-lattice landscape ($\phi=0.8$, $\sigma=5$, $\mathcal{A}=0.1$). Left: particle simulations; right: hydrodynamic simulations. In each, the eight panels show independent runs pinned to $0^\circ,45^\circ,\dots,315^\circ$, placed around the center according to their direction. Particles are colored by heading angle $\theta$, with blue shading marking the alignment-active region and white discs the vacancies. The hydrodynamic panels show $|\tilde{\mathbf p}|$ with white arrows for the local polarization direction (omitted where $|\tilde{\mathbf p}|<0.05$) and white circles at the vacancy edges. Panel titles give the direction $\bar\theta$ of the mean polarization. Particle and hydrodynamic panels advance together, covering \(0\leq t\leq400\) and \(0\leq t\leq100\), respectively.}
\end{itemize}

\bibliographystyle{apsrev4-2}
\bibliography{MyLibrary}